\documentclass[compsoc,conference,a4paper,10pt,times]{IEEEtran}
\IEEEoverridecommandlockouts

\ifCLASSINFOpdf
\else
\fi

\AtBeginDocument{%
  }

\usepackage[T1]{fontenc}
\usepackage{graphicx}
\usepackage{float}    %
\usepackage{placeins} %
\usepackage{amsmath,amssymb,amsfonts}
\usepackage[numbers,sort&compress]{natbib}
\usepackage{url}
\usepackage{xurl}
\usepackage{hyperref}

\usepackage{algorithmic}
\usepackage{textcomp}
\usepackage{listings}
\usepackage{newfloat}
\DeclareFloatingEnvironment[fileext=lol,name=Listing]{listing}
\usepackage{bmpsize}
\usepackage{longtable}
\usepackage{listings}
\usepackage{multirow}
\usepackage{pifont}
\usepackage{xspace}
\usepackage{cleveref}
\usepackage{color, colortbl}
\usepackage{enumitem}
\usepackage[abbreviations]{foreign}

\usepackage{subcaption}
\usepackage{tikz}
\usepackage{pgfplots}
\pgfplotsset{compat=1.18}
\usetikzlibrary{positioning, shapes.geometric, arrows.meta, calc, decorations.pathreplacing, patterns,matrix, fit, backgrounds}
\pgfplotsset{
  histbase/.style={
     xbar,
    bar width   = 6pt,
    width       = 3.8cm,
    height      = 4.2cm,
    ytick       = {1,2,3,4,5,6,7,8},
    xmin=0, xmax=0.27,
    xtick       = {0, 0.10, 0.20},
    xticklabel  = {$\pgfmathprintnumber{\tick}$},
    xticklabel style = {font=\tiny},
    xlabel      = {\scriptsize norm.\ freq.},
    xlabel style = {yshift=2pt},
    xmajorgrids = true,
    grid style  = {dotted, gray!50},
    axis line style = {line width=0.4pt},
    ytick pos=left,
    tick style  = {line width=0.4pt, color=black},
    enlarge y limits = 0.08,
    clip        = false,
    title style = {yshift=-8pt},
  }
}
\tikzset{
  bb/.style={
    circle, draw=black, line width=0.55pt,
    minimum size=0.72cm,
    font=\small, align=center, inner sep=2pt,
  },
  deadbb/.style={
    bb,
    postaction={pattern=north east lines, pattern color=black!70},
  },
  cfgedge/.style={
    -{Latex[length=4pt,width=3.5pt]}, line width=0.55pt,
  },
  deadedge/.style={
    cfgedge, dashed,
  },
  transformarr/.style={
    -{Latex[length=7pt,width=6pt]}, line width=1.2pt,
  },
}

\usepackage{tcolorbox}
\definecolor{zaccent}{rgb}{0.13,0.36,0.62}

\hypersetup{
  colorlinks = true,
  linkcolor = blue,
  urlcolor  = blue,
  citecolor = blue,
  anchorcolor = blue}

\newtcolorbox{takeawaybox}{
  colback=blue!2!white,    %
  colframe=blue!75!black,  %
  boxrule=0.6pt,           %
  arc=2pt,                 %
  boxsep=2pt,              %
  left=2pt, right=2pt,     %
  top=2pt, bottom=2pt,     %
  before skip=4pt, after skip=4pt,
  fontupper=\small,
  fonttitle=\bfseries,
}

\usepackage{tabularx}
\usepackage{multirow}
\usepackage{array}
\usepackage{booktabs}
\usepackage{colortbl}
\usepackage{siunitx}
\usepackage{fontawesome5} 
\usepackage{stackengine}  
\usepackage{xcolor}       
\newcommand{\mypara}[1]{\noindent{\bf {#1}}}

\newboolean{showcomments}
\setboolean{showcomments}{true}
\setboolean{showcomments}{false}
\ifthenelse{\boolean{showcomments}}
{ \newcommand{\mynote}[3]{
        \fbox{\bfseries\sffamily\scriptsize#1}
{\small$\blacktriangleright$\textsf{\emph{\color{#3}{#2}}}$\blacktriangleleft$}}}
{ \newcommand{\mynote}[3]{}}

\newboolean{showold}
\setboolean{showold}{true}
\setboolean{showold}{false}
\ifthenelse{\boolean{showold}}
{\newcommand{\oldrevision}[3]{%
  \noindent%
  {\color{#3}%
\textbf{\textsf{\scriptsize[#1]~$\blacktriangleright$}}~#2~\textbf{\textsf{\scriptsize$\blacktriangleleft$}}%
  }
}}
{ \newcommand{\oldrevision}[3]{}}

\newboolean{colornew}
\setboolean{colornew}{true}
\setboolean{colornew}{false}
\ifthenelse{\boolean{colornew}}
{}
{ }

\definecolor{verylightgray}{gray}{0.8}

\newcommand{\vspacebeforecaption}{\vspace{0mm}}
\newcommand{\vspaceaftercaption}{\vspace{0mm}}

\usepackage{orcidlink}

\newcommand{\sysname}{\textsc{Zoltraak-sc}\xspace}

\newcommand{\transPushPopPadding}{\texttt{push\_\allowbreak pop\_\allowbreak padding}\xspace}

\newcommand{\transOpcodeMimicry}{\texttt{opcode\_\allowbreak mimicry}\xspace}
\newcommand{\transByteMimicry}{\texttt{byte\_\allowbreak mimicry}\xspace}

\newcommand{\transFakeBranch}{\texttt{fake\_\allowbreak branch}\xspace}
\newcommand{\transJumpdestScatter}{\texttt{jumpdest\_\allowbreak scatter}\xspace}
\newcommand{\transSensitiveGuard}{\texttt{sensitive\_\allowbreak guard}\xspace}
\newcommand{\transSensitiveDilution}{\texttt{sensitive\_\allowbreak dilution}\xspace}
\newcommand{\transLiveNops}{\texttt{live\_\allowbreak nops}\xspace}

\newcommand{\transAddRewrite}{\texttt{add\_\allowbreak rewrite}\xspace}
\newcommand{\transSelectorSplit}{\texttt{selector\_\allowbreak split}\xspace}
\newcommand{\transJumpSplit}{\texttt{jump\_\allowbreak split}\xspace}
\newcommand{\transPushExtend}{\texttt{push\_\allowbreak extend}\xspace}

\newcommand{\datasetPhishingOne}{Phis1\xspace}
\newcommand{\datasetPhishingTwo}{Phis2\xspace}
\newcommand{\datasetRugPull}{RugP\xspace}
\newcommand{\datasetPonzi}{Ponzi\xspace}
\newcommand{\datasetHoneypot}{Honey\xspace}

\tcbuselibrary{listings, skins}
\makeatletter
\lst@Key{linebackgroundcolor}{}{\def\lst@linebgrdcolor{#1}}
\lst@Key{linebackgroundsep}{0pt}{\def\lst@linebgrdsep{#1}}
\lst@Key{linebackgroundwidth}{\linewidth}{\def\lst@linebgrdwidth{#1}}
\lst@Key{linebackgroundheight}{\ht\strutbox}{\def\lst@linebgrdheight{#1}}
\lst@Key{linebackgrounddepth}{\dp\strutbox}{\def\lst@linebgrddepth{#1}}
\lst@Key{linebackgroundcmd}{\color@block}{\def\lst@linebgrdcmd{#1}}
\newcommand\lst@linebgrd{%
  \ifx\lst@linebgrdcolor\empty\else
  \rlap{%
    \lst@basicstyle
    \color{-.}%
    \lst@linebgrdcolor{%
      \kern-\dimexpr\lst@linebgrdsep\relax
      \lst@linebgrdcmd{\lst@linebgrdwidth}{\lst@linebgrdheight}{\lst@linebgrddepth}}%
  }\fi}
\lst@Key{numbers}{none}{%
  \let\lst@PlaceNumber\lst@linebgrd
  \lstKV@SwitchCases{#1}%
  {none:\\%
   left:\def\lst@PlaceNumber{\llap{\normalfont
              \lst@numberstyle{\thelstnumber}\kern\lst@numbersep}\lst@linebgrd}\\%
   right:\def\lst@PlaceNumber{\rlap{\normalfont
              \kern\linewidth \kern\lst@numbersep
              \lst@numberstyle{\thelstnumber}}\lst@linebgrd}%
  }{\PackageError{Listings}{Numbers #1 unknown}\@ehc}}
\makeatother
\definecolor{diffrem-fg}{HTML}{9C0006}
\definecolor{diffadd-fg}{HTML}{276221}
\definecolor{diffrem-bg}{HTML}{FFC7CE}
\definecolor{diffadd-bg}{HTML}{C6EFCE}
\definecolor{listingbg} {HTML}{F8F8F8}
\definecolor{lineno}    {HTML}{AAAAAA}
\definecolor{lstcmt}    {HTML}{6A6A6A}

\lstdefinestyle{evmdiff}{
  basicstyle        = \ttfamily\scriptsize,
  numbers           = left,
  numberstyle       = \tiny\color{lineno},
  numbersep         = 10pt,
  xleftmargin       = 2.5em,
  columns           = fixed,
  keepspaces        = true,
  showstringspaces  = false,
  breaklines        = false,
  aboveskip         = 0pt,
  belowskip         = 0pt,
  morecomment       = [l]{;},
  commentstyle      = \color{lstcmt}\itshape,
  moredelim=**[l][\color{diffrem-fg}]{-},
  moredelim=**[l][\color{diffadd-fg}]{+},
}

\newtcblisting{evmdifflisting}[2]{
  enhanced, listing only,
  listing options={
    style=evmdiff,
    linebackgroundcolor={%
      \foreach \evmlno in {#1}{%
        \ifnum\evmlno=\value{lstnumber}\color{diffrem-bg}\breakforeach\fi}%
      \foreach \evmlno in {#2}{%
        \ifnum\evmlno=\value{lstnumber}\color{diffadd-bg}\breakforeach\fi}%
    },
  },
  colback=listingbg, colframe=gray!45,
  boxrule=0.5pt, arc=2pt,
  left=1pt, right=1pt, top=1pt, bottom=1pt,
}

\DeclareRobustCommand{\faCircledNum}[1]{%
  \stackinset{c}{0pt}{c}{0.5pt}{%
    \color{white}\sffamily\tiny\bfseries #1%
  }{%
    \color{black}\faCircle%
  }%
}

\newcommand{\transIdPushPopPadding}{\faCircledNum{1}\xspace}
\newcommand{\transIdOpcodeMimicry}{\faCircledNum{2}\xspace}
\newcommand{\transIdByteMimicry}{\faCircledNum{3}\xspace}
\newcommand{\transIdFakeBranch}{\faCircledNum{4}\xspace}
\newcommand{\transIdJumpdestScatter}{\faCircledNum{5}\xspace}
\newcommand{\transIdSensitiveGuard}{\faCircledNum{6}\xspace}
\newcommand{\transIdSensitiveDilution}{\faCircledNum{7}\xspace}
\newcommand{\transIdLiveNops}{\faCircledNum{8}\xspace}
\newcommand{\transIdAddRewrite}{\faCircledNum{9}\xspace}
\newcommand{\transIdSelectorSplit}{\faCircledNum{10}\xspace}
\newcommand{\transIdJumpSplit}{\faCircledNum{11}\xspace}
\newcommand{\transIdPushExtend}{\faCircledNum{12}\xspace}
\begin{document}
\bstctlcite{BSTcontrol}
\title{
  \sysname: Adversarial Robustness of ML-Based Detection of Malicious Smart Contracts
  }

\author{\IEEEauthorblockN{Samy Bettaieb\,\orcidlink{0009-0003-8851-9930}\IEEEauthorrefmark{1},
Charles-Henry Bertrand Van Ouytsel\,\orcidlink{0000-0001-5720-6569}\IEEEauthorrefmark{1},
Simon Queyrut\,\orcidlink{0000-0002-1354-9604}\IEEEauthorrefmark{2},\\
Etienne Rivi\`ere\,\orcidlink{0000-0002-4133-394X}\IEEEauthorrefmark{1} and
Valerio Schiavoni\,\orcidlink{0000-0003-1493-6603}\IEEEauthorrefmark{2}}
\IEEEauthorblockA{\IEEEauthorrefmark{1}UCLouvain, Belgium\\
\{samy.bettaieb, charles-henry.bertrand, etienne.riviere\}@uclouvain.be}
\IEEEauthorblockA{\IEEEauthorrefmark{2}University of Neuch\^atel, Switzerland\\
\{simon.queyrut, valerio.schiavoni\}@unine.ch}}

\maketitle

\begin{abstract}
Millions of contracts are deployed on Ethereum every month, and some are malicious by design, e.g., to support rug pulls, phishing, or Ponzi schemes.
They must be detected before users interact with them, and from their deployed bytecode.
Machine learning (ML)-based detectors can do so quickly and inexpensively, yet their robustness to adversarial evasion attacks remains poorly documented.

We present \sysname, an adversarial evaluation framework for ML-based detectors of malicious smart contracts.
\sysname combines twelve behavior-preserving EVM bytecode transforms with four optimization strategies that seek evasion while respecting blockchain constraints such as the contract-size limit.
The strategies operate in an opaque-box setting, guided only by the detector's output.

We evaluate six state-of-the-art detectors on five classification tasks (two for phishing, one each for rug pulls, Ponzi schemes, and honeypots), as well as the LookAhead pipeline (FSE'25).
\sysname evades every detector on over $90$\% of contracts on four of the five tasks, and on $83$--$86$\% for Ponzi schemes, within a few tens of queries on average.
Replaying historical transactions confirms that adversarial samples preserve the behavior of the original contracts, at a limited extra gas cost.
Finally, we evaluate adversarial training and bytecode normalization prior to detection as defenses: we show some detectors become more robust, while others remain fragile.

\end{abstract}

\begin{IEEEkeywords}
Evasion Attacks, Problem-Space Attacks, Opaque-Box Attacks, Smart Contracts, EVM Bytecode
\end{IEEEkeywords}

\IEEEpeerreviewmaketitle

\section{Introduction}
\label{sec:introduction}

Decentralized finance (DeFi) secures over \$80~billion in assets~\cite{defillama}, which attracts contracts written to steal from their users.
Measurement studies report \$190.7~million lost to 37,654 phishing contracts on Ethereum between December 2022 and January 2025~\cite{he2025phishing}, an estimated \$240~million in profit from rug pulls that last less than a day~\cite{cernera2023token}, and over \$17~million invested in 835 Ponzi contracts~\cite{chen2021sadponzi}.
We call these contracts deployed to steal funds, by deceiving users or by exploiting other contracts, \emph{malicious contracts}~\cite{chen2021sadponzi, ren2025lookahead, de2026seeing, sun2025sok, torres2019art, DBLP:conf/ndss/ChenHHL0Z25}.
Once a contract executes, the resulting asset transfers are irreversible, so malicious contracts must be detected between their deployment and their first user interaction, during the \emph{rescue time window}~\cite{zhou2023sok}.

During this time window, a detector sees only the contract's bytecode and its associated deployment transaction metadata, since contracts are deployed as compiled bytecode.
Detection must also keep up with the volume of deployments: 109~million contracts were deployed on Ethereum since its genesis~\cite{etherscan2026charts}, including 8.7~million in the last three months of 2025 alone~\cite{cointtelegraphQ4smartcontracts}.
Manual auditing does not scale to this volume, and rule-based analysis misses new variants. Symbolic-execution detectors~\cite{torres2019art, chen2021sadponzi} explore many execution paths per contract, which is costly at this scale.

As a result, researchers and industry have turned to machine learning (ML) classifiers, which can flag a contract using a single model prediction. Commercial approaches include Hypernative~\cite{hypernative} and Forta, which ran an ML bot that classified newly deployed contracts and prevented hacks worth millions of dollars~\cite{forta2023ml,forta_x_post_2022, forta_x_post_2022b}.
The academic line is open and continues to grow~\cite{zou2025malicious, ren2025lookahead, wang2024skyeye, de2025phishinghook, chen2026ponzihunter, lei2026ponzifusion}.

Authors of malicious contracts have an evident interest in evading these detectors.
In other fields, ML models are repeatedly shown vulnerable to \emph{adversarial examples} (AE)~\cite{carlini2017adversarial, biggio2013evasion, carlini2019evaluating}, which for malware are modified samples that keep their malicious behavior but evade the detector.
For a defender, generating AE serves two purposes: \emph{(i)}~evaluating detector robustness, and \emph{(ii)}~hardening models through adversarial training~\cite{lucas2023adversarial,tsingenopoulos2024train}.
We take this defender's view, and measure how sensitive ML-based detectors are to small changes that keep a contract's behavior, rather than reproduce what an attacker who also controls the source code could do.

Generating an AE means searching for a sequence of behavior-preserving modifications, applied to the bytecode of an original contract until the detector misclassifies it.
For the result to be meaningful, it must be a contract an attacker could deploy that still behaves like the original.

Properties of the Ethereum Virtual Machine (EVM) make such AE hard to build for EVM bytecode.
Usually, modifying a contract means inserting or rewriting code, and any inserted byte shifts the code and jump targets that follow, so execution breaks unless every affected address is repaired.
Most adversarial attacks on Windows PE and Android malware avoid this by adding bytes to regions that never execute~\cite{demetrio2021functionality, song2022mab, pierazzi2020intriguing}, but EVM bytecode is a compact linear sequence with no such regions.
Bytecode is also capped at 24~KB (EIP-170), and every added byte costs \emph{gas}: once at deployment and, if executed, again in each later transaction that calls the contract.
Such transactions also risk exceeding their gas limit and failing.
Unlike Windows and Android programs, however, EVM execution is deterministic given the chain state, so whether a modified contract still behaves like the original can be measured by replaying its transaction history.

To our knowledge, no prior work has tested ML-based detectors of malicious contracts against an attacker who searches for evasive variants of their bytecode.
Transaction-level classifiers can be evaded by editing their input features~\cite{alghuried2024simple, alghuried2026comprehensive, alghuried2026phishinginwonderland}, and graph-based fraud classifiers by adding transactions, with clear-box access to the classifier~\cite{frankart2026feature}, but these detectors act only after the contract has executed.
Source-based approaches modify and recompile the Solidity code~\cite{tong2026reentrancy, chen2026ponzihunter}, so they need the source code of contracts, and they either target the detection of a single vulnerability class or do not adapt to the detector.
Generic bytecode obfuscators (e.g., BOSC~\cite{zhangbytecode2026}, EVeilM~\cite{forissier2024eveilm}) mostly make benign contracts look malicious rather than helping malicious ones evade~\cite{de2026seeing}.

\mypara{Objectives.}
In this work, we investigate the robustness of ML-based detectors of malicious contracts against contracts modified to evade classification while preserving their behavior.
We study four research questions (RQ):

\begin{itemize}[leftmargin=*]
    \item \textbf{RQ1}: How robust are bytecode-based detectors of malicious smart contracts against realistic adversarial transformations?
    \item \textbf{RQ2}: What is the cost of evasion in detector queries, bytecode growth, and runtime gas, measured by replaying past transactions?
    \item \textbf{RQ3}: Which transformations drive evasion, what do successful and failed attacks reveal about classifier strengths and weaknesses, and do AE transfer across classifiers?
    \item \textbf{RQ4}: How much do defenses, i.e., normalizing the bytecode before detection or adversarial training with transformed malicious contracts, improve robustness?
\end{itemize}

\mypara{Contributions.}
We present \sysname, the first EVM bytecode-level framework for evaluating the robustness of ML-based detectors of malicious contracts against problem-space attacks.\footnote{A problem-space attack modifies the contract itself, rather than the features a detector extracts from it~\cite{pierazzi2020intriguing}.}
It edits the deployed bytecode with a catalog of 12~behavior-preserving transforms, repairs every shifted address, and searches for evasion using only the detector's output.
With it, we make the following contributions:
\begin{itemize}[leftmargin=*]
    \item We evaluate six classifier architectures, five from academic work and one derived from the Forta network~\cite{forta2023ml}. We also evaluate the LookAhead pipeline~\cite{ren2025lookahead}, which combines features extracted from the bytecode and the deployment context. Our attacks use four zeroth-order optimization strategies: random search, a multi-armed bandit (MAB), and a genetic algorithm (GA) in soft- and hard-label variants. We compare them with two baselines: recompiling the source with other compiler versions and optimization settings, and the EVeilM-obfuscated contracts released by De Rosa \emph{et al.}~\cite{forissier2024eveilm,de2026seeing}.
    \item We verify that the evasive contracts preserve behavior, and measure their gas consumption, by replaying historical transactions on a fork of the Ethereum mainnet.
    \item We identify which transforms drive evasion against each classifier, and whether evasive contracts transfer across classifiers.
    \item We evaluate defenses such as bytecode normalization before detection and adversarial training, against an attacker who re-attacks the defended detector.\footnote{We show that query rate-limiting is not an effective defense (\S\ref{sec:discussion}).}
\end{itemize}

We release \sysname open-source, together with all the data necessary to reproduce our experiments.\footnote{\url{https://github.com/CloudLargeScale-UCLouvain/zoltraak-sc} and App.~\ref{app:reproducibility}.} Its modular design lets researchers add their own transforms, optimizers, or detectors.

We find all evaluated classifiers to be vulnerable.
Even unguided random search evades at least $80\%$ of samples on $24$ of the $30$ task--classifier pairs, within $4$--$18$ queries, and GA never drops below $82\%$, at the cost of about six times more added bytecode than MAB.
Evasive contracts also transfer across classifier architectures, so an attacker can craft them on a local model instead of querying the deployed one.
Adversarial training and bytecode normalization make the random forest on opcode histograms and the byte-level CNN more robust, while ECA-EfficientNet, which lays the bytes out as an image, remains evadable under both.
These results show that accuracy on clean data says little about how a bytecode detector holds up against evasion, and \sysname lets new detectors be tested against such attacks before they are deployed.

\section{Background} 
\label{sec:background}

We start by providing the relevant background and definitions for \sysname, the Ethereum blockchain context, ML-based detection, and adversarial attacks.

\mypara{Ethereum smart contracts and EVM bytecode.}
Ethereum smart contracts are programs executed by the Ethereum Virtual Machine (EVM) or any EVM-compatible system~\cite{optimism, arbitrum, base_rollup}.
They are written in a high-level language (e.g., Solidity) and compiled to EVM bytecode: a linear sequence of low-level opcodes manipulating a stack, memory, and storage, which developers install on-chain through a dedicated transaction.
Once deployed, the bytecode is immutable, and its execution through \emph{transactions} is deterministic.

The cost of calling smart contracts is controlled by the notion of \emph{gas}.
Every executed opcode consumes gas, with storage operations costing far more than arithmetic or stack ones~\cite{wood2014ethereum}, and the transaction sender pays a fee proportional to the total gas consumed, up to a sender-defined gas limit.
Transactions that exceed this limit or hit an invalid opcode revert all state changes, but are still recorded on-chain, and the consumed gas is not refunded.
A call therefore succeeds only if the sender allows enough gas for the code it executes.

\mypara{Smart-contract threats and ML-based detection.}
Malicious contracts take several forms.
Rug pulls drain liquidity pools after attracting deposits~\cite{sun2025sok}; honeypots accept deposits but block withdrawals~\cite{torres2019art}; Ponzi schemes pay early investors with funds from later ones~\cite{liang2024ponziguard}; and phishing contracts mimic legitimate interfaces to steal funds~\cite{de2025phishinghook}.
ML classifiers are trained on labeled datasets of known malicious contracts to separate them from benign ones~\cite{de2025phishinghook, ren2025lookahead, zou2025malicious}.
Common feature representations include opcode sequences~\cite{de2025phishinghook}, instruction $n$-grams~\cite{zou2025malicious}, control-flow graphs~\cite{de2026seeing}, and other structural program properties~\cite{ren2025lookahead, wang2024skyeye}.

\mypara{Adversarial ML.}
ML systems are vulnerable to \emph{evasion attacks}: inputs modified to cause misclassification while preserving the original semantics~\cite{biggio2013evasion, carlini2017adversarial, carlini2019evaluating}, as demonstrated in computer vision and malware detection~\cite{carlini2017adversarial,demetrio2021adversarial}.

Adversarial attacks in ML can operate in two spaces.
\emph{Feature-space} attacks directly modify the feature vectors used by the classifier without necessarily producing valid inputs in the original domain.
While such attacks are useful for analyzing a model's vulnerabilities, they may not reflect realistic threat models. 
\emph{Problem-space} attacks, by contrast, modify the actual object (in our case, the contract bytecode) and derive the model input from the modified object through the standard feature extraction pipeline~\cite{pierazzi2020intriguing}.
Problem-space attacks are strictly more constrained but also more realistic, as they must produce valid artifacts that keep the original behavior.

Adversarial training, i.e., training the target model on adversarial examples, is a common mitigation.
Tsingenopoulos et al.~\cite{tsingenopoulos2024train} show that retraining on adversarial examples substantially improves malware detector robustness. 
Lucas et al.~\cite{lucas2023adversarial} find that adversarial training remains effective even with examples generated using a small attack budget, and increases the attack effort required for evasion.
However, adversarial training can also reduce accuracy on the unmodified test set (\emph{clean accuracy})~\cite{gilmer2019discussion}, which must hence be re-evaluated.

\mypara{Zeroth-order adversarial attacks.}
Adversarial attacks are categorized by attacker knowledge.
\emph{Clear-box} attacks have full access to model internals and gradients.
\emph{Opaque-box} attacks have no access to model internals.
Among these, \emph{zeroth-order} (gradient-free) methods interact only through queries: submitting inputs, observing outputs, and using this feedback to find evasive inputs.
This matches deployments where detectors are exposed as prediction APIs, and is standard in security assessments~\cite{carlini2019evaluating, demetrio2021functionality, rando2025new}.
\section{Threat Model and Problem Statement} \label{sec:threat-model}

We model an adversary who holds a malicious smart contract and seeks to deploy it without triggering ML-based detection. 
This adversary operates in the problem space, modifying the bytecode itself so that the result is well-formed and callable without errors once deployed on the chain.
Ethereum accepts unreachable code, invalid opcodes and unchecked jump targets at deployment.\footnote{Proposals to enforce such checks have repeatedly failed to reach consensus in the community~\cite{eip7692, updegrave2025glamsterdam, ethdevnet_apr26_checkpoint9}, as we discuss in \Cref{sec:discussion:limitations}.}
We target ML detectors that read this bytecode as deployed.
Following the method proposed by Carlini \emph{et al.}~\cite{carlini2019evaluating}, we characterize the threat model along three axes: adversarial goal, knowledge, and capabilities.
We then list the problem-space constraints and formalize the optimization problem.

\subsection{Adversarial Goal} \label{sec:adv-goal}

The adversary holds a malicious contract whose compiled bytecode $B$ is correctly classified as malicious by a target detector~$D$.
The adversary's goal is to produce a modified bytecode $B'$ that is classified as \emph{benign} by $D$, using transformations that preserve the original behavior within the limits of the execution model.
Since the classifier is binary (malicious vs.\ benign), and the adversary wants a malicious contract classified as benign,
this is a \emph{source-target evasion attack}~\cite{carlini2019evaluating}, in which the adversary fixes both the source class (malicious) and the target class (benign).

The adversary edits the deployed bytecode and needs no source code; for the contracts whose source is available, we measure what recompiling it with other compiler versions and optimization settings achieves (\S\ref{sec:rq1}).

\subsection{Adversarial Knowledge} \label{sec:adv-knowledge}

We assume an opaque-box setting: the adversary has \emph{no access} to the classifier's architecture, weights, training data, or gradients, and we consider evasion at inference time only.
The adversary can only \emph{query} the target detector~$D$ by submitting a bytecode~$B'$ and observing the response.
In practice, the response comes from a detection service that scans submitted bytecode, from a detector that publishes its alerts on newly deployed contracts, or from a local copy of a published model.
We distinguish two settings depending on the level of feedback available: \emph{hard-label}, where only the predicted class is returned, and \emph{soft-label}, where a confidence score is also provided:
\begin{equation}\label{eq:classification}
  D(B') = \begin{cases}
    y & \text{(hard-label)} \\
    (y, c) & \text{(soft-label)}
  \end{cases}
\end{equation}
where $y \in \{\text{malicious}, \text{benign}\}$ and $c \in [0,1]$ is the classifier's malicious-class confidence score, defined regardless of $y$.
Some optimization strategies use only the classifier's predicted label $y$, while others also use the confidence score $c$ to guide the search.
We evaluate both settings to measure the marginal value of the confidence signal. 
This reflects realistic deployment scenarios: some detection services expose a confidence or threat score alongside the classification decision (e.g., Forta~\cite{forta2023ml}), while others may return only a binary alert.

The opaque-box model is strictly more restrictive than clear-box access and reflects the information available to any external user of a production detection system. %
For these reasons, it has been adopted in prior adversarial malware generation work~\cite{anderson2018learning, song2022mab, demetrio2021functionality, ling2024wolf, rando2025new}.
We also consider an adversary who neither queries the target nor knows its architecture, and instead crafts AE against a local model of a different architecture (\S\ref{sec:rq3-transfer}).

We further assume that the adversary:
\begin{itemize}[leftmargin=*]
    \item \textbf{Knows bytecode-based ML detection is used}, but not the specific model family (e.g., random forest, CNN), feature representation (e.g., opcode histogram, raw bytes), or decision threshold.
    \item \textbf{Knows the EVM specification}~\cite{wood2014ethereum, eip170} and can reason about bytecode structure and execution rules.
\end{itemize}

\subsection{Adversarial Capabilities} \label{sec:adv-capabilities}

The adversary can:
\begin{itemize}[leftmargin=*]
    \item \textbf{Query the classifier} and observe~$D(B')$ (\Cref{eq:classification}).
    \item \textbf{Compose transformation sequences} from a finite set of $N$ transforms~$\mathcal{T} = \{t_1, t_2, \ldots, t_N\}$, each mapping a valid EVM bytecode to another valid EVM bytecode and designed to preserve the contract's behavior.
    \item \textbf{Access public data}: smart contract datasets with their public labels, or contracts fetched from the blockchain.
    \item \textbf{Execute candidate bytecode locally} to check that it is deployable and behaves as intended before submitting it to the detector, since the EVM specification is public and interpreters are freely available.
\end{itemize}

\subsection{Problem-Space Constraints} \label{sec:constraints}

Operating in the \emph{problem space}~\cite{pierazzi2020intriguing} imposes hard constraints on any candidate adversarial contract $B'$:

\begin{itemize}[leftmargin=*]
    \item \textbf{Syntactic validity.} $B'$ must be well-formed EVM bytecode: valid opcodes, jump targets that resolve to \texttt{JUMPDEST} instructions, and successful deployment.\footnote{The current EVM accepts bytecodes with invalid opcodes and jump targets, but these will revert upon execution. We evaluate a defender who removes unreachable code before detection in \S\ref{sec:rq4-adv}.}

    \item \textbf{Behavior preservation.} Ideally, for all transaction inputs, $B'$ produces the same return data, storage writes, emitted events, ether transfers, and revert behavior as $B$. In practice it is approximated, since no check can cover every input.
    A real-world adversary only needs to keep the malicious behavior intact, but preserving all observable behavior ensures observed evasions are due to the transforms, not incidental side effects (e.g., more storage writes).

    \item \textbf{Gas.} Every added instruction costs gas when it runs, so the total runtime cost depends on the path a call takes and cannot be read from the bytecode. The limit is set by the caller rather than the attacker, so a transformed contract can exhaust a limit that sufficed for the original. This is a soft constraint: the adversary must keep the added cost small enough that calls which succeeded before still succeed.

    \item \textbf{Size limit (EIP-170)~\cite{eip170}.} Deployed contract bytecode on EVM-compatible systems must not exceed 24KB.
    This imposes a hard upper bound on the total perturbation budget, making the attack a constrained optimization problem. Deployment gas cost is proportional to the bytecode size.
\end{itemize}

These constraints collectively define a tightly bounded attack surface that differs substantially from the Windows PE and Android malware domains, where files can be extended with new sections of arbitrary size~\cite{demetrio2021functionality, song2022mab, pierazzi2020intriguing}.

\subsection{Problem Formulation} \label{sec:formulation}

Let $\mathcal{B}$ denote the space of valid EVM bytecode sequences and $\mathcal{T} = \{t_1, \ldots, t_N\}$ be the set of available transforms.
We write $C : \mathcal{B} \to [0,1]$ for the malicious-class confidence score, i.e., $D(B) = (y, C(B))$ as defined in \Cref{eq:classification}.
A transform sequence of length~$k$ is denoted $\sigma = (\sigma_1, \ldots, \sigma_k) \in \{1, \ldots, N\}^k$, and the resulting bytecode is $B_\sigma \;=\; t_{\sigma_k} \circ \cdots \circ t_{\sigma_1}(B)$.

We define two bytecode sequences as behaviorally equivalent, written $B \equiv B'$, when they produce identical externally observable behavior (return data, revert conditions, storage writes, emitted events, and ether transfers) for all inputs.
The search enforces a checkable approximation of this property; preservation can fail when a contract's behavior depends on its own code length or on code positions (via \texttt{CODESIZE} or \texttt{PC}), which our transforms change. \S\ref{sec:gas} measures how well it holds.

The adversarial objective is:
\begin{equation}\label{eq:objective}
    \min_{\sigma \in \{1, \ldots, N\}^{\leq K}} \; C(B_\sigma)
    \quad \text{subject to} \quad
    \begin{cases}
      |B_\sigma| \leq 24{,}576, \\[2pt]
      B \equiv B_\sigma, \\[2pt]
      B_\sigma \in \mathcal{B},
    \end{cases}
\end{equation}
where $K$ is the maximum transform-sequence length, set by the step budget in \S\ref{sec:design:agents}, and $|\cdot|$ denotes a bytecode size in bytes.
Evasion is achieved as soon as the classifier returns a label flip, $D(B_\sigma) = (\text{benign},\, \cdot\,)$, so the adversary never needs to know the classifier's decision threshold.

\section{The \sysname Framework} \label{sec:design}

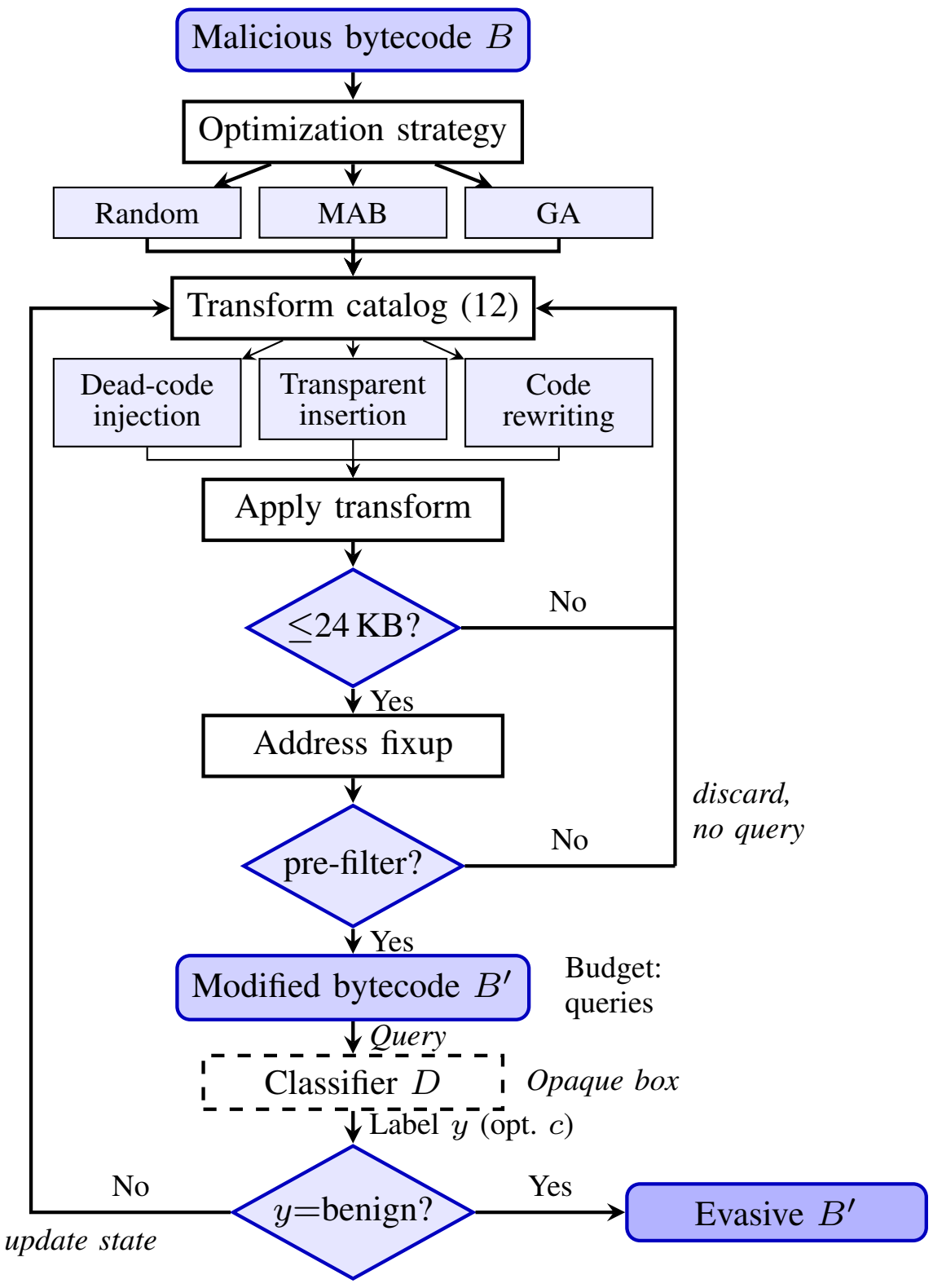
\begin{figure}[t]
\centering
\resizebox{0.92\columnwidth}{!}{%
\begin{tikzpicture}[
   >=stealth,
   node distance=0.26cm and 0.35cm,
   box/.style={
       rectangle, draw, thick,
       minimum width=2.4cm, minimum height=0.38cm,
       font=\footnotesize, align=center,
       fill=white
   },
   smallbox/.style={
       rectangle, draw, thin,
       minimum width=1.5cm, minimum height=0.3cm,
       font=\scriptsize, align=center,
       fill=blue!8
   },
   decision/.style={
       diamond, draw=blue!75!black, thick,
       minimum width=1.2cm, minimum height=0.5cm,
       font=\footnotesize, align=center,
       inner sep=1pt, aspect=1.8,
       fill=blue!10
   },
   io/.style={
       rectangle, draw=blue!75!black, thick, rounded corners=3pt,
       minimum width=2.4cm, minimum height=0.38cm,
       font=\footnotesize, align=center,
       fill=blue!18
   },
   opaque/.style={
       rectangle, draw, thick, dashed,
       minimum width=2.4cm, minimum height=0.38cm,
       font=\footnotesize, align=center,
       fill=white
   },
   annot/.style={
       font=\scriptsize, align=left, text=black
   },
   arr/.style={->, thick},
   every edge quotes/.style={font=\scriptsize, auto}
]

\node[io] (input) {Malicious bytecode $B$};

\node[box, below=0.22cm of input] (strategy) {Optimization strategy};

\node[smallbox, below=0.18cm of strategy, xshift=-1.65cm] (rand) {Random};
\node[smallbox, below=0.18cm of strategy] (mab) {MAB};
\node[smallbox, below=0.18cm of strategy, xshift=1.65cm] (ga) {GA};

\node[box, below=0.30cm of mab] (transform) {Transform catalog (12)};

\node[smallbox, below=0.14cm of transform, xshift=-1.65cm] (cat1) {Dead-code\\[-1pt]injection};
\node[smallbox, below=0.14cm of transform] (cat2) {Transparent\\[-1pt]insertion};
\node[smallbox, below=0.14cm of transform, xshift=1.65cm] (cat3) {Code\\[-1pt]rewriting};

\node[box, below=0.30cm of cat2] (apply) {Apply transform};

\node[decision, below=0.20cm of apply] (sizechk) {$\leq$24\,KB?};
\node[box, below=0.20cm of sizechk] (fixup) {Address fixup};
\node[decision, below=0.20cm of fixup] (screen) {pre-filter?};

\node[io, below=0.2cm of screen] (bprime) {Modified bytecode $B'$};

\node[opaque, below=0.26cm of bprime] (classifier) {Classifier $D$};

\node[annot, right=0.05cm of classifier.east] {\itshape Opaque box};

\node[decision, below=0.26cm of classifier] (decide) {$y{=}$benign?};

\node[io, right=1.2cm of decide, fill=blue!30] (success) {Evasive $B'$};

\draw[arr] (input) -- (strategy);
\draw[arr] (strategy) -- (rand);
\draw[arr] (strategy) -- (mab);
\draw[arr] (strategy) -- (ga);

\draw[arr] (rand.south) -- ++(0,-0.10) -| (transform);
\draw[arr] (mab) -- (transform);
\draw[arr] (ga.south) -- ++(0,-0.10) -| (transform);

\draw[thin,->] (transform) -- (cat1);
\draw[thin,->] (transform) -- (cat2);
\draw[thin,->] (transform) -- (cat3);

\draw[thin,->] (cat1.south) -- ++(0,-0.10) -| (apply);
\draw[thin,->] (cat2) -- (apply);
\draw[thin,->] (cat3.south) -- ++(0,-0.10) -| (apply);

\draw[arr] (apply) -- (sizechk);
\draw[arr] (sizechk) -- node[right, font=\scriptsize] {Yes} (fixup);
\draw[arr] (fixup) -- (screen);
\draw[arr] (screen) -- node[right, font=\scriptsize] {Yes} (bprime);

\draw[arr] (bprime) -- node[right, annot] {\emph{Query}} (classifier);

\draw[arr] (classifier) -- node[right, annot] {Label $y$ (opt.\ $c$)} (decide);

\draw[arr] (decide) -- node[above, font=\scriptsize] {Yes} (success);

\draw[arr] (decide.west) -- node[above, font=\scriptsize] {No} ++(-1.6,0)
   node[annot, below, xshift=0.4cm] {\emph{update state}}
   |- (transform.west);

\path (decide.east) ++(1.6,0) coordinate (rjx);
\coordinate (rj) at (rjx |- screen.east);
\draw[thick] (screen.east)  -- node[above, font=\scriptsize] {No} (rj);
\draw[thick] (sizechk.east) -- node[above, font=\scriptsize] {No} (sizechk.east -| rj);
\draw[arr] (rj) |- (transform.east);
\node[annot, align=left, above right=0.05cm and 0.02cm of rj] {\emph{discard,}\\\emph{no query}};

\node[annot, right=0.15cm of bprime.east, text width=1.5cm] {Budget: queries};

\end{tikzpicture}%
}%
\vspacebeforecaption
\caption{Attack pipeline: An optimizer iteratively applies behavior-preserving transforms to a malicious contract~$B$ until the opaque-box classifier~$D$ labels it benign or the budget is exhausted. Candidates exceeding the size limit or failing the pre-filter are discarded without a query.}
\label{fig:pipeline}
\vspaceaftercaption
\end{figure}

We present the design of \sysname: its catalog of behavior-preserving bytecode transforms (\S\ref{sec:design:transformations}), how they preserve behavior (\S\ref{sec:design:func-preservation}), and the optimization strategies (\S\ref{sec:design:agents}).
\Cref{fig:pipeline} illustrates the end-to-end attack pipeline.

\subsection{Adversarial Transform Catalog} \label{sec:design:transformations}

We implement 12 behavior-preserving bytecode transforms organized into three categories: \emph{dead-code injection}, \emph{transparent insertion}, and \emph{code rewriting}.
Two transforms come from EVeilM~\cite{forissier2024eveilm} (\transSelectorSplit, \transJumpSplit), \transAddRewrite\ rewrites the same instruction as EVeilM with a different construction, and the other nine were designed for this work.

The design of each transform is driven by the different signals used by existing classifiers.
Opcode-histogram classifiers learn frequency distributions over opcode bytes; byte-level models learn raw byte $n$-grams; and graph-based models learn control-flow structures.

\definecolor{verylightgray}{gray}{0.95}
\newcolumntype{L}[1]{>{\raggedright\arraybackslash}p{#1}}
\newcolumntype{R}[1]{>{\raggedleft\arraybackslash}p{#1}}
\newcolumntype{Y}{>{\raggedright\arraybackslash}X}
\begin{table}[!t]
\setlength{\tabcolsep}{0pt}
\setlength\extrarowheight{0pt}
\centering
\scriptsize
\renewcommand{\arraystretch}{1.05}
\caption{
Catalog of 12 behavior-preserving bytecode transforms. \emph{Added bytes} is per occurrence (/oc.) or per unit where marked.
$^\dagger$Estimated runtime gas per transaction~\cite{wood2014ethereum}: zero for dead-code injection, whose payload is unreachable; small for the reachable no-ops of transparent insertion; per-instruction for code rewriting. Deployment adds $200$~gas per added byte; this cost is paid only once.
}

\label{tab:transforms}
\begin{tabularx}{\columnwidth}{@{}c L{2.6cm} L{1.4cm} @{\hspace{4pt}} Y R{1.15cm}@{}}
\toprule
     & \textbf{Transform} & \textbf{Added bytes} & \textbf{Perturbed Signal} & \textbf{Gas$^\dagger$} \\
\specialrule{\lightrulewidth}{0pt}{0pt}
\rowcolor{verylightgray} \multicolumn{5}{c}{\rule[-3pt]{0pt}{9.6pt}\emph{Category: dead-code injection}} \\
\transIdPushPopPadding
  & \transPushPopPadding
  & ${\leq}$325\,B
  & PUSH/POP frequency
  & 0 \\
\transIdOpcodeMimicry
  & \transOpcodeMimicry
  & ${\leq}$1{,}505\,B
  & Full histogram $\to$ benign
  & 0 \\
\transIdByteMimicry
  & \transByteMimicry
  & ${\leq}$1{,}505\,B
  & Byte histogram $\to$ benign
  & 0 \\
\specialrule{\lightrulewidth}{0pt}{0pt}
\rowcolor{verylightgray} \multicolumn{5}{c}{\rule[-3pt]{0pt}{9.6pt}\emph{Category: transparent insertion}} \\
\transIdFakeBranch
  & \transFakeBranch
  & 96\,B
  & CFG complexity, JUMPDEST freq.
  & ${\leq}$216 \\
\transIdJumpdestScatter
  & \transJumpdestScatter
  & 30\,B
  & Byte $n$-gram alignment
  & ${\leq}$30 \\
\transIdSensitiveGuard
  & \transSensitiveGuard
  & 7\,B/oc.
  & Context around dangerous ops
  & ${\leq}$17/oc. \\
\transIdSensitiveDilution
  & \transSensitiveDilution
  & 47\,B/oc.
  & Dangerous opcode prominence
  & ${\leq}$28/oc. \\
\transIdLiveNops
  & \transLiveNops
  & 2\,B/inj.
  & Byte $n$-grams (live code)
  & $+$4--5/oc. \\
\specialrule{\lightrulewidth}{0pt}{0pt}
\rowcolor{verylightgray} \multicolumn{5}{c}{\rule[-3pt]{0pt}{9.6pt}\emph{Category: code rewriting}} \\
\transIdAddRewrite
  & \transAddRewrite
  & 12\,B/\textsc{add}
  & Byte $n$-grams (arithmetic)
  & $+$29/\textsc{add} \\
\transIdSelectorSplit
  & \transSelectorSplit
  & 6\,B/sel.
  & Dispatcher byte patterns
  & $+$6/sel. \\
\transIdJumpSplit
  & \transJumpSplit
  & 3\,B/jump
  & Jump address patterns
  & $+$6/jump \\
\transIdPushExtend
  & \transPushExtend
  & 1\,B/\texttt{PUSH}
  & Opcode byte identity
  & 0 \\
\bottomrule
\end{tabularx}
\end{table}

\Cref{tab:transforms} summarizes all transforms with their estimated bytecode size, gas overhead per occurrence, and targeted classifier signal. 
\Cref{fig:transforms} illustrates their principles.

\subsubsection{Dead-code injection (3 transforms)}
These transforms insert unreachable code (after a terminating opcode) without modifying any executed instruction. %

\mypara{NOP-based dead code.}
\transPushPopPadding inserts 5~blocks of 20~no-operation pairs (\texttt{PUSH}/\texttt{POP}) into unreachable regions of the bytecode, identified as positions immediately following a terminating opcode.
\texttt{PUSH}/\texttt{POP} opcodes are extremely common in benign Solidity-compiled contracts to manage local variables on the stack.
Their injection shifts the contract's opcode frequency distribution in this direction.

\mypara{Targeted opcode injection.}
\transOpcodeMimicry is adaptive: it identifies the opcodes underrepresented relative to a precomputed benign profile and injects exactly those into a dead-code envelope (i.e., an unconditional jump that skips the payload).
The injected pattern therefore depends on the contract (\Cref{fig:histogram}).

\mypara{Byte-profile mimicry.}
\transByteMimicry is the byte-level analog of \transOpcodeMimicry: it computes which raw byte values are underrepresented compared to a precomputed benign byte distribution, then injects exactly those bytes inside a dead-code envelope. Being unreachable, these bytes need not disassemble to valid opcodes.

\subsubsection{Transparent insertion (5 transforms)}
These transforms insert stack-neutral sequences of opcodes (i.e., that leave the stack in its prior state) at reachable locations.
Any branches they contain are never taken. %

\begin{figure}[!t] \centering
\begin{subfigure}[b]{0.48\linewidth}   \centering   \resizebox{\linewidth}{!}{%

\begin{tikzpicture}
\begin{axis}[     histbase,     name   = malAxis,     at     = {(-0.30cm,0)},     anchor = outer north west,     title  = {\huge $B$~(malicious)},     title style = {yshift=0pt},     width  = 4.59cm,     height = 4.5cm,     bar width = 10pt,     yticklabels = {       \texttt{SSTORE},\texttt{CALL},\texttt{JUMPI},       \texttt{ADD},\texttt{PUSH2},\texttt{PUSH1}},     yticklabel style = {       font=\LARGE, text width=2.15cm, align=right, anchor=east, xshift=-3.5pt},     xticklabel style = {font=\LARGE},     xlabel     = {\LARGE norm.\ freq.},    ]      \addplot[draw=black, line width=0.4pt, fill=black!80]        coordinates {(0.09,1)(0.11,2)(0.13,3)(0.07,4)(0.06,5)(0.15,6)};
\end{axis}
\begin{axis}[      histbase,      name   = benAxis,      at     = {(malAxis.outer south west)},      anchor = outer north west,      yshift = -0.5cm,      title  = {\huge $\bar{B}$~(benign)},      title style = {yshift=0pt},      width  = 4.59cm,      height = 4.5cm,      bar width = 10pt,      yticklabels = {        \texttt{SSTORE},\texttt{CALL},\texttt{JUMPI},        \texttt{ADD},\texttt{PUSH2},\texttt{PUSH1}},      yticklabel style = {        font=\LARGE, text width=2.15cm, align=right, anchor=east, xshift=-3.5pt},      xticklabel style = {font=\LARGE},      xlabel     = {\LARGE norm.\ freq.},    ]      \addplot[draw=black, line width=0.4pt, fill=white]        coordinates {(0.03,1)(0.04,2)(0.05,3)(0.11,4)(0.13,5)(0.22,6)};
\end{axis}     \coordinate (conv) at      ($(malAxis.east)!0.5!(benAxis.east) + (1.20cm, 0)$);     \draw[semithick] (malAxis.east) -- (conv);    \draw[semithick] (benAxis.east) -- (conv);    \fill[black] (conv) circle (1.4pt);
\begin{axis}[      xbar stacked,      bar width  = 10pt,      name       = advAxis,      at         = {($(conv) + (1.10cm, 0)$)},      anchor     = outer west,      width      = 4.59cm,      height     = 4.5cm,      ytick      = {1,2,3,4,5,6},      yticklabels = {,,,,,},      xmin=0, xmax=0.27,      xtick      = {0, 0.10, 0.20},      xticklabel = {$\pgfmathprintnumber{\tick}$},      xticklabel style = {font=\LARGE},      xlabel     = {\LARGE norm.\ freq.},      xlabel style = {font=\LARGE, yshift=2pt},      xmajorgrids = true,      grid style = {dotted, gray!50},      axis line style = {line width=0.4pt},      tick style = {line width=0.4pt, color=black},      enlarge y limits = 0.08,      clip       = false,      title      = {\huge Modified~$B^{'}$},      title style = {yshift=0pt},    ]      \addplot[draw=black, line width=0.4pt, fill=black!80]        coordinates {(0.09,1)(0.11,2)(0.13,3)(0.07,4)(0.06,5)(0.15,6)};       \addplot[        draw=black, line width=0.4pt, fill=white,        postaction={pattern=north east lines, pattern color=black}      ] coordinates {(0.00,1)(0.00,2)(0.00,3)(0.04,4)(0.07,5)(0.07,6)};
\end{axis}     \draw[-{Latex[length=5pt,width=4pt]}, semithick]      (conv) -- (advAxis.outer west);     \node[      anchor  = north,      at      = {($(malAxis.outer south)!0.5!(advAxis.outer south) + (2.4cm,-2.65cm)$)},      inner sep = 3pt,      draw    = black,      draw opacity = 0.4,      line width   = 0.4pt,      fill    = white,    ] (leg) {%
      \huge
\begin{tabular}{@{}l@{\hspace{3pt}}l@{\hspace{8pt}}l@{\hspace{3pt}}l@{}}        \tikz{\draw[black,line width=0.4pt](0,0) rectangle (0.30cm,0.22cm);              \fill[black!80](0,0) rectangle (0.30cm,0.22cm);}        & Original        & \tikz{\draw[black,line width=0.4pt](0,0) rectangle (0.30cm,0.22cm);                \fill[white](0,0) rectangle (0.30cm,0.22cm);                \fill[pattern=north east lines,pattern color=black]                     (0,0) rectangle (0.30cm,0.22cm);}        & Injected \\        \tikz{\draw[black,line width=0.4pt](0,0) rectangle (0.30cm,0.22cm);}        & Target \\
\end{tabular}%
    };
\end{tikzpicture}   }%
   \subcaption{\transOpcodeMimicry}
\label{fig:histogram}
\end{subfigure} \hfill
\begin{subfigure}[b]{0.48\linewidth}   \centering   \resizebox{\linewidth}{!}{%

\begin{tikzpicture}[     bb/.append style={font=\LARGE, minimum size=0.62cm, inner sep=1.5pt},     deadbb/.append style={font=\LARGE, minimum size=0.62cm, inner sep=1.5pt}   ]  \node[bb] (Bin) at (0, 2.5)                                {$b_1$}; \node[bb] (B1)  [below=0.7cm of Bin]                       {$b_2$}; \node[bb] (B2)  [below=0.7cm of B1]                        {$b_3$}; \node[bb] (B3)  [below left=0.8cm  and 0.6cm of B2]        {$b_4$}; \node[bb] (B4)  [below right=0.8cm and 0.6cm of B2]        {$b_5$};  \draw[cfgedge] (Bin) -- (B1); \draw[cfgedge] (B1)  -- (B2); \draw[cfgedge] (B2)  -- (B3); \draw[cfgedge] (B2)  -- (B4); \draw[cfgedge] (B3.north) to[out=90, in=210] (B2.south west);
\begin{scope}[on background layer]   \node[     draw=black!35, line width=0.4pt, rounded corners=3pt,     fill=black!02,     fit=(Bin)(B1)(B2)(B3)(B4),     inner sep=6pt,   ] (origbox) {};
\end{scope}  \node[font=\Huge\bfseries, anchor=base] at (origbox.north) [yshift=10pt]   {Original CFG};  \node[bb] (Bin2) at (5.5, 2.5)                             {$b_1$}; \node[bb] (B12)  [below=0.7cm of Bin2]                     {$b_2$}; \node[bb] (Bc)   [below=0.7cm of B12]                      {$b_2*$}; \node[bb] (B22)  [below=0.7cm of Bc]                       {$b_3$}; \node[bb] (B32)  [below left=0.8cm  and 0.6cm of B22]      {$b_4$}; \node[bb] (B42)  [below right=0.8cm and 0.6cm of B22]      {$b_5$};  \node[deadbb] (BD) [right=1.0cm of Bc]                     {$b_\delta$};  \draw[cfgedge] (Bin2) -- (B12); \draw[cfgedge] (B12)  -- (Bc); \draw[cfgedge] (Bc)   -- (B22); \draw[cfgedge] (B22)  -- (B32); \draw[cfgedge] (B22)  -- (B42); \draw[cfgedge] (B32.north) to[out=90, in=210] (B22.south west);  \draw[deadedge] (Bc.east) -- (BD.west)   node[midway, above=2pt, font=\Huge] {};
\begin{scope}[on background layer]   \node[     draw=black!35, line width=0.4pt, rounded corners=3pt,     fill=black!02,     fit=(Bin2)(B12)(Bc)(B22)(B32)(B42)(BD),     inner sep=6pt,   ] (advbox) {};
\end{scope}  \node[font=\Huge\bfseries, anchor=base] at (advbox.north) [yshift=10pt]   {Altered CFG};  \draw[transformarr]   ($(origbox.east)+(0.25cm,0)$) -- ($(advbox.west)-(0.25cm,0)$);  \node[   anchor=north,   at={($(origbox.south)!0.5!(advbox.south)+(-0.8cm,-1cm)$)},   inner sep=5pt,   draw=black, draw opacity=0.4, line width=0.4pt, fill=white, ] {   \huge
\begin{tabular}{@{}l@{\hspace{4pt}}l@{\hspace{10pt}}l@{\hspace{4pt}}l@{}}     \tikz[baseline=-1pt]{\draw[cfgedge](0,0)--(0.5cm,0);}     & Original edge &     \tikz[baseline=-1pt]{\draw[deadedge](0,0)--(0.5cm,0);}     & Never-taken \\[3pt]     \tikz{\node[bb, minimum size=0.28cm, inner sep=0pt, font=\large]{};}     & Basic block &     \tikz{\node[deadbb, minimum size=0.28cm, inner sep=0pt, font=\large]{};}     & Dead block ($b_\delta$)
\end{tabular} };
\end{tikzpicture}   }%
   \subcaption{\transFakeBranch}
\label{fig:transform-d}
\end{subfigure}
\caption{Examples of behavior-preserving bytecode transforms used by \sysname.   (a)~\transOpcodeMimicry shifts the opcode histogram of a malicious contract;   (b)~\transFakeBranch alters the CFG structure.}
\label{fig:transforms}
\end{figure}
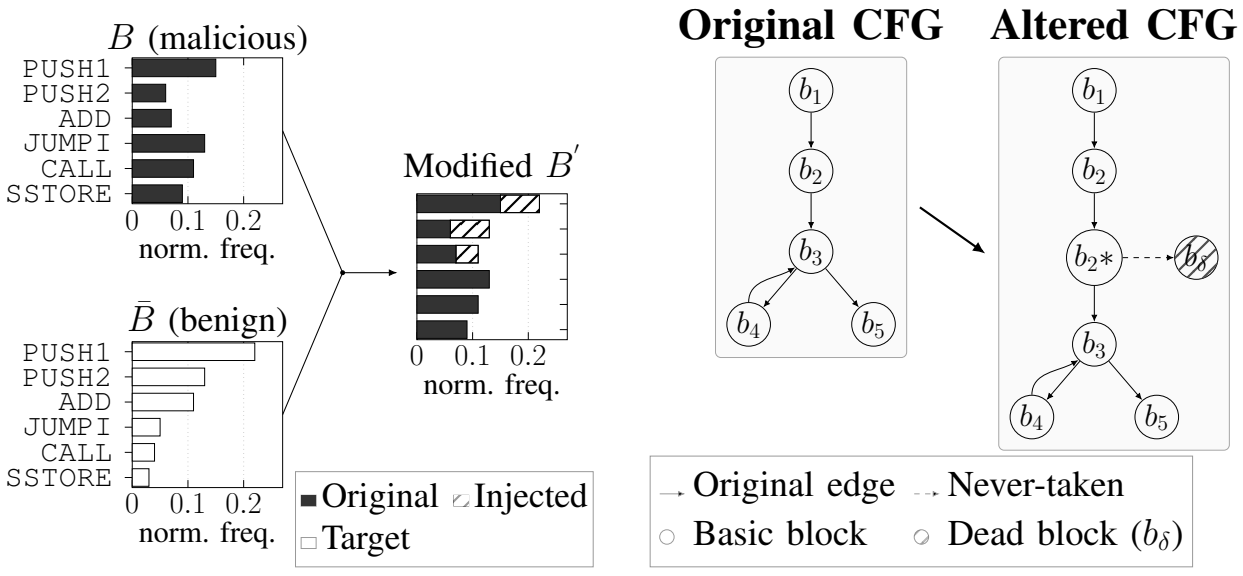

\mypara{Control-flow augmentation.}
\transFakeBranch inserts fake cont\-rol-flow structures: a conditional jump (\texttt{JUMPI}) and its target (\texttt{JUMPDEST}, a marker for a valid jump target). %
The condition is hardcoded to zero, so the jump is never taken. %
The control-flow graph (CFG) builders we target do not evaluate branch conditions, so the unreachable edge still enters the graph; constant propagation would remove it (\Cref{fig:transform-d}).

\mypara{Spatial displacement.}
\transJumpdestScatter inserts 30 \texttt{JUMPDEST} opcodes distributed across the contract.
Each insertion shifts all subsequent bytes by one position. %

\mypara{Sensitive opcode wrapping.}
Although they have legitimate uses, some specific opcodes, which we call \emph{sensitive}, are often observed in malicious contracts.
\texttt{SELFDESTRUCT} destroys a contract and sends its ETH to a target address, which is often observed in rug pulls or honeypots.
\texttt{DELEGATECALL} executes code from another contract in the caller's context, as in proxy patterns, obfuscation, or logic injection.
\transSensitiveGuard surrounds each with a \texttt{JUMPI} and \texttt{JUMPDEST} whose condition is always false, so the pattern resembles a standard access-control check. %

\mypara{Sensitive opcode dilution.}
\transSensitiveDilution follows the same logic as \transSensitiveGuard\ and additionally inserts \emph{shadow blocks} (short sequences of benign opcodes in dead-code envelopes) near each sensitive opcode.

\mypara{Live-code insertion.}
\transLiveNops draws from a fixed palette of five stack-neutral two-byte sequences that push one value and immediately pop it (\texttt{DUP1;POP}, \texttt{ADDRESS;POP}, \texttt{CALLDATASIZE;POP}, \texttt{CODESIZE;POP}, \texttt{GAS;POP}).
It inserts one of them, chosen at random, after every \texttt{PUSH}$n$, \texttt{DUP}$n$, or arithmetic/comparison instruction in the live code. The varied bytes keep a byte-level classifier from keying on one repeated pattern, unlike \transPushPopPadding, which shifts a single opcode's frequency.

\subsubsection{Code rewriting (4 transforms)}
These transforms replace EVM instructions with equivalent sequences. 

\mypara{Arithmetic rewriting.}
\transAddRewrite replaces each \texttt{ADD} with an 11-opcode sequence computing the same 256-bit result via the two's-complement identity $a+b \equiv a-(\lnot b+1)$.
EVeilM~\cite{forissier2024eveilm} also rewrites \texttt{ADD}, with a shorter stack-reordering construction; our form produces different byte patterns.

\mypara{Function selector splitting.}
\transSelectorSplit (from EVeilM~\cite{forissier2024eveilm}) targets function selectors: the 4-byte constants that a contract's dispatcher compares with the first 4 bytes of the calldata to route each call to its function.
It splits each constant into two random values summing to it, replacing the constant with two \texttt{PUSH} instructions and one \texttt{ADD}, so the selector no longer appears literally in the bytecode.
It applies only where the contract uses the canonical Solidity selector-check sequence.

\mypara{Jump constant splitting.}
\transJumpSplit (also from EVeilM~\cite{forissier2024eveilm}) applies the same constant-splitting principle as \transSelectorSplit to jump destination addresses: each \texttt{PUSH}\textit{n} constant preceding a \texttt{JUMPI} is replaced by two values recombined via \texttt{ADD} at runtime.

\mypara{Opcode extension.}
\transPushExtend replaces each \texttt{PUSH}\textit{n} instruction with \texttt{PUSH}\textit{(n+1)} by prepending a zero byte to the immediate operand.
The pushed value is unchanged, but the opcode changes: \texttt{PUSH1}, byte \texttt{0x60}, becomes \texttt{PUSH2}, byte \texttt{0x61}.

\subsection{Preserving Behavior} \label{sec:design:func-preservation}

All 12 transforms are designed to preserve the original contract's behavior, and each of the three categories does so differently.

\begin{enumerate}[leftmargin=*]
    \item \textbf{Dead-code injection.} Injected code is wrapped in an unreachable envelope, placed only at \emph{safe offsets} immediately after terminating opcodes (\texttt{STOP}, \texttt{JUMP}, \texttt{RETURN}, \texttt{REVERT}), so no execution path can reach it.

    \item \textbf{Transparent insertion.} Insertions are stack-neutral and never branch, so they have no observable effect.

    \item \textbf{Code rewriting.} Executed instructions are rewritten to compute the same result, such as padding a \texttt{PUSH} with leading zeros or replacing an instruction or a constant with an equivalent sequence of instructions.
\end{enumerate}

\mypara{Address fixup.}
Insertions and rewrites shift every byte that follows the edit, which would invalidate any absolute address embedded earlier in the bytecode.
Two opcodes consume such addresses: \texttt{JUMP}/\texttt{JUMPI} (jump targets) and \texttt{CODECOPY} (source offsets).
In both cases, an earlier \texttt{PUSH}\textit{n} places the address on the stack. But EVM bytecode is untyped: nothing distinguishes an address from any other constant, and value alone does not separate them, since a data constant can equal a \texttt{JUMPDEST} offset.
Bytecode patchers such as Elysium~\cite{ferreira2022elysium} update every \texttt{PUSH} whose value equals a moved \texttt{JUMPDEST} offset, which can also change a data constant with that value.
A per-block stack simulation on the original bytecode therefore follows each \texttt{PUSH} to the opcode that consumes it. A constant reaching a \texttt{JUMP} or \texttt{JUMPI} is an address, and one consumed by an arithmetic or memory operation is data.
Constants proven to be data are left in place, and the rest are relocated, including those computed at runtime, which cannot be resolved statically.
Jumps therefore stay valid. The only exception is an unresolved data constant whose value equals a \texttt{JUMPDEST} offset, which never broke a contract in our experiments.
\transJumpSplit additionally splits a target into two operands recombined at runtime; a dedicated detector keeps the pair anchored to its \texttt{JUMPDEST} through later insertions.

\mypara{Protected regions.}
Fixing the \texttt{CODECOPY} offset is not enough, because the contract also reads the bytes it copies.
Inserting code inside the copied range would corrupt the data the contract reads at runtime.
For each \texttt{CODECOPY} we therefore resolve its \texttt{(offset,\,size)}, either as static \texttt{PUSH} constants or, for tail data, as \texttt{CODESIZE\,$-$\,K}, and exclude that range from every transform's allowed insertion positions.

\mypara{Consistency pre-filter.}
Because the fixup cannot be proven complete, a fast pre-filter checks each candidate rather than assuming the fixup succeeded.
A small stateless EVM runs the original and the candidate on the same inputs, namely empty calldata and each function selector the contract's dispatcher recognizes.
All external and environment operations (calls, storage, balances) are stubbed identically on both sides, so any difference is due to the transformation.
The filter then compares their halt reason (stop, return, revert, or invalid jump) and their return data, and keeps a candidate only if these match on every input; otherwise the search discards it and continues from the last accepted state.
Being stateless, the filter observes neither storage writes, logs, nor gas, and it exercises dispatcher entry points rather than real transactions.
It removes candidates with obviously broken behavior; it does not establish the equivalence defined in \S\ref{sec:formulation}.
We measure how much divergence survives it in \S\ref{sec:gas}, by replaying the attack's outputs against historical mainnet state and transactions.

\subsection{Optimization Strategies} \label{sec:design:agents}

Table~\ref{tab:strategies} summarizes our four optimization strategies. None of them computes a gradient, of $D$ or of a surrogate; they only query the classifier.
We distinguish two families based on how they search the transform space:
\emph{Sequential strategies} select one transform per iteration, apply it, query the classifier, and use the feedback to inform the next choice.
\emph{Population-based strategies} evolve a population of candidate transform sequences over generations.

\newcolumntype{Y}{>{\raggedright\arraybackslash}X}
\newcolumntype{C}[1]{>{\centering\arraybackslash}p{#1}}

\begin{table}[t!]
\centering
\scriptsize
\setlength{\tabcolsep}{4pt}
\setlength\extrarowheight{-1pt}
\caption{Optimization strategies. Q/iter: queries per iteration. Feedback: Hard = label only; Soft = label + confidence. $^\ast$Soft-label strategies are also evaluated under hard labels.}
\label{tab:strategies}
\begin{tabularx}{\columnwidth}{@{}Y Y C{1.7cm} Y Y@{}}
\toprule
\textbf{Strategy} & \textbf{Family} & \textbf{Q/iter, default} & \textbf{Feedback} & \textbf{Ref.} \\
\midrule
Random & Sequential & 1 & Hard & --- (baseline) \\
MAB    & Sequential & 1 & Hard & \cite{song2022mab} \\
GA     & Population & $p=30$ & Soft$^\ast$ & \cite{demetrio2021functionality} \\
\bottomrule
\end{tabularx}
\end{table}

\mypara{Random baseline.}
The Random baseline selects a transform uniformly at random at each step and applies it. It performs no learning and issues one query per step.

\mypara{Multi-armed bandit (MAB).}
MAB keeps, for each transform, a Beta distribution that estimates its probability of leading to evasion.
At each step, it draws one value from each distribution and applies the transform with the highest draw.
After querying the classifier, it updates the chosen transform's Beta parameters: $\alpha_t + 1$ on evasion, $\beta_t + 1$ on failure, where $\alpha_t, \beta_t$ are the parameters for transform $t$.
These distributions are kept from one contract to the next within a run.
Once a candidate evades, MAB replays the sequence without each transform in turn and keeps only those whose removal restores detection~\cite{song2022mab}. This shortens the sequence and the gas it costs.

\mypara{Genetic Algorithm (GA).}
GA maintains a population of $p$ transform sequences (chromosomes), each of fixed length $L$.
At each generation, GA evaluates every candidate by applying its $L$-transform sequence to the original bytecode and issuing one classifier query per candidate, then selects the fittest (lowest classifier confidence) and produces offspring via crossover and mutation.
The process repeats until evasion is found or the query budget is exhausted.
We evaluate GA under both soft-label (GA-soft) and hard-label (GA-hard) settings; under hard labels, the fitness is the label itself ($1$ if malicious, $0$ if benign), as done by Demetrio \textit{et al.}~\cite{demetrio2021functionality}.

\mypara{Query budget.}
For \emph{sequential} strategies (Random, MAB), each step applies one transform and issues exactly one classifier query, so a step budget of $T$ is equivalent to $T$ classifier queries; the attack stops at the first benign label.
We use $T{=}30$, small enough to remain practical under query-constrained settings; larger values yielded little additional evasion in preliminary runs.
For the \emph{population-based} strategy (GA), one chromosome evaluation is one classifier query but applies up to $L$ transforms to produce the candidate bytecode.
We adopt the GAMMA configuration~\cite{demetrio2021functionality} ($p{=}30$, $L{=}30$) and cap evaluations at $Q_{\text{GA}}{=}500$, since equalizing total queries would leave GA fewer than two generations.
A candidate that exceeds the EIP-170 limit, or that the pre-filter rejects, is discarded locally at no query cost, since the adversary runs both checks on its own machine.
Every reported evasion therefore fits the EIP-170 limit and has passed the pre-filter.

\section{Evaluation} \label{sec:eval}

Our evaluation answers the four research questions from \Cref{sec:introduction}, on the six classifiers presented below and the four optimization strategies (Random, MAB, GA-soft, GA-hard) of \Cref{sec:design:agents}.

\subsection{Classifiers} \label{sec:design:classifiers}

All classifiers take the runtime bytecode as input.
Together, they cover four views of this bytecode: opcode statistics (HSC, Forta), raw bytes (CNN), an image built from the bytes (ECA), and the control-flow graph (GCN, GAT).
We implement all six in \sysname behind a common interface, following the published description of each, and train them on the same train--test data splits. Other detectors can be added through the same interface.

\mypara{Opcode-histogram random forest (HSC)}~\cite{de2025phishinghook, de2026seeing}.
This classifier disassembles runtime bytecode into an opcode sequence, drops operands, and builds a 256-dimensional frequency histogram over all opcode byte values (0x00--0xFF), on which a Random Forest is trained.

\mypara{Forta $n$-gram}~\cite{forta2023ml,forta_bot}.
Forta ran and documented this model in production on newly deployed contracts. Other deployed detectors are proprietary and undocumented, so it is the only one we could reproduce.
It disassembles runtime bytecode into an opcode sequence, computes TF-IDF features over opcode $n$-grams ($n \in \{1,2,3,4\}$), and classifies with a linear SGD model (logistic loss).
Unlike HSC's unigram frequencies, this model captures short opcode sequences.

\mypara{CNN for bytecode}~\cite{catanzaro2018malware}.
This classifier treats the runtime bytecode as a raw sequence of unsigned bytes (0--255), padded or truncated to the full EIP-170 limit (24\,576~bytes).
Each byte is mapped through a learned embedding, followed by three 1D convolutional layers and global max-pooling.
It is inspired by the MalConv~\cite{catanzaro2018malware} architecture for PE malware detection, adapted to the EVM domain.

\mypara{ECA-EfficientNet}~\cite{zhou2023detection, de2025phishinghook, de2026seeing}.
This classifier encodes runtime bytecode as a $224{\times}224$ RGB image by mapping every three consecutive bytes to a single pixel, and then classifies the image using an EfficientNet-B0 backbone augmented with Efficient Channel Attention (ECA).

\mypara{GCN}~\cite{yang2026byteeye}.
This classifier builds a CFG from runtime bytecode, using a builder inspired by ByteEye~\cite{yang2026byteeye}.
Basic blocks are delimited by terminating opcodes (\texttt{STOP}, \texttt{JUMP}, \texttt{JUMPI}, \texttt{RETURN}, \texttt{REVERT}, \texttt{SELFDESTRUCT}) and edges are derived from \texttt{JUMP}/\texttt{JUMPI} targets.
Each block is represented by a 20-dimensional feature vector: 18~opcode category counts (arithmetic, stack, memory, storage, etc.), plus the total instruction count and estimated gas cost of the block.
A three-layer Graph Convolutional Network (GCN)~\cite{kipf2016semi} with global mean pooling processes the graph and produces a binary classification.

\mypara{GAT}~\cite{yang2026byteeye,velivckovic2017graph}.
This classifier uses the same CFG construction, per-block features, pooling and output layer as GCN, replacing the graph convolutions with Graph Attention~\cite{velivckovic2017graph}, so each node weighs its neighbors.

\subsection{Datasets} \label{sec:dataset}

Our evaluation uses five datasets of malicious contracts across four categories, presented in Table~\ref{tab:datasets}.
Each dataset paired with its benign counterpart defines a detection \emph{task}, and we train the six classifiers separately on each, giving one model per task--classifier pair.

\newcolumntype{Y}{>{\raggedright\arraybackslash}X}
\newcolumntype{R}[1]{>{\raggedleft\arraybackslash}p{#1}}
\newcolumntype{C}[1]{>{\centering\arraybackslash}p{#1}}

\begin{table}[!t]
\centering
\scriptsize
\setlength{\tabcolsep}{3pt}
\caption{Datasets (80/20 stratified splits). \emph{Attack set}: malicious test samples that all six classifiers detect; \emph{Ret.}: attack set size as a share of the malicious test contracts. $^\dagger$: benign contracts from our Etherscan pool (22{,}109 contracts, 2015--2023), matched on compiler era.}
\label{tab:datasets}

\begin{tabularx}{\columnwidth}{@{}Y R{0.72cm} R{0.72cm} R{0.78cm} R{0.78cm} R{0.62cm} Y Y@{}}
\toprule
\textbf{Task} & \textbf{Mal.} & \textbf{Ben.} & \textbf{Test mal.} & \textbf{Attack set} & \textbf{Ret.} & \textbf{Mal.\ src} & \textbf{Ben.\ src} \\
\midrule
\datasetPhishingOne & 3,458 & 3,511 & 692 & 552 & 80\% & \cite{de2025phishinghook} & \cite{de2025phishinghook} \\
\datasetPhishingTwo & 1,452 & 1,452 & 291 & 215 & 74\% & \cite{he2025phishing} & Etherscan$^\dagger$ \\
\datasetRugPull   & 2,052 & 2,052 & 411 & 328 & 80\% & \cite{sun2025sok} & Etherscan$^\dagger$ \\
\datasetPonzi      & 684   & 684   & 137 & 93  & 68\% & \cite{liang2024ponziguard} & Etherscan$^\dagger$ \\
\datasetHoneypot   & 546   & 546   & 110 & 75  & 68\% & \cite{torres2019art} & Etherscan$^\dagger$ \\
\midrule
\textbf{Total} & & & 1{,}641 & \textbf{1{,}263} & 77\% & & \\
\bottomrule
\end{tabularx}
\noindent
\end{table}

\mypara{Phishing~1 (\datasetPhishingOne):}
phishing contracts collected by the authors of PhishingHook~\cite{de2025phishinghook}, deployed between October 2023 and October 2024, with malicious labels from Etherscan~\cite{etherscan2026charts}.

\mypara{Phishing~2 (\datasetPhishingTwo):}
collected by He~\emph{et~al.}~\cite{he2025phishing}, deployed between December 2022 and January 2025 and identified by bytecode pattern matching and transaction simulation.

\mypara{Rug pulls (\datasetRugPull):}
incidents between 2020 and 2023, collected by Sun~\emph{et al.}~\cite{sun2025sok, sun_rug_pull_repo}.

\mypara{Ponzi schemes (\datasetPonzi):}
deployed between 2016 and 2019, identified by PonziGuard~\cite{liang2024ponziguard} through runtime behavior graph analysis.

\mypara{Honeypots (\datasetHoneypot):}
identified by Torres~\emph{et al.}~\cite{torres2019art}. The collection period is unspecified; the tool dates from 2019.

\mypara{Benign samples.}
Because the five tasks span very different deployment periods, we match the benign sets to them to avoid compiler and temporal shortcuts~\cite{coull2019activation, arp2022and, bettaieb2025simplicity}.
Of the five sources of malicious contracts, only PhishingHook~\cite{de2025phishinghook}, used for \datasetPhishingOne, provides benign contracts from the same time window; we keep that set after removing $31$ bytecodes that also appear among its malicious samples, leaving $3{,}511$.
For the other four tasks we draw an equal-sized benign set from a pool of Etherscan contracts we collected (2015--2023), matched to the malicious set on compiler era (the range of solc versions, inferred from the bytecode metadata format).
App.~\ref{app:metadata} reports how well compiler era or bytecode length alone predicts the label on each task, and lists the contracts shared between datasets.
All datasets use stratified 80/20 train/test splits.
The \emph{attack set} consists of the test-set contracts that all six classifiers correctly classify as malicious, so every classifier is attacked using the same samples.

\mypara{Label provenance.}
The malicious labels of \datasetPonzi\ and \datasetHoneypot\ come from detectors rather than manual audit.
Our $684$ \datasetPonzi\ contracts come from the $805$ that PonziGuard's runtime-behavior-graph detector flagged, of which its authors checked only $50$ by hand, and the \datasetHoneypot\ labels are the output of HoneyBadger's symbolic execution~\cite{torres2019art}.
The other three tasks rest on incident reports and on-chain labels (\S\ref{sec:discussion:limitations} discusses the consequences).

\mypara{Benign byte profile.}
\transOpcodeMimicry and \transByteMimicry shift a contract toward a benign distribution of opcodes or bytes, precomputed from public data.
Under our opaque-box threat model the attacker has no access to any classifier's training set, so we compute one global profile from $2{,}000$ public contracts disjoint from every task's train and test splits.
The profile is the mean and standard deviation of their 256-bin byte-value and opcode-count histograms. App.~\ref{app:reproducibility} gives the sampling procedure.

\subsection{Experimental Setup} \label{sec:setup}

Per-RQ details are given in their respective sections. Classifier hyperparameters and model-training configurations are discussed in App.~\ref{app:reproducibility}.

\mypara{Attack configuration.} 
We use the default parameters of the four optimizers defined in \S\ref{sec:design:agents}, where a rejected transform leaves the bytecode unchanged.
A high safety cap ($20 \times T$) bounds local attempts so the search terminates on the contracts that yield no valid candidates (App.~\ref{app:reproducibility}).
Every optimizer is run on the \emph{attack set} (\Cref{tab:datasets}).
Each (dataset, classifier, optimizer) cell is repeated with 3 seeds (42, 43, 44).

\mypara{Metrics.}
We report:
(1)~\emph{Attack Success Rate (ASR)}: fraction of malicious samples that evade the model;
(2)~\emph{queries per sample}: average number of classifier queries to achieve evasion (or to exhaust budget);
(3)~\emph{bytecode growth}: average bytes added per evasive sample.

\mypara{Statistical reporting.}
Besides the per-cell mean over 3 seeds, we compute a $95\%$ bootstrap confidence interval for each cell's ASR by resampling the attacked contracts, released with the artifact. These intervals are widest on the two smallest attack sets, \datasetHoneypot\ ($n{=}75$) and \datasetPonzi\ ($n{=}93$), where they reach up to ${\pm}10$ percentage points (pp).
On these tasks, ASR differences smaller than the interval should not be read as differences between classifiers.

\mypara{Classifier performance.}
Table~\ref{tab:classifier-perf} reports the classification performance of each model on the unperturbed test set.
Accuracy before the attack ranges from $74.1$ to $96.4\%$, so every model starts from a high detection rate that the attack can then reduce.
On \datasetPhishingOne, which reuses the PhishingHook data, HSC and ECA reach $94.2\%$ and $87.6\%$, which is aligned with the $93.6\%$ and $86.6\%$ reported by PhishingHook~\cite{de2025phishinghook}.
Every model is trained under a fixed global seed.
The four neural classifiers (CNN, ECA, GCN, GAT) early-stop on a held-out $10\%$ validation split, and cross-validated feature transformers are fitted inside each fold, so the test set is never used for model selection.

\newcolumntype{Y}{>{\raggedright\arraybackslash}X}
\newcolumntype{C}[1]{>{\centering\arraybackslash}p{#1}}

\begin{table}[!t]
\caption{Accuracy (\%) on the unperturbed test set, malicious as positive class. F1, precision and recall are in App.~\ref{app:reproducibility}.}
\label{tab:classifier-perf}
\centering
\scriptsize
\setlength{\tabcolsep}{3pt}
\renewcommand{\arraystretch}{1.05}
\begin{tabularx}{\columnwidth}{@{}Y *{6}{C{1.05cm}}@{}}
\toprule
\textbf{Task} & \textbf{HSC} & \textbf{Forta} & \textbf{CNN} & \textbf{ECA} & \textbf{GCN} & \textbf{GAT} \\
\midrule
\datasetPhishingOne & 94.19 & 89.68 & 94.77 & 87.60 & 88.46 & 88.39 \\
\datasetPhishingTwo & 95.19 & 94.50 & 96.22 & 86.60 & 93.99 & 91.58 \\
\datasetRugPull & 92.70 & 88.69 & 88.56 & 87.35 & 88.08 & 88.93 \\
\datasetPonzi & 94.53 & 91.97 & 94.89 & 74.82 & 86.13 & 87.59 \\
\datasetHoneypot & 96.36 & 93.64 & 93.64 & 74.09 & 89.09 & 90.91 \\
\bottomrule
\end{tabularx}
\end{table}

\subsection{RQ1: Classifier Robustness} \label{sec:rq1}

\subsubsection{Attack success rate}

We evaluate the robustness of the six classifiers on every task; Table~\ref{tab:evasion} reports ASR for each (task, classifier, optimizer) combination.

\begin{table}[!t]
\caption{ASR (\%). Cells: $\mathit{mean}^{\,\mathit{std}}$ over 3 seeds (omitted when std $= 0$). Bold: best per (task, classifier).}
\label{tab:evasion}
\centering
\scriptsize
\setlength{\tabcolsep}{1.5pt}
\renewcommand{\arraystretch}{1.05}
\begin{tabular}{ll llllll}
\toprule
\textbf{Task} & \textbf{Strategy} & \textbf{HSC} & \textbf{Forta} & \textbf{CNN} & \textbf{ECA} & \textbf{GCN} & \textbf{GAT} \\
\midrule
\multirow{4}{*}{\datasetPhishingOne} & Random & $96.7^{0.8}$ & $99.7^{0.1}$ & $\mathbf{99.9^{0.1}}$ & $\mathbf{99.9^{0.1}}$ & $99.9^{0.1}$ & $79.6^{1.0}$ \\
 & MAB & $98.5^{0.2}$ & $\mathbf{99.8}$ & $\mathbf{99.9^{0.1}}$ & $\mathbf{99.9^{0.1}}$ & $\mathbf{100}$ & $92.3^{3.4}$ \\
 & GA-soft & $\mathbf{99.9^{0.1}}$ & $99.7^{0.1}$ & $\mathbf{99.9^{0.1}}$ & $\mathbf{99.9^{0.1}}$ & $99.9^{0.1}$ & $\mathbf{99.6^{0.3}}$ \\
 & GA-hard & $\mathbf{99.9^{0.1}}$ & $99.7^{0.1}$ & $\mathbf{99.9^{0.1}}$ & $\mathbf{99.9^{0.1}}$ & $99.9^{0.1}$ & $99.4^{0.2}$ \\
\midrule
\multirow{4}{*}{\datasetPhishingTwo} & Random & $96.1^{1.0}$ & $\mathbf{100}$ & $99.5$ & $\mathbf{100}$ & $\mathbf{100}$ & $89.9^{0.5}$ \\
 & MAB & $\mathbf{100}$ & $\mathbf{100}$ & $\mathbf{100}$ & $\mathbf{100}$ & $\mathbf{100}$ & $98.6^{0.5}$ \\
 & GA-soft & $\mathbf{100}$ & $\mathbf{100}$ & $\mathbf{100}$ & $\mathbf{100}$ & $\mathbf{100}$ & $\mathbf{100}$ \\
 & GA-hard & $\mathbf{100}$ & $\mathbf{100}$ & $\mathbf{100}$ & $\mathbf{100}$ & $\mathbf{100}$ & $\mathbf{100}$ \\
\midrule
\multirow{4}{*}{\datasetRugPull} & Random & $69.3^{1.1}$ & $\mathbf{99.4}$ & $77.8^{2.3}$ & $\mathbf{99.4}$ & $98.5^{0.3}$ & $99.3^{0.2}$ \\
 & MAB & $74.6^{2.6}$ & $\mathbf{99.4}$ & $88.2^{0.9}$ & $\mathbf{99.4}$ & $\mathbf{99.4}$ & $\mathbf{99.4}$ \\
 & GA-soft & $\mathbf{99.0^{0.2}}$ & $99.0^{0.2}$ & $\mathbf{99.0^{0.2}}$ & $99.0^{0.2}$ & $99.0^{0.2}$ & $99.0^{0.2}$ \\
 & GA-hard & $98.9^{0.2}$ & $99.0^{0.2}$ & $98.8^{0.3}$ & $99.0^{0.2}$ & $99.0^{0.2}$ & $99.0^{0.2}$ \\
\midrule
\multirow{4}{*}{\datasetPonzi} & Random & $63.4^{1.1}$ & $85.3^{0.6}$ & $79.6^{2.2}$ & $\mathbf{83.9^{1.1}}$ & $84.6^{0.6}$ & $84.6^{0.6}$ \\
 & MAB & $62.4^{1.1}$ & $\mathbf{86.0}$ & $81.7^{1.1}$ & $82.8$ & $\mathbf{86.0}$ & $\mathbf{86.0}$ \\
 & GA-soft & $\mathbf{83.5^{0.6}}$ & $83.9$ & $\mathbf{82.8}$ & $\mathbf{83.9}$ & $83.9$ & $83.9$ \\
 & GA-hard & $83.2^{0.6}$ & $83.9$ & $\mathbf{82.8}$ & $\mathbf{83.9}$ & $83.9$ & $83.9$ \\
\midrule
\multirow{4}{*}{\datasetHoneypot} & Random & $91.1^{1.5}$ & $98.7$ & $98.2^{0.8}$ & $95.6^{2.0}$ & $98.7^{1.3}$ & $56.0^{3.5}$ \\
 & MAB & $95.1^{0.8}$ & $98.7$ & $98.2^{0.8}$ & $98.7^{1.3}$ & $99.1^{0.8}$ & $94.2^{2.0}$ \\
 & GA-soft & $\mathbf{98.7}$ & $\mathbf{100}$ & $\mathbf{99.6^{0.8}}$ & $\mathbf{100}$ & $\mathbf{100}$ & $\mathbf{100}$ \\
 & GA-hard & $\mathbf{98.7}$ & $\mathbf{100}$ & $99.1^{0.8}$ & $\mathbf{100}$ & $\mathbf{100}$ & $99.6^{0.8}$ \\
\bottomrule
\end{tabular}
\end{table}

Most (task, classifier) pairs are evaded by every optimizer, and the label alone is enough as feedback.
Even the unguided Random baseline reaches $\geq 80\%$ on $24$ of the $30$ pairs. MAB is the strongest sequential optimizer, matching or beating Random on $28$ of the $30$ pairs. Its cross-sample memory helps most where Random is weak, raising GAT from $56$ to $94\%$ on \datasetHoneypot\ and from $80$ to $92\%$ on \datasetPhishingOne.

On \datasetRugPull, Random and MAB reach $98.5$--$99.4\%$ ASR against the other four classifiers, but $69$--$75\%$ against HSC and $78$--$88\%$ against the CNN.
On \datasetPonzi, these figures are $83$--$86\%$, $62$--$63\%$, and $80$--$82\%$.
Most of these failures end at the EIP-170 size cap (App.~\ref{app:failure-modes}).
GA-soft evades HSC and the CNN on $99\%$ of \datasetRugPull\ contracts and about $83\%$ of \datasetPonzi\ contracts, so GA is the fallback where Random and MAB hit the cap.

GA-soft never drops below $82\%$ on any pair, but it beats both Random and MAB on only $13$ of the $30$ task--classifier pairs, ties on $8$, and is below them on $9$, by at most $2.1$\,pp.
GA-soft beats GA-hard by at most $0.5$\,pp on any pair, so the confidence score barely helps.

\subsubsection{Recompilation baseline}
We also measure how much evasion an adversary with access to the source can achieve by simply recompiling the contract.
We use the $728$ malicious contracts that all classifiers detect and whose source code is verified on Etherscan.
We compile each one with every compiler version its source allows, once with the compiler's code optimization as in the deployed contract and once with it switched (on to off, or off to on), which gives $26{,}427$ distinct bytecodes.
A contract is evaded if any of its bytecode variants is classified benign.
Recompiling evades fewer than $25\%$ of the contracts on $22$ of the $30$ task--classifier pairs.
It does best against ECA ($53$--$91\%$), and against Forta and the CNN on \datasetPhishingOne\ ($74\%$ and $61\%$).
On the same contracts, MAB evades $63$--$100\%$.
Changing compiler settings alone, without editing the source code, evades detectors far less than \sysname's set of problem-space transforms.

\subsubsection{Comparison with an existing obfuscator} \label{sec:baseline}

An obfuscator rewrites bytecode to make it harder to analyze, without looking at any detector.
It changes the same bytecode as \sysname, so it shows how much evasion comes from rewriting alone, without a search guided by the detector.
We use EVeilM~\cite{forissier2024eveilm}, a published EVM bytecode obfuscator with four obfuscation techniques, three of which our catalog adapts (\S\ref{sec:design:transformations}).
De Rosa \emph{et al.}~\cite{de2026seeing} released its output for our \datasetPhishingOne\ and \datasetHoneypot\ contracts, and we run it the same way on the other tasks, applying the four techniques in all $15$ non-empty combinations, so at most $15$ queries per contract.
Their released outputs miss the jump-address re-linking, so most calls to them halt on an invalid jump (App.~\ref{app:baseline}); we restore it before scoring.

\Cref{tab:baseline-eveilm} reports the mean over the five tasks, and App.~\ref{app:baseline} the per-task results.
EVeilM reaches $86.3\%$ deployable evasion on ECA and $33.2$ to $57.3\%$ on CNN, GCN and GAT.
On the opcode-histogram and $n$-gram models, which its techniques barely change, it reaches only $1.2\%$ and $14.3\%$.
On average over the five tasks, all three \sysname optimizers exceed it on every classifier, including the unguided Random baseline at $7.5$ queries.
An obfuscator targets analysis, while \sysname targets the signals detectors use.

\begin{table}[!t]
\caption{Deployable evasion (\%), mean over the five tasks: the output evades, fits the EIP-170 cap, and its calls do not hit invalid jumps. \emph{EVeilM}: all $15$ combinations of its techniques~\cite{forissier2024eveilm}, as applied by De Rosa et al.~\cite{de2026seeing}, with the jump re-linking. \emph{q}: mean queries per contract.}
\label{tab:baseline-eveilm}
\centering
\scriptsize
\setlength{\tabcolsep}{4pt}
\begin{tabular}{l r rrrrrr}
\toprule
\textbf{Attack} & \textbf{q} & \textbf{HSC} & \textbf{Forta} & \textbf{CNN} & \textbf{ECA} & \textbf{GCN} & \textbf{GAT} \\
\midrule
EVeilM~\cite{forissier2024eveilm} & ${\leq}15$ &  1.2 & 14.3 & 33.2 & 86.3 & 57.3 & 38.5 \\
\midrule
\sysname, Random & $7.5$ & 83.3 & 96.6 & 91.0 & 95.8 & 96.3 & 81.9 \\
\sysname, MAB & $5.7$ & 86.1 & 96.8 & 93.6 & 96.2 & 96.9 & 94.1 \\
\sysname, GA-soft & $31.5$ & 96.2 & 96.5 & 96.3 & 96.6 & 96.6 & 96.5 \\
\bottomrule
\end{tabular}
\end{table}

\subsection{RQ2: Attack Cost} \label{sec:rq2}

\begin{table}[!t]
\caption{Cost per sample, min--max over the five tasks of the per-task mean: queries (top) and bytes added to evasive samples (bottom).}
\label{tab:cost}
\centering
\scriptsize
\setlength{\tabcolsep}{3pt}
\begin{tabularx}{\columnwidth}{@{}Y *{6}{C{0.95cm}}@{}}
\toprule
\textbf{Strategy} & \textbf{HSC} & \textbf{Forta} & \textbf{CNN} & \textbf{ECA} & \textbf{GCN} & \textbf{GAT} \\
\midrule
\multicolumn{7}{@{}l}{\emph{Queries per sample}} \\
Random & $6$--$12$ & $5$--$6$ & $6$--$11$ & $4$--$7$ & $5$--$6$ & $5$--$18$ \\
MAB & $3$--$12$ & $3$--$5$ & $3$--$7$ & $4$--$10$ & $3$--$6$ & $4$--$11$ \\
GA-soft & $31$--$40$ & $25$--$32$ & $30$--$36$ & $26$--$35$ & $25$--$32$ & $25$--$36$ \\
GA-hard & $30$--$41$ & $25$--$32$ & $30$--$38$ & $26$--$35$ & $25$--$32$ & $25$--$38$ \\
\midrule
\multicolumn{7}{@{}l}{\emph{Bytes added to evasive samples} (KB)} \\
Random & $3$--$8$ & $1$--$3$ & $3$--$9$ & $2$--$3$ & $1$--$4$ & $3$--$12$ \\
MAB & $1$--$5$ & $1$--$3$ & $1$--$6$ & $1$--$4$ & $1$--$5$ & $2$--$4$ \\
GA-soft & $15$--$20$ & $13$--$18$ & $16$--$21$ & $13$--$20$ & $16$--$22$ & $16$--$22$ \\
GA-hard & $15$--$19$ & $14$--$19$ & $15$--$19$ & $14$--$19$ & $15$--$19$ & $15$--$22$ \\
\bottomrule
\end{tabularx}
\end{table}

\subsubsection{Queries and bytecode growth}

\Cref{tab:cost} reports the queries and added bytecode per sample, as ranges over the five tasks.
App.~\ref{app:per-task} gives the per-task values.

Deploying a contract costs $200$ gas per stored byte, so the added bytes cost $0.2$--$2.4$M gas for the sequential optimizers and $2.7$--$4.5$M for GA, paid once when the attacker deploys the contract; the search itself deploys nothing.
GA adds more bytecode because it always applies a fixed number of transforms, whereas Random and MAB stop at the first evasion.
With sequences of $5$ transforms instead of $30$, GA-soft keeps its mean ASR at seed~$42$ ($96.3$ vs $96.4\%$) and adds $5.4$ instead of $17.4$\,KB, but its contracts transfer less, and its ASR against HSC on \datasetPonzi\ drops from $84$ to $75\%$ (App.~\ref{app:ga-length}).

Sequential search spends $3$--$18$ queries per sample, while GA-soft spends $25$--$40$.
The gap comes from how GA searches, not from its efficiency. GA evaluates a population of $30$ candidates per generation, so its ${\approx}30$ queries make up a single generation, while a sequential step spends one query. GA-soft's cost therefore varies little across classifiers, whereas Random ranges from $4$ to $18$ queries depending on the classifier.

\subsubsection{Behavior on past transactions} \label{sec:gas}

The pre-filter is stateless and approximate (\S\ref{sec:design:func-preservation}), so we also replay past transactions on the attack's outputs, as is done to validate bytecode patches~\cite{ferreira2022elysium}.
We replay every evasive contract that we can locate on-chain and that has past transactions.
For each transaction, we rebuild the state in which it ran, using an archive node (App.~\ref{app:replay-protocol} details the process), and execute it once with the original code $B$ and once with the transformed code $B'$.
We keep a replay only if $B$ reproduces the historical receipt, so the two runs differ only in the bytecode.
This holds for $70$--$100\%$ of the replays on four tasks, but for only $2\%$ on \datasetPonzi, as our node runs its 2016--2019 transactions under today's EVM rules.
The seed-$42$ outputs of all six classifiers and four optimizers give $11{,}265$ variants and $27{,}832$ replays (App.~\ref{app:gas-equiv}).

\mypara{Behavior preservation.}
We compare the two receipts. A \emph{strict divergence} is a transaction that succeeds on $B$ but fails on $B'$. A contract with more operations can exceed the transaction's original gas limit with no change in logic (\S\ref{sec:constraints}).
We therefore re-run each failing case under the block's full gas limit and count a \emph{genuine break} only when it still fails.
We report per adversarial \emph{variant}, meaning one transformed bytecode for one contract against one classifier, since that is what an attacker deploys.
All $11{,}265$ variants preserve behavior on every replayed transaction, and no divergence remains that gas does not explain.
$23.0\%$ of them need more gas than the original caller supplied. GA variants, which add the most code, need more gas about twice as often as Random and MAB variants (\Cref{tab:equivalence-grid}, App.~\ref{app:gas-equiv}).

\begin{table}[!t]
\caption{Extra gas per successful call ($\Delta_{\mathrm{gas}}$), over the $9{,}587$ variants with a transaction that succeeded on both bytecodes. $M=10^{6}$.}
\label{tab:gas-cost}
\centering
\scriptsize
\setlength{\tabcolsep}{4pt}
\begin{tabular}{l rrr}
\toprule
\textbf{Strategy} & \textbf{median} & \textbf{p90} & \textbf{max} \\
\midrule
Random  & \phantom{0,}129 & 20{,}047 & 1.84M \\
MAB     & \phantom{0,}131 & \phantom{0}3{,}298 & 1.39M \\
GA-soft & 1{,}530 & 52{,}607 & 4.99M \\
GA-hard & 1{,}368 & 0.12M & 3.54M \\
\bottomrule
\end{tabular}
\end{table}

\mypara{Gas.}
Deployment gas is fixed by bytecode growth and paid once by whoever deploys the contract.
Runtime gas is paid by the caller on every transaction and cannot be read from the bytecode.
We therefore measure it from the on-chain replay above as $\Delta_{\mathrm{gas}}=\mathrm{gasUsed}(B')-\mathrm{gasUsed}(B)$ when both executions succeed. \Cref{tab:gas-cost} reports it. The median is about $130$ gas for the sequential optimizers and $1{,}368$--$1{,}530$ for GA, though a minority of variants cost far more. MAB adds the least bytecode of any optimizer, and its variants are the least likely to exceed the gas the caller supplied.
An evasive contract thus costs $3$ to $41$ queries and $1$ to $22$\,KB of added bytecode (\Cref{tab:cost}), and keeps its behavior on every replayed transaction.

\subsection{RQ3: What Drives Evasion and Transfer} \label{sec:rq3}

We now examine which transforms drive evasion, what each classifier relies on, why some attacks fail, and whether evasive samples transfer to other classifiers.

\subsubsection{Transform ablation} \label{sec:eval:ablation}
To identify which transforms drive evasion, and whether the $12$-transform catalog can be reduced, we run two sweeps on the attack sets, at seed~$42$ only, under the protocol of our main experiments.
\emph{Single-transform efficacy} offers each transform alone to the Random optimizer; because Random does not adapt, the resulting ASR measures the transform itself, rather than how fast MAB finds it.
\emph{Leave-one-out} removes one transform and keeps the other eleven.

\begin{figure}[!t]
\centering
\includegraphics[width=\columnwidth]{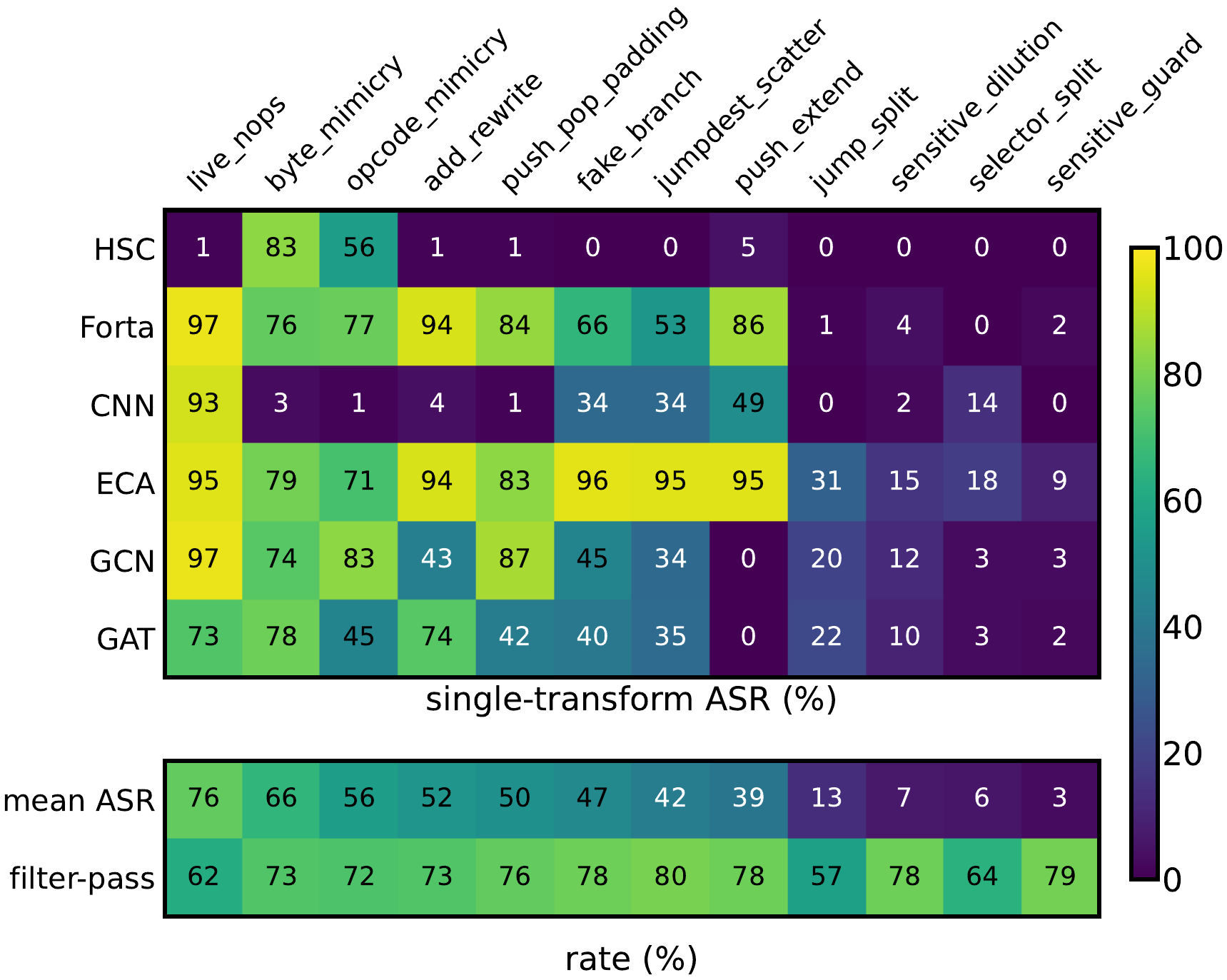}
\caption{Per-transform ASR at seed~$42$, averaged over the five tasks. \emph{Top}: ASR per classifier when the transform is Random's only option. \emph{Bottom}: mean over classifiers, with the pre-filter pass rate.}
\label{fig:ablation}
\end{figure}

\mypara{No transform is universal.}
The best transform changes with the classifier, as the per-classifier rows of \Cref{fig:ablation} show: \transLiveNops\ is the only transform above $70\%$ ASR against the byte-level CNN, yet reaches about $1\%$ against HSC, where \transByteMimicry\ reaches $83\%$. It also changes with the task for a fixed classifier (App.~\ref{app:pertask-efficacy}): \transAddRewrite\ evades GCN on $99\%$ of \datasetPhishingOne\ samples and on none of \datasetRugPull's. Across the $30$ pairs, \transLiveNops\ is best on $17$ and \transByteMimicry\ on $8$, counting ties, and six other transforms are best on at least one pair.

\mypara{Often-rejected transforms stay useful.}
\transLiveNops\ ranks first by efficacy, yet the pre-filter rejects $38\%$ of its candidates, because it edits live code.
Conversely, \transSensitiveGuard\ and \transSensitiveDilution\ pass $78$--$79\%$ of the time and are almost never useful.
The pre-filter runs before any query, so a rejected candidate costs time but no query.
A high rejection rate therefore does not make a transform less effective.

\mypara{Minimal transform set.}
With \transLiveNops\ alone, MAB reaches $90\%$ of its full-catalog ASR on $24$ of the $30$ (task, classifier) pairs, and adding \transByteMimicry\ covers the other six (App.~\ref{app:catalog-size-sec}).
The other transforms matter on specific pairs (App.~\ref{app:pertask-efficacy}).
Only the transforms that are weak on every classifier in \Cref{fig:ablation} can be dropped: \transSelectorSplit, \transJumpSplit, \transSensitiveDilution\ and \transSensitiveGuard.

\subsubsection{Classifier weaknesses and attack failures}
MAB's choices agree with these single-transform results.
Against HSC and CNN, it converges on the same transform on every task, histogram-shifting injection and \transLiveNops\ respectively (App.~\ref{app:mab-dominant}), while against ECA, GCN and GAT many transforms work, so its pick changes with the task.
This convergence makes MAB cheap, but it is also its limit: when no single transform suffices, MAB stalls and only the population-based GA makes progress.

\mypara{Most failures end at the size cap.}
Over all classifiers, the $24$\,KB EIP-170 cap ends $73\%$ of Random's failures, $65\%$ of MAB's, and all of GA's (App.~\ref{app:failure-modes}).
The $30$-query budget ends only $10\%$ of Random's failures and $5\%$ of MAB's.
The others stall when no transform can still be applied or the pre-filter rejects almost every candidate ($18\%$ and $30\%$).
Nearly all GA failures leave the classifier's confidence unchanged.

\subsubsection{Transferability} \label{sec:rq3-transfer}

\begin{figure}[!t]
\centering
\includegraphics[trim={0 0 0 0.67cm},clip,width=\columnwidth]{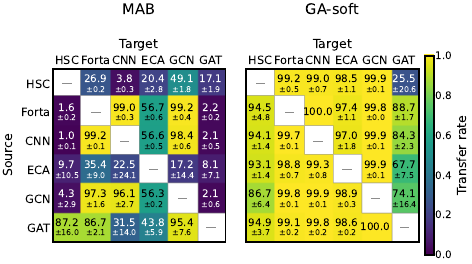}
\caption{\datasetPhishingOne\ transfer rates (\%), MAB (left) and GA-soft (right), mean $\pm$std over 3 seeds; rows: source, columns: target.}
\label{fig:transfer-phishing1}
\end{figure}

For each classifier pair $(C_\mathrm{src}, C_\mathrm{tgt})$, we measure the fraction of samples evasive against $C_\mathrm{src}$ that also evade $C_\mathrm{tgt}$ without re-optimization.
This gives a $6{\times}6$ transfer matrix per task, for MAB and GA-soft, averaged over 3 seeds.
\Cref{fig:transfer-phishing1} shows \datasetPhishingOne; App.~\ref{app:transferability} covers the other four tasks.

\mypara{Combining transforms improves transfer.}
GA-soft samples transfer almost twice as often as MAB samples (mean $0.85$ against $0.47$, pooled over off-diagonal pairs of all five tasks). This follows from the transform choice above: MAB converges on one classifier-specific transform, so its samples transfer only to targets sharing that weakness, whereas GA-soft mixes many transforms into each sample. That breadth costs size: GA-soft adds almost seven times as much bytecode as MAB ($17$ against $3$\,KB).

GA-soft samples transfer broadly on four of the five tasks. 
On \datasetHoneypot, they still evade Forta and HSC most of the time ($0.97$ and $0.85$) but rarely ECA ($0.12$) and GAT ($0.25$).

\subsection{RQ4: Defenses} \label{sec:rq4-adv}

We finally ask whether a defender can improve robustness.
We evaluate two approaches, adversarial training and normalizing the bytecode before detection.
In every case the attacker queries the defended detector, so the attack can adapt to the defense.
We measure each defense by its Attack Mitigation Rate (AMR)~\cite{marchiori2025dumb}, $\mathrm{AMR}=1-\mathrm{ASR}_\mathit{adv}/\mathrm{ASR}_\text{Baseline}$, which normalizes for differences in baseline ASR.

\begin{table}[!t]
\caption{AMR (\%) of each defense against the strongest attacker (lowest AMR over Random, MAB and GA-soft). Higher is better; negative means the defended model is evaded more often. $+$Random, $+$GA-soft: adversarial training. Per-attacker results and the normalizer's range over the five tasks are in App.~\ref{app:adv-reclass}.}
\label{tab:def-amr}
\centering
\scriptsize
\setlength{\tabcolsep}{3pt}
\begin{tabular}{@{}ll rrrrrr@{}}
\toprule
\textbf{Task} & \textbf{Defense} & \textbf{HSC} & \textbf{Forta} & \textbf{CNN} & \textbf{ECA} & \textbf{GCN} & \textbf{GAT} \\
\midrule
\multirow{4}{*}{\datasetPhishingOne} & $+$Random & 99.8 & 96.5 & 93.1 & 0.2 & 28.7 & 28.4 \\
 & $+$GA-soft & 78.6 & 14.9 & 13.7 & 0.4 & 0.0 & 12.4 \\
 & Normalizer & 0.2 & 0.1 & 0.0 & 0.0 & 0.0 & $-0.1$ \\
 & Norm.\ $+$ rule & 98.9 & 11.9 & 76.5 & 0.4 & 2.5 & $-1.7$ \\
\midrule
\multirow{4}{*}{\datasetRugPull} & $+$Random & 92.6 & 13.9 & 91.6 & 0.0 & 40.3 & 36.1 \\
 & $+$GA-soft & 84.8 & 0.3 & 62.2 & 0.0 & 0.0 & 0.0 \\
 & Normalizer & 0.6 & 0.3 & 0.3 & $-0.3$ & 0.3 & 0.3 \\
 & Norm.\ $+$ rule & 99.7 & 86.0 & 91.6 & 1.0 & 100.0 & 99.7 \\
\bottomrule
\end{tabular}
\end{table}

\begin{table}[!t]
\caption{Change in false-positive rate (pp) on the clean test set, for each defense against the undefended model. Lower is better.}
\label{tab:def-fpr}
\centering
\scriptsize
\setlength{\tabcolsep}{3pt}
\begin{tabular}{@{}ll rrrrrr@{}}
\toprule
\textbf{Task} & \textbf{Defense} & \textbf{HSC} & \textbf{Forta} & \textbf{CNN} & \textbf{ECA} & \textbf{GCN} & \textbf{GAT} \\
\midrule
\multirow{4}{*}{\datasetPhishingOne} & $+$Random & $-0.4$ & $-2.1$ & $+3.0$ & $+1.0$ & $-1.8$ & $+1.1$ \\
 & $+$GA-soft & $+0.3$ & $-2.4$ & $+4.6$ & $-0.7$ & $+1.4$ & $+1.3$ \\
 & Normalizer & $-0.3$ & $-1.4$ & $-2.4$ & $-9.7$ & $+3.4$ & $+1.7$ \\
 & Norm.\ $+$ rule & $+6.4$ & $+5.3$ & $+4.3$ & $-3.6$ & $+10.1$ & $+8.4$ \\
\midrule
\multirow{4}{*}{\datasetRugPull} & $+$Random & $+0.2$ & $+3.9$ & $-10.9$ & $+5.1$ & $-5.4$ & $+0.7$ \\
 & $+$GA-soft & $-0.2$ & $+3.9$ & $-10.7$ & $-1.2$ & $-7.3$ & $+4.4$ \\
 & Normalizer & $+1.0$ & $-0.5$ & $+1.9$ & $+3.2$ & $+6.1$ & $+5.1$ \\
 & Norm.\ $+$ rule & $+6.1$ & $+4.4$ & $+6.8$ & $+8.5$ & $+11.4$ & $+9.7$ \\
\bottomrule
\end{tabular}
\end{table}

\subsubsection{Adversarial training}
We retrain each classifier on adversarial examples produced by our attack.
Let $C_0$ denote the baseline classifier and $C_\mathit{adv}$ the model obtained after adversarial training.
The protocol has five steps:

\begin{enumerate}[leftmargin=*,nosep,topsep=2pt]
    \item \textbf{Augmentation.} Attack $20\%$ of the malicious training samples with $\mathcal{G} \in \{\text{Random}, \text{GA-soft}\}$ against $C_0$; redraw until $20\%$ are successfully perturbed.
    \item \textbf{Retraining.} Add the perturbed samples (label \emph{malicious}) to the training set and retrain from scratch to obtain $C_\mathit{adv}$.
    \item \textbf{Clean accuracy.} Evaluate $C_\mathit{adv}$ on the unperturbed test set.
    \item \textbf{Reclassification.} Classify the RQ1 evaders with $C_\mathit{adv}$.
    \item \textbf{Re-attack.} Run a fresh attack against $C_\mathit{adv}$.
\end{enumerate}

Random gives uniform transform coverage, while GA-soft reaches the highest ASR on the hardest pairs (RQ1).
We do not augment with MAB: it converges on a single transform (RQ3), so training on its samples would harden the model against that transform while leaving it blind to the others. MAB still appears as a test-time attacker.
We apply two hardened variants, $+$Random and $+$GA-soft (``$+$'' indicates training-set augmentation), to the two largest datasets (\datasetPhishingOne, \datasetRugPull); on the other tasks, $20\%$ of the malicious training set is only $87$ to $232$ contracts, against $553$ and $328$ here.

Adversarial training largely preserves clean accuracy ($-3.4$ to $+4.1$\,pp). App.~\ref{app:adv-reclass} gives the results per classifier.

\mypara{The lower-effort generator hardens better.} Against the strongest attacker, augmenting with samples generated by the Random search mitigates the re-attack better than augmenting with GA-soft for every classifier but ECA (\Cref{tab:def-amr}). Per attacker, it does so on $33$ of the $36$ cells (\Cref{tab:adv-amr}, App.~\ref{app:adv-reclass}); the remaining three are on ECA, where neither regime mitigates the attack (AMR $\le 0.4\%$). The gap is widest against MAB.
The Random search chooses transforms without using the classifier's output, so the samples it generates differ from one another, while GA-soft optimizes its samples toward similar sequences.
Training on samples generated by the Random search therefore covers more of what an attacker can do.
Lucas \emph{et al.}~\cite{lucas2023adversarial} report a similar result for raw-binary malware, but their weaker generator is the same attack with a smaller budget, while ours is a different but simpler attack.

\mypara{Reclassification overstates robustness.} On the frozen RQ1 evader pool, hardening looks near-complete: outside ECA, every $+$Random model detects almost all of the old evaders (App.~\ref{app:adv-reclass}). A fresh attack on those same models still gets through. On Forta/\datasetRugPull, $+$Random detects $99.5\%$ of the old evaders, yet re-running MAB or GA-soft evades it $82$--$85\%$ of the time. Hardening removes the existing evaders, but an attacker who queries the hardened model could find new ones.

\mypara{ECA does not recover.} Hardening is solid on HSC and CNN: with $+$Random, every attacker is mitigated by at least $90\%$. It is partial on Forta, GCN, and GAT, where the GA-soft re-attacker and MAB on \datasetRugPull still break through on at least one dataset.
ECA does not harden at all: across both datasets and both regimes, re-attack ASR stays at $83$--$100\%$, and even reclassification leaves a $31$--$55\%$ residual. ECA reshapes the bytecode into a fixed 2D image, so one inserted byte shifts every later byte's position and moves the patterns EfficientNet learned.

\subsubsection{Normalizing the bytecode}

Most of our transforms add code that never runs, or replace a constant with instructions that recompute it, so a defender can try to undo them before detection.
We build a normalizer that removes unreachable code and replaces each computation whose result is known before execution by that result (e.g., \texttt{PUSH 2 PUSH 3 ADD} becomes \texttt{PUSH 5}).
Bytecode optimizers such as Syrup~\cite{albert2022super} and GASOL~\cite{albert2020gasol} apply similar rewriting rules, but they work on one block between jumps at a time and aim at lower gas cost, so they do not undo transforms that span jumps.
We retrain every classifier on normalized bytecode and attack the normalized pipeline on all five tasks.
Removing bytes is safe only if the normalizer knows where every jump lands and which of its own bytes the contract reads; when it cannot determine this, it gives up and passes the contract to the classifier unchanged.
\transJumpSplit\ triggers this: on $120$ contracts transformed with random sequences of all our transforms, the normalizer gave up, at least in part, on $58$, and on none when \transJumpSplit\ was excluded.
On HSC and the CNN, the normalizer alone stops MAB and most of Random's evasions; on HSC, these evasions rely on \transOpcodeMimicry\ and \transByteMimicry, which add unreachable blocks that the normalizer removes.
GA-soft, however, finds such sequences, so against the strongest attacker the normalizer alone mitigates almost nothing (\Cref{tab:def-amr}).
We therefore test a second variant of the normalizer, which labels as malicious every contract it gives up on.
With this rule, the normalizer protects HSC on both tasks, the CNN on \datasetRugPull\ and mostly on \datasetPhishingOne, and Forta, GCN and GAT on \datasetRugPull\ only.
It does so by refusing to classify, which raises the false-positive rate by $4$ to $11$\,pp in every case except ECA on \datasetPhishingOne\ (\Cref{tab:def-fpr}); adversarial training with Random changes the false-positive rate by less than $4$\,pp in $9$ of the $12$ cases.
Retraining on normalized bytecode changes clean accuracy by $-3$ to $+4$\,pp.
App.~\ref{app:adv-reclass} gives the results per attacker, as ranges over the five tasks.
Replaying a sample of $1{,}028$ contracts that evade the normalized pipeline, as in \S\ref{sec:gas}, shows that all of them preserve behavior.

\subsection{Case Study: the LookAhead Pipeline} \label{sec:lookahead}

LookAhead~\cite{ren2025lookahead} detects malicious contracts that exploit DeFi protocols, on Ethereum and the BNB Smart Chain.
Unlike our six classifiers, it is a pipeline that combines features of the bytecode with features from outside it.
It decompiles the bytecode with Gigahorse~\cite{grech2019gigahorse} and combines an XGBoost model on features of the decompiled program and of the deployment transaction with a transformer on the decompiled text, through a KNN meta-classifier.
Its released dataset contains $375$ such malicious contracts ($142$ on Ethereum, $233$ on BNB Smart Chain), split by deployment time into four folds; in each, the model is trained on older contracts and tested on newer ones.
We retrain LookAhead with its released code and data, without changes.
Over five training seeds, this final model reaches an F1 of $0.856$, against $0.897$ reported; the released code does not fix the transformer's random initialization.
The model we attack has an F1 of $0.863$.

\mypara{Attack.}
We use the last fold, whose test set holds $75$ malicious and $3{,}144$ benign contracts.
The retrained model detects $63$ of the $75$ malicious contracts, and we run the same optimization strategies on these; BNB Smart Chain runs the EVM, so the transforms apply unchanged.
GA-soft and MAB both reach an ASR of $95.2\%$, and Random $82.5\%$.
Across three attack seeds, GA-soft ranges from $88.9$ to $95.2\%$ and MAB from $82.5$ to $95.2\%$.
Following the authors' protocol, we also attack the models of the three earlier folds, where GA-soft and MAB both reach $85.9\%$ ($165$ of $192$ detected contracts).
Replaying the evasive contracts, as in \S\ref{sec:gas}, shows that $206$ of the $207$ preserve behavior.
The exception is a GA-soft variant $7.5$ times larger than its original, which needs more gas than a block allowed at the time; with sequences of $5$ transforms instead of $30$ (\S\ref{sec:rq2}), GA-soft evades on the same contract with $636$ added bytes, and the result preserves behavior.

\mypara{A detection rule.}
Our transforms hide the function dispatcher, so Gigahorse finds no public function in the evasive variants.
We add a rule that labels as malicious any contract over $1$\,KB in which Gigahorse finds no public function, and re-attack the model.
The rule lowers GA-soft's ASR from $95.2$ to $60.3\%$, MAB's from $95.2$ to $0\%$, and Random's from $82.5$ to $12.7\%$.
It comes at a cost: LookAhead's false positives rise from $8$ to $43$ of the $3{,}144$ benign test contracts ($0.25\%$ to $1.37\%$), and its F1 drops from $0.863$ to $0.696$.

\section{Discussion} \label{sec:discussion}

We draw recommendations (Rec.) for developers and researchers building ML-based detectors, and discuss our work's limitations and their impact.

\subsection{Recommendations} \label{sec:discussion:recommendations}

\mypara{(Rec. 1) Re-attack the defended detector.}
A hardened model can detect every known evasive sample and still fall to a new attack (\S\ref{sec:rq4-adv}).
Prior work applying adversarial training in a blockchain context tests the hardened model only with AE crafted against the original model~\cite{alghuried2026comprehensive, tong2026reentrancy}, while re-attacking the hardened model is common practice for malware detectors~\cite{grosse2017adversarial, lucas2023adversarial}.
Defenses should be evaluated by re-attacking the defended model.

\mypara{(Rec. 2) Train on diverse adversarial examples.}
AE generated by the Random search, which draw on the whole catalog, harden the classifiers more than those of GA-soft, which converge on similar sequences (\Cref{tab:def-amr}).

\mypara{(Rec. 3) Avoid input encodings that depend on byte positions.}
ECA lays the bytes out as an image, so every inserted byte moves all later bytes.
It is the classifier that simply recompiling the source evades most often (\S\ref{sec:rq1}), and neither defense protects it (\Cref{tab:def-amr}).

\mypara{(Rec. 4) Review contracts the pipeline cannot process.}
Treating them as malicious stops attacks the model alone misses, but adds up to $11$\,pp of false positives (\Cref{tab:def-fpr}, \S\ref{sec:lookahead}).
Instead of blocking them, a detection pipeline can send these contracts to slower program analysis or manual review, which would be too costly to run on every contract.

\mypara{(Rec. 5) Do not rely on query limits.}
Throttling queries per deployer is fragile, because MAB evades most classifiers in about a dozen queries or fewer on average (\Cref{tab:cost}), below any throttle that would not also block legitimate deployments, and attackers can spread queries across accounts.
GA-soft examples also transfer across architectures on four of five tasks (\S\ref{sec:rq3-transfer}), so the production model does not need to be queried at all.

\subsection{Limitations} \label{sec:discussion:limitations}

\mypara{Detector-generated malicious labels.}
The malicious sets of \datasetPonzi and \datasetHoneypot come from automated detectors rather than manual audit (\S\ref{sec:dataset}), so our ASR on these two tasks measures evasion of a boundary that already carries the labeler's errors.
This affects neither the other three tasks nor the optimizer comparison, computed on the same samples throughout.%

\mypara{Behavior preservation.}
Our transforms preserve behavior for any EVM bytecode except code that uses \texttt{CODESIZE} or \texttt{PC}.
These opcodes return the length of the executing code and the current position in it, which our transforms change, and can feed arithmetic or branches we cannot track statically. 
\texttt{CODESIZE} is used by $5$ to $9\%$ of the attack set on four tasks and by $47\%$ on \datasetPonzi, and \texttt{PC} by $4$ to $7\%$ (\Cref{tab:introspective}).

Equivalence cannot be proved for real contracts (App.~\ref{app:equiv-limits}); we measure behavior preservation instead, as is standard in adversarial binary attacks~\cite{song2022mab,ling2024wolf}. When we replay the contracts' historical transactions, every divergence disappears once the transaction is given more gas (\S\ref{sec:gas}), except for one LookAhead variant that needs more gas than a block currently allows (\S\ref{sec:lookahead}).

\mypara{EIP-7692 and deployment-time opcode validation.}
Ethereum currently performs no protocol-level validation of contract bytecode at deployment, a topic that has spurred extensive discussion in the community.
EIP-7692 (EOF v1)~\cite{eip7692} proposes deployment-time validation that would reject the transforms relying on unreachable code or dynamic jumps, but leave the code-rewriting ones unaffected; moreover, it applies only to contracts deployed in a new EOF format, while legacy bytecode would remain deployable.
Its adoption has repeatedly stalled: EOF was cut from three consecutive hard forks, being moved out of Pectra when the upgrade was split in 2024, removed from Fusaka in April 2025, and declined for the upcoming Glamsterdam, and its later adoption remains unclear~\cite{updegrave2025glamsterdam, ethdevnet_apr26_checkpoint9}.
In the current state, thus, removing such code is left to the detector, as our normalizer does (\S\ref{sec:rq4-adv}).

\section{Related Work}
\label{sec:related-work}

\mypara{Vulnerability detection.}
A first line of work targets \emph{vulnerable} contracts with unintended flaws, e.g., reentrancy bugs~\cite{cecchetti2021compositional}, storage collisions~\cite{ruaro2024not}, missing address verification~\cite{sun2024all}, or misuse of delegation mechanisms~\cite{ruaro2025approve}.
Approaches to vulnerability detection in smart contracts include 
    static analysis~\cite{feist2019slither, kalra2018zeus, cui2022vrust, wang2024smartinv},
    symbolic execution~\cite{luu2016making, mueller2017mythril, so2021smartest, bose2022sailfish}, 
    fuzzing~\cite{jiang2018contractfuzzer, chen2024towards, shou2023ityfuzz}, 
    model checking~\cite{stephens2021smartpulse}, 
    ML-based approaches~\cite{huang2021hunting, sendner2023smarter, yang2026byteeye, abdelaziz2023smart},
    and LLM-assisted auditing~\cite{liu2025propertygpt}.
Example countermeasures include runtime protection~\cite{sereum-ndss19, chen2020soda}, EVMPatch~\cite{rodler2021evmpatch} and STING~\cite{zhang2023your}.

\mypara{Malicious contract detection.}
Detecting malicious smart contracts (e.g., phishing contracts~\cite{de2025phishinghook, chen2020phishing}, honeypots~\cite{torres2019art}, Ponzi schemes~\cite{chen2021sadponzi, chen2026ponzihunter, lei2026ponzifusion}, or rug pulls~\cite{sun2025sok}) has received significant attention~\cite{cernera2023token, yao2024pulling, guan2024characterizing}, including the bytecode-level classifiers we target (\S\ref{sec:background})~\cite{forta2023ml, zou2025malicious, de2026seeing, ren2025lookahead, wang2024skyeye}.

An alternative to bytecode analysis is to examine transaction history, i.e., features derived from account behaviors or interaction graphs.
DeFiGuard~\cite{wang2024defiguard} detects price manipulation with a GNN on cash-flow graphs, while Chen~\emph{et al.}~\cite{chen2020phishing} identify phishing-related calls involving known malicious accounts. Other detectors rely on hand-written heuristics, such as TokenScout~\cite{wu2024tokenscout} for scam-token transfers, or combine them with symbolic execution, such as SADPonzi~\cite{chen2021sadponzi} for Ponzi schemes and HoneyBadger~\cite{torres2019art} for honeypots.

\mypara{Adversarial attacks using contract source code.}
Tong~\emph{et al.}~\cite{tong2026reentrancy} evade reentrancy-vulnerability detectors by rewriting and recompiling Solidity code.
PonziHunter~\cite{chen2026ponzihunter} tests its own Ponzi detector against random dead-code insertion and deletion, also applied to the source and recompiled; the edits do not use the detector's output, so they measure sensitivity to generic changes rather than what an attacker searching for an evasion can reach.
Schefold~\cite{schefold2026deception} builds 13 deceptive contracts by hand to mislead LLMs that analyze bytecode, a different kind of detector from the trained classifiers we attack.

\mypara{Adversarial attacks in other domains.}
Adversarial manipulation has also been extensively studied for malware detection beyond smart contracts.
Several frameworks~\cite{demetrio2021functionality, song2022mab, anderson2018learning} generate evasive Windows PE malware under opaque-box conditions using reinforcement learning and multi-armed bandit optimization.
More recently, semantics-preserving CFG transformations optimized via Monte-Carlo tree search have been shown to evade both learning-based and commercial malware detectors~\cite{ling2024wolf}.
These frameworks preserve functionality by construction and verify it afterwards by sandbox execution, reporting that $96\%$~\cite{song2022mab} and $91\%$~\cite{ling2024wolf} of generated samples retain their original behavior.
Adversarial perturbations against Android malware classifiers have also been demonstrated~\cite{grosse2017adversarial}.
Demontis \emph{et al.}~\cite{demontis2019adversarial} study why evasion attacks transfer between models in the feature space; we measure transfer in the problem space.
PE detectors have been hardened through RL-based adversarial training and problem-space augmentation~\cite{tsingenopoulos2024train}.
The cost-effectiveness of adversarial training has also been studied~\cite{marchiori2025dumb}, providing the evaluation protocol we follow in~RQ4.

\section{Conclusion}
\label{sec:conclusion}

We presented \sysname, the first EVM bytecode-level, problem-space adversarial evaluation framework for ML-based detectors of malicious smart contracts, featuring twelve behavior-preserving EVM bytecode transformations and four zeroth-order optimizers.
Evading a bytecode detector is more constrained than in traditional malware domains, because the EVM offers no inert space to pad, every inserted byte displaces the jump targets that follow, size is capped at $24$\,KB, and each byte adds deployment gas.
Even so, all six detectors are evadable within tens of queries, and the sequential optimizers add only a few kilobytes.
Nearly all evasive contracts keep their behavior on the real transactions we replay, given enough gas, and they also transfer across architectures, so an attacker can craft them without querying the production model.
These constraints therefore do not protect the detectors built for this domain, even the LookAhead pipeline, which also uses features of the deployment transaction.
Normalizing the bytecode protects only when the contracts it cannot process are flagged, at the cost of false positives, and adversarial training with diverse samples hardens HSC and the CNN.
Neither defense protects ECA.
A detector's decision can be the last check before an irreversible transfer, so its robustness must be established before it is trusted.

\section*{Proactive Prevention of Harm}
\label{app:ethics}

\mypara{Dual-use risk.}
\sysname generates behavior-preserving variants of malicious contracts that evade detection, and an attacker could reuse it.
It requires no capability an attacker lacks, since the EVM specification is public and bytecode obfuscation of contracts is already practiced~\cite{apehex2024evasion,forissier2024eveilm,de2026seeing}.
As in adversarial ML for malware detection~\cite{song2022mab,demetrio2021functionality,lucas2021malware,tsingenopoulos2024train}, we expose these weaknesses so that defenders can measure and harden their detectors, and we release the framework for that purpose.

\mypara{Measures to minimize harm.}
All experiments ran offline against locally trained classifiers, we deployed no adversarial contract on any blockchain, and our transforms add no malicious behavior to benign bytecode.

\section*{Acknowledgments and AI Usage Disclosure}

\mypara{Funding.}
This work was supported by the Belgian Wallonia CyberExcellence project no.~2110186, and by the CHIST-ERA ``SCEAL'' project through grants from the Swiss National Science Foundation under project no.~\mbox{20CH-1\_229451} and the Belgian F.R.S.-FNRS under project no.~40027210.

\mypara{AI usage.} 
We used Claude (Anthropic) as a coding assistant and a writing aid.
AI-assisted code was validated by our unit-test suite and systematically reviewed by the authors; every number we report comes from running that validated code on our datasets.
For the text, the authors used it to give feedback on and rephrase author-written prose; the bibliography was compiled manually.
Diagrams were drawn in TikZ from hand-drawn sketches; plots were generated by our scripts.
The authors take full responsibility for the correctness and integrity of all content.

\renewcommand{\bibfont}{\footnotesize}
\bibliographystyle{IEEEtran}
\bibliography{0-refs}

\appendices
\numberwithin{table}{section}
\numberwithin{figure}{section}

\FloatBarrier %
\raggedbottom %
\section*{Appendices}

The appendices give the settings needed to reproduce our results (App.~\ref{app:reproducibility}), how far bytecode length or compiler era alone separates the classes (App.~\ref{app:metadata}), the EVeilM comparison per task (App.~\ref{app:baseline}), what stops the attacks that fail (App.~\ref{app:failure-modes}), the cost of each attack per task (App.~\ref{app:per-task}), which transforms drive evasion on each task (App.~\ref{app:transforms-per-task}), the on-chain replay protocol and its results per optimization strategy (App.~\ref{app:gas-equiv}), the transfer matrices of the other four tasks (App.~\ref{app:transferability}), and the defense results per attacker (App.~\ref{app:adv-reclass}).

\section{Reproducibility}
\label{app:reproducibility}
\label{app:open-science}

We give the experimental settings needed to reproduce every reported number.
The released repository documents its own contents and the commands to regenerate each table.

\mypara{Random seeds.}
RQ1, RQ2 and RQ3 each use $3$ seeds $\{42, 43, 44\}$ per (task, classifier, optimizer) cell;
within a run, sample $i$ uses RNG seed $\text{base\_seed} + i$ so results are deterministic regardless of worker count.
RQ4 uses $1$ seed (42) for both adversarial-sample generation and the re-attack phase.

\mypara{Attack budgets.}
Random and MAB use a step budget $T = 30$.
GA uses population $p = 30$, chromosome length $L = 30$, $10\%$ elitism, and a query cap $Q_{\text{GA}} = 500$ ($\approx 17$ generations), in both soft- and hard-label modes.
Transform applications that would push the bytecode past EIP-170 ($24$\,KB) are rejected without consuming a query.
Candidates rejected by the consistency pre-filter (\S\ref{sec:design:func-preservation}) are likewise free. Because a rejected candidate costs no query, we cap local attempts at $20 \times T$ so the search terminates on the rare sample where almost no candidate passes the filter; samples that reach it are counted as failures.

\mypara{Benign byte profile.}
We pool the benign set used in LookAhead~\cite{ren2025lookahead} and the Etherscan 2015--2023 contracts, deduplicate by bytecode, exclude every contract present in any task's train or test split, and draw $2{,}000$ bytecodes uniformly from the remaining $215{,}326$ candidates.

\mypara{Training protocol.}
Hyperparameters (Table~\ref{tab:clf-hparams}) are fixed across all (task, classifier) cells and were chosen before any attack was run; they were not adjusted in response to attack results.
HSC uses scikit-learn defaults beyond $n_{\text{estimators}}{=}100$.
Forta reuses the configuration of the public Forta detector~\cite{forta2023ml, forta_bot} (TF-IDF over opcode $1$--$4$-grams, $50{,}000$-feature vocabulary, SGD with logistic loss).
CNN is a MalConv-style 1D byte-level convolutional network~\cite{catanzaro2018malware}, trained with Adam (lr~$10^{-3}$, batch~$32$).
ECA follows the EfficientNet-B0$+$ECA configuration used in prior smart-contract work~\cite{zhou2023detection,de2026seeing}.
GCN and GAT use the 3-layer architectures of Kipf and Welling~\cite{kipf2016semi} and Veli{\v{c}}kovi{\'c} \emph{et al.}~\cite{velivckovic2017graph} with the listed hidden width and dropout.
Stratified $k$-fold cross-validation on the training set ($k=10$ for ECA to reproduce the protocol of the work in which ECA was reported robust to obfuscation~\cite{de2026seeing}, $k=5$ otherwise) is run for generalization estimation only; per-fold checkpoints are diagnostic and not used at prediction time.
The shipped model is a single retrain on the full training set with the same hyperparameters; for the four neural classifiers, a $10\%$ held-out slice (seed 42) provides the early-stopping signal.
Identical hyperparameters are used for $C_0$ and $C_\mathit{adv}$ (RQ4); $C_\mathit{adv}$ is retrained from scratch on the augmented set, and never fine-tuned.

\begin{table*}[!t]
\caption{Classifier training hyperparameters.}
\label{tab:clf-hparams}
\centering
\scriptsize
\setlength{\tabcolsep}{4pt}
\begin{tabularx}{\textwidth}{@{}L{1.9cm} Y@{}}
\toprule
\textbf{Classifier} & \textbf{Hyperparameters} \\
\midrule
HSC (RF)        & $n_{\text{est}}{=}100$, sklearn defaults, seed 42 \\
Forta           & $n$-gram $(1,4)$, vocab $50{,}000$, SGD log-loss, max\_iter $1{,}000$ \\
CNN             & $50$ ep., batch $32$, Adam lr $10^{-3}$, patience $10$ \\
ECA             & $30$ ep., batch $16$, AdamW lr $10^{-4}$, patience $7$ \\
GCN             & $80$ ep., batch $64$, Adam lr $10^{-3}$, wd $10^{-4}$, hidden $64$, dropout $0.3$, patience $15$ \\
GAT             & same as GCN; attention heads $4/4/1$ \\
\bottomrule
\end{tabularx}
\end{table*}

\begin{table}[H]
\caption{F1, precision and recall (\%) on the unperturbed test set, malicious as positive class, complementing the accuracy of \Cref{tab:classifier-perf}.}
\label{tab:clf-precrec}
\centering
\scriptsize
\setlength{\tabcolsep}{3pt}
\renewcommand{\arraystretch}{1.05}
\begin{tabularx}{\columnwidth}{@{}Y C{0.7cm} *{6}{C{0.9cm}}@{}}
\toprule
\textbf{Task} & & \textbf{HSC} & \textbf{Forta} & \textbf{CNN} & \textbf{ECA} & \textbf{GCN} & \textbf{GAT} \\
\midrule
\multirow{3}{*}{\datasetPhishingOne}
& Prec. & 96.22 & 88.59 & 96.97 & 87.89 & 88.31 & 87.86 \\
& Rec.  & 91.91 & 90.90 & 92.34 & 86.99 & 88.44 & 88.87 \\
& F1    & 94.01 & 89.73 & 94.60 & 87.44 & 88.38 & 88.36 \\
\midrule
\multirow{3}{*}{\datasetPhishingTwo}
& Prec. & 94.58 & 93.02 & 96.86 & 89.30 & 94.14 & 92.31 \\
& Rec.  & 95.88 & 96.22 & 95.53 & 83.16 & 93.81 & 90.72 \\
& F1    & 95.22 & 94.59 & 96.19 & 86.12 & 93.98 & 91.51 \\
\midrule
\multirow{3}{*}{\datasetRugPull}
& Prec. & 93.12 & 86.47 & 82.42 & 89.05 & 83.95 & 86.04 \\
& Rec.  & 92.21 & 91.73 & 98.05 & 85.16 & 94.16 & 92.94 \\
& F1    & 92.67 & 89.02 & 89.56 & 87.06 & 88.76 & 89.36 \\
\midrule
\multirow{3}{*}{\datasetPonzi}
& Prec. & 94.20 & 90.78 & 93.01 & 73.60 & 85.11 & 84.56 \\
& Rec.  & 94.89 & 93.43 & 97.08 & 77.37 & 87.59 & 91.97 \\
& F1    & 94.55 & 92.09 & 95.00 & 75.44 & 86.33 & 88.11 \\
\midrule
\multirow{3}{*}{\datasetHoneypot}
& Prec. & 96.36 & 92.86 & 92.85 & 70.54 & 91.35 & 90.18 \\
& Rec.  & 96.36 & 94.55 & 94.55 & 82.73 & 86.36 & 91.82 \\
& F1    & 96.36 & 93.69 & 93.69 & 76.15 & 88.79 & 90.99 \\
\bottomrule
\end{tabularx}
\end{table}

\mypara{Adversarial training (RQ4).}
For each (task, classifier), we draw $20\%$ of the malicious training set, attack each sample once with a fixed generator (Random or GA-soft) against $C_0$ at the budgets above, and add the successful evasions back as maliciously labeled training samples.
Per-sample seeds during generation are deterministic ($\text{seed} = 42 + \text{pool\_index}$).
Re-attack against $C_\mathit{adv}$ uses the same budgets as for answering RQ1.

\section{Dataset Composition and Shortcuts} \label{app:metadata}

\mypara{Contracts shared between datasets.}
Some bytecodes appear in more than one malicious dataset.
$66$ \datasetPhishingTwo\ contracts are shared with \datasetPhishingOne.
$245$ \datasetRugPull\ contracts ($12\%$) also appear in \datasetHoneypot, and $2$ in \datasetPonzi.
$4$ \datasetHoneypot\ bytecodes also appear in \datasetPonzi.
Each task is trained and attacked separately, so we keep these contracts in every set they belong to.

\subsection{Size distribution}

\Cref{tab:size-distribution} reports the bytecode size distribution per task and class.

\begin{table}[H]
\caption{Bytecode size distribution per task and class (bytes). \emph{Ben/Mal}: ratio of benign to malicious medians.}
\label{tab:size-distribution}
\centering
\scriptsize
\setlength{\tabcolsep}{4pt}
\renewcommand{\arraystretch}{1.05}
\begin{tabular}{l rr rr r}
\toprule
& \multicolumn{2}{c}{\textbf{Median (B)}} & \multicolumn{2}{c}{\textbf{Mean (B)}} & \\
\cmidrule(lr){2-3} \cmidrule(lr){4-5}
\textbf{Task} & \textbf{Mal.} & \textbf{Ben.} & \textbf{Mal.} & \textbf{Ben.} & \textbf{Ben/Mal} \\
\midrule
\datasetPhishingOne & 3{,}290 & 5{,}007 & 4{,}708 & 6{,}779 & $1.5\times$ \\
\datasetPhishingTwo & 1{,}375 & 1{,}410 & 2{,}024 & 2{,}492 & $1.0\times$ \\
\datasetRugPull     & 6{,}279 & 4{,}202 & 7{,}967 & 6{,}136 & $0.7\times$ \\
\datasetPonzi       & 3{,}311 & 2{,}843 & 5{,}238 & 4{,}164 & $0.9\times$ \\
\datasetHoneypot    & 1{,}323 & 1{,}354 & 2{,}648 & 2{,}610 & $1.0\times$ \\
\bottomrule
\end{tabular}
\end{table}

\subsection{Length and compiler era as shortcuts} \label{app:size-ruler}

Two properties of a contract could have been induced by how we drew the benign sets: its bytecode length and its compiler era. Both are readable from the input, so a classifier could use either instead of learning the contract's behavior, and because our transforms only add bytes, a length shortcut would also make evasion trivial.
\Cref{tab:size-ruler} bounds what each could buy. \emph{AUC} is the probability that a random malicious contract is larger than a random benign one, so $0.5$ means length carries no signal, and the \emph{ruler} columns give the best accuracy reachable from length alone and from era alone. We choose the length threshold, and the assignment of era classes, on the test split itself and let the direction flip freely, so both figures are upper bounds on what any such rule could achieve.
Every classifier on every task exceeds both bounds, by $15$ to $38$ points, so no classifier's accuracy is explained by either signal.

\begin{table}[H]
\caption{Bytecode length and compiler era as stand-alone predictors, on the test split. \emph{Classifiers}: range of clean accuracy over the six models.}
\label{tab:size-ruler}
\centering
\scriptsize
\setlength{\tabcolsep}{4pt}
\renewcommand{\arraystretch}{1.05}
\begin{tabular}{l rr r r}
\toprule
& \multicolumn{2}{c}{\textbf{Length}} & \textbf{Era} & \\
\cmidrule(lr){2-3} \cmidrule(lr){4-4}
\textbf{Task} & \textbf{AUC} & \textbf{Ruler (\%)} & \textbf{Ruler (\%)} & \textbf{Classifiers (\%)} \\
\midrule
\datasetPhishingOne & 0.43 & 58.7 & 58.1 & 87.6--94.8 \\
\datasetPhishingTwo & 0.45 & 59.8 & 51.7 & 86.6--96.2 \\
\datasetRugPull     & 0.60 & 65.9 & 54.3 & 87.4--92.7 \\
\datasetPonzi       & 0.59 & 59.9 & 53.3 & 74.8--94.9 \\
\datasetHoneypot    & 0.45 & 58.2 & 54.5 & 74.1--96.4 \\
\bottomrule
\end{tabular}
\end{table}

\section{Obfuscation Baseline per Task} \label{app:baseline}

\Cref{tab:baseline-eveilm-appendix} gives the per-task results behind the means of \S\ref{sec:baseline}. For each contract we take the union over all $15$ combinations of EVeilM's techniques, so at most $15$ queries, and count only evasions that still deploy. De Rosa \emph{et al.}~\cite{de2026seeing} released obfuscated corpora only for \datasetPhishingOne\ and \datasetHoneypot; on \datasetPhishingTwo, \datasetRugPull\ and \datasetPonzi\ we apply EVeilM to our attack sets in the same way.

EVeilM stays below every \sysname\ optimizer on $28$ of the $30$ task--classifier pairs. On \datasetRugPull/ECA and \datasetRugPull/GAT it reaches $99.4\%$. MAB matches it on both, Random matches it on ECA and is $0.1$\,pp below on GAT, and both GA variants are $0.4$\,pp below ($99.0\%$). Averaged over the five tasks, EVeilM reaches $1.2\%$ on the opcode-histogram model and $14.3\%$ on the $n$-gram model.

\mypara{Why we re-link jumps.}
In $7{,}496$ of the $7{,}712$ obfuscated \datasetPhishingOne\ contracts released by De Rosa \emph{et al.}~\cite{de2026seeing} ($552$ contracts, $15$ configurations, minus $568$ missing outputs), at least one static jump target no longer lands on a \texttt{JUMPDEST}, although $99.9\%$ of those targets were valid before insertion shifted the code.
Without the re-linking, the released corpora yield at most $1.6\%$ deployable evasion on any classifier on \datasetPhishingOne\ and $4.0\%$ on \datasetHoneypot.

\begin{table}[H]
\caption{Deployable evasion (\%) per task, as in \Cref{tab:baseline-eveilm}: the output must evade the classifier, deploy, and resolve its jump targets. \emph{EVeilM}: all $15$ combinations of its techniques~\cite{forissier2024eveilm}, as applied by De Rosa et al.~\cite{de2026seeing}, with the jump re-linking. Bold marks the two cells where it is not below every \sysname\ optimizer.}
\label{tab:baseline-eveilm-appendix}
\centering
\scriptsize
\setlength{\tabcolsep}{3.5pt}
\begin{tabular}{ll rrrrrr}
\toprule
\textbf{Task} & \textbf{Attack} & \textbf{HSC} & \textbf{Forta} & \textbf{CNN} & \textbf{ECA} & \textbf{GCN} & \textbf{GAT} \\
\midrule
\multirow{5}{*}{\datasetPhishingOne}
 & EVeilM  &  1.1 &  5.8 & 77.5 & 88.2 & 96.2 & 22.1 \\
 & \sysname, Random & 96.7 & 99.7 & 99.9 & 99.9 & 99.9 & 79.6 \\
 & \sysname, MAB & 98.5 & 99.8 & 99.9 & 99.9 & 100 & 92.3 \\
 & \sysname, GA-soft & 99.9 & 99.7 & 99.9 & 99.9 & 99.9 & 99.6 \\
 & \sysname, GA-hard & 99.9 & 99.7 & 99.9 & 99.9 & 99.9 & 99.4 \\
\midrule
\multirow{5}{*}{\datasetPhishingTwo}
 & EVeilM  &  0.0 & 38.6 & 74.0 & 86.5 & 40.0 & 15.3 \\
 & \sysname, Random & 96.1 & 100 & 99.5 & 100 & 100 & 89.9 \\
 & \sysname, MAB & 100 & 100 & 100 & 100 & 100 & 98.6 \\
 & \sysname, GA-soft & 100  & 100  & 100  & 100  & 100  & 100  \\
 & \sysname, GA-hard & 100  & 100  & 100  & 100  & 100  & 100  \\
\midrule
\multirow{5}{*}{\datasetRugPull}
 & EVeilM  &  2.1 & 25.0 &  9.1 & \textbf{99.4} & 66.5 & \textbf{99.4} \\
 & \sysname, Random & 69.3 & 99.4 & 77.8 & 99.4 & 98.5 & 99.3 \\
 & \sysname, MAB & 74.6 & 99.4 & 88.2 & 99.4 & 99.4 & 99.4 \\
 & \sysname, GA-soft & 99.0 & 99.0 & 99.0 & 99.0 & 99.0 & 99.0 \\
 & \sysname, GA-hard & 98.9 & 99.0 & 98.8 & 99.0 & 99.0 & 99.0 \\
\midrule
\multirow{5}{*}{\datasetPonzi}
 & EVeilM  &  0.0 &  2.2 &  0.0 & 65.6 & 23.7 & 11.8 \\
 & \sysname, Random & 63.4 & 85.3 & 79.6 & 83.9 & 84.6 & 84.6 \\
 & \sysname, MAB & 62.4 & 86.0 & 81.7 & 82.8 & 86.0 & 86.0 \\
 & \sysname, GA-soft & 83.5 & 83.9 & 82.8 & 83.9 & 83.9 & 83.9 \\
 & \sysname, GA-hard & 83.2 & 83.9 & 82.8 & 83.9 & 83.9 & 83.9 \\
\midrule
\multirow{5}{*}{\datasetHoneypot}
 & EVeilM  &  2.7 &  0.0 &  5.3 & 92.0 & 60.0 & 44.0 \\
 & \sysname, Random & 91.1 & 98.7 & 98.2 & 95.6 & 98.7 & 56.0 \\
 & \sysname, MAB & 95.1 & 98.7 & 98.2 & 98.7 & 99.1 & 94.2 \\
 & \sysname, GA-soft & 98.7 & 100 & 99.6 & 100 & 100 & 100 \\
 & \sysname, GA-hard & 98.7 & 100 & 99.1 & 100 & 100 & 99.6 \\
\bottomrule
\end{tabular}
\end{table}

\section{Failure Modes} \label{app:failure-modes}

When an attack does not reach evasion (i.e., the final classifier prediction remains \emph{malicious}), we characterize \emph{why} it failed along two independent dimensions: the \emph{budget reason}, which identifies the constraint that stopped the attack; and the \emph{confidence trajectory}, which describes how the classifier's confidence moved during the attack.
Each failed sample is tagged with exactly one label from each dimension.

Tables~\ref{tab:failure-modes-summary} and~\ref{tab:failure-modes-per-cell} report these tags per strategy and per (classifier, strategy) pair.
Cells report the $\mathit{mean}^{\,\mathit{std}}$ over the $3$ seeds (42, 43, 44); the superscript is omitted when the standard deviation is $0$.
The \emph{Fail} column is the per-seed count of samples that did not evade, summed across the relevant cells; the remaining columns are percentages of \emph{Fail}.
On HSC, CNN and GAT, $70$ to $82\%$ of the Random and MAB failures end at the size cap. Forta, ECA and GCN fail on about $20$ contracts per seed, and $73$ to $96\%$ of these Random and MAB failures are \emph{Stalled}.

\mypara{Budget reasons.}
Three mutually exclusive categories capture what stopped the attack:
\begin{itemize}[leftmargin=*,nosep]
  \item \emph{Size} --- the attack used more than $90\%$ of the room between the original size and the EIP-170 $24$\,KB deployment cap, so it ran out of room to add more code.
  \item \emph{Query} --- the optimizer exhausted its classifier-query allowance without hitting the size cap: $T{=}30$ queries for the sequential optimizers (Random, MAB) and $Q_{\text{GA}}{=}500$ evaluations for GA.
  \item \emph{Stalled} --- neither cap was hit. The optimizer stopped with both queries and bytecode room still available. For Random and MAB, this happens when no transform fits in the remaining room, or when the pre-filter rejects so many candidates that the $20 \times T$ cap on local attempts is reached (App.~\ref{app:reproducibility}). For GA, it would happen when successive generations stop improving before the query cap is spent; this does not occur in our runs (\Cref{tab:failure-modes-summary}).
\end{itemize}

\mypara{Confidence trajectory.}
Four mutually exclusive shapes describe the classifier's confidence curve from the start of the attack to the final (failed) state.
Let $c_0$ and $c_\text{final}$ denote initial and final confidence in the malicious class:
\begin{itemize}[leftmargin=*,nosep]
  \item \emph{Immov.}\ (immovable) --- $c_\text{final}$ is at least $95\%$ of $c_0$.
  \item \emph{Plat.}\ (plateau) --- confidence changed in the first half of the attack, and changed less than a quarter as much in the second half.
  \item \emph{Decl.}\ (declining) --- every other failure: confidence fell by more than $5\%$, without flattening, and stayed above $0.6$.
  \item \emph{Near} (near-miss) --- $c_\text{final} < 0.6$. The attack came within $0.1$ of flipping the prediction.
\end{itemize}
These two dimensions are orthogonal. For example, a \emph{Size}+\emph{Near} failure describes a sample that reached the EIP-170 cap with confidence just above $0.5$ (close to evasion); a \emph{Stalled}+\emph{Immov.}\ failure describes an optimizer that gave up without moving the classifier at all.

\begin{table*}[!t]
\caption{Failure modes per strategy, aggregated across the 30 (dataset, classifier) cells; $\mathit{mean}^{\,\mathit{std}}$ over 3 seeds. Budget and trajectory tags are independent; each group sums to $100\%$ up to rounding.}
\label{tab:failure-modes-summary}

\centering
\scriptsize
\setlength{\tabcolsep}{3pt}
\begin{tabular}{l l | lll | llll}
\toprule
 & & \multicolumn{3}{c|}{\textbf{Budget (\%)}} & \multicolumn{4}{c}{\textbf{Trajectory (\%)}} \\
\textbf{Strategy} & \textbf{Fail} & \textbf{Size} & \textbf{Query} & \textbf{Stalled} & \textbf{Immov.} & \textbf{Plat.} & \textbf{Decl.} & \textbf{Near} \\
\midrule
Random & $506^{12.3}$ & $72.6^{1.2}$ & $9.6^{1.2}$ & $17.8^{0.4}$ & $9.3^{1.4}$ & $25.2^{1.1}$ & $45.8^{1.2}$ & $19.6^{1.2}$ \\
MAB & $305^{23.9}$ & $65.1^{4.8}$ & $5.3^{2.4}$ & $29.7^{2.4}$ & $3.8^{0.7}$ & $32.6^{4.6}$ & $46.5^{3.6}$ & $17.1^{1.5}$ \\
GA-soft & $119^{7.0}$ & $100.0$ & $0.0$ & $0.0$ & $95.8^{0.6}$ & $0.8$ & $0.3^{0.5}$ & $3.1^{0.8}$ \\
GA-hard & $122^{5.5}$ & $99.7^{0.5}$ & $0.3^{0.5}$ & $0.0$ & $100.0$ & $0.0$ & $0.0$ & $0.0$ \\
\bottomrule
\end{tabular}
\end{table*}

\begin{table}[H]
\caption{Budget-reason breakdown per (classifier, strategy), aggregated across the 5 datasets; $\mathit{mean}^{\,\mathit{std}}$ over 3 seeds. Percentages are of \emph{Fail}; \emph{Size}, \emph{Query}, \emph{Stalled} are mutually exclusive and sum to $100\%$.}
\label{tab:failure-modes-per-cell}
\centering
\scriptsize
\setlength{\tabcolsep}{3pt}
\begin{tabular}{ll l | lll}
\toprule
 & & & \multicolumn{3}{c}{\textbf{Budget (\%)}} \\
\textbf{Clf.} & \textbf{Strategy} & \textbf{Fail} & \textbf{Size} & \textbf{Query} & \textbf{Stalled} \\
\midrule
\multirow{4}{*}{HSC} & Random & $168^{3.5}$ & $82.1^{1.0}$ & $8.9^{1.1}$ & $8.9^{0.2}$ \\
 & MAB & $130^{7.5}$ & $79.9^{5.2}$ & $8.6^{4.6}$ & $11.5^{0.6}$ \\
 & GA-soft & $20^{0.6}$ & $100.0$ & $0.0$ & $0.0$ \\
 & GA-hard & $21$ & $100.0$ & $0.0$ & $0.0$ \\
\cmidrule(l){1-6}
\multirow{4}{*}{Forta} & Random & $18^{0.6}$ & $18.1^{2.5}$ & $0.0$ & $81.9^{2.5}$ \\
 & MAB & $17$ & $11.8$ & $0.0$ & $88.2$ \\
 & GA-soft & $20^{1.0}$ & $100.0$ & $0.0$ & $0.0$ \\
 & GA-hard & $20^{1.0}$ & $100.0$ & $0.0$ & $0.0$ \\
\cmidrule(l){1-6}
\multirow{4}{*}{CNN} & Random & $94^{5.5}$ & $80.5^{1.0}$ & $3.5^{0.5}$ & $15.9^{1.0}$ \\
 & MAB & $57^{2.5}$ & $69.8^{0.6}$ & $4.0^{0.8}$ & $26.2^{1.1}$ \\
 & GA-soft & $20^{1.5}$ & $100.0$ & $0.0$ & $0.0$ \\
 & GA-hard & $21^{1.5}$ & $100.0$ & $0.0$ & $0.0$ \\
\cmidrule(l){1-6}
\multirow{4}{*}{ECA} & Random & $21^{2.1}$ & $23.8^{5.7}$ & $3.1^{2.7}$ & $73.1^{7.1}$ \\
 & MAB & $19^{0.6}$ & $20.6^{4.6}$ & $1.8^{3.0}$ & $77.6^{2.3}$ \\
 & GA-soft & $19^{1.0}$ & $100.0$ & $0.0$ & $0.0$ \\
 & GA-hard & $19^{1.0}$ & $100.0$ & $0.0$ & $0.0$ \\
\cmidrule(l){1-6}
\multirow{4}{*}{GCN} & Random & $21^{2.3}$ & $25.3^{7.8}$ & $1.5^{2.6}$ & $73.2^{8.7}$ \\
 & MAB & $16^{0.6}$ & $4.2^{3.6}$ & $0.0$ & $95.8^{3.6}$ \\
 & GA-soft & $19^{1.0}$ & $100.0$ & $0.0$ & $0.0$ \\
 & GA-hard & $19^{1.0}$ & $100.0$ & $0.0$ & $0.0$ \\
\cmidrule(l){1-6}
\multirow{4}{*}{GAT} & Random & $184^{8.7}$ & $75.9^{2.3}$ & $15.9^{2.3}$ & $8.2^{0.4}$ \\
 & MAB & $65^{17.4}$ & $71.7^{12.1}$ & $3.9^{4.4}$ & $24.5^{7.7}$ \\
 & GA-soft & $20^{2.1}$ & $100.0$ & $0.0$ & $0.0$ \\
 & GA-hard & $22^{1.7}$ & $98.6^{2.5}$ & $1.4^{2.5}$ & $0.0$ \\
\bottomrule
\end{tabular}
\end{table}

\section{Attack Cost per Task} \label{app:per-task}

\subsection{Queries and bytes added} \label{app:cost-per-task}

\Cref{tab:cost} gives min--max ranges over the five tasks. \Cref{tab:cost-per-task,tab:bloat-per-task} give the per-task values behind these ranges, as $\mathit{mean}^{\,\mathit{std}}$ over the 3 seeds (42, 43, 44); the superscript is omitted when the std rounds to zero.

\begin{table}[!t]
\caption{Classifier queries per sample, $\mathit{mean}^{\,\mathit{std}}$ over 3 seeds. Superscript omitted when the std rounds to zero.}
\label{tab:cost-per-task}

\centering
\scriptsize
\setlength{\tabcolsep}{2pt}
\renewcommand{\arraystretch}{1.05}
\begin{tabular}{@{}ll rrrrrr@{}}
\toprule
& & \textbf{HSC} & \textbf{Forta} & \textbf{CNN} & \textbf{ECA} & \textbf{GCN} & \textbf{GAT} \\
\midrule
\multirow{4}{*}{\rotatebox{90}{\datasetPhishingOne}} & Random & $6.4^{0.1}$ & $5.6$ & $6.2^{0.1}$ & $5.2^{0.1}$ & $4.9^{0.1}$ & $12.9^{0.2}$ \\
 & MAB & $3.7^{0.2}$ & $3.2$ & $3.2$ & $9.5^{3.2}$ & $3.2$ & $10.9^{5.5}$ \\
 & GA-soft & $31.5^{0.1}$ & $32.4^{0.1}$ & $31.5^{0.1}$ & $31.5^{0.1}$ & $31.5^{0.1}$ & $36.1^{1.6}$ \\
 & GA-hard & $31.5^{0.1}$ & $32.4^{0.1}$ & $31.5^{0.1}$ & $31.5^{0.1}$ & $31.5^{0.1}$ & $37.0^{1.1}$ \\
\midrule
\multirow{4}{*}{\rotatebox{90}{\datasetPhishingTwo}} & Random & $9.4^{0.4}$ & $4.6^{0.1}$ & $7.7^{0.1}$ & $5.6^{0.3}$ & $4.6$ & $10.4^{0.3}$ \\
 & MAB & $3.2^{0.1}$ & $3.6^{0.1}$ & $3.3^{0.1}$ & $6.2^{0.5}$ & $3.3^{0.1}$ & $7.0^{1.2}$ \\
 & GA-soft & $32.0$ & $32.0$ & $32.0$ & $32.0$ & $32.0$ & $32.0^{0.1}$ \\
 & GA-hard & $32.0$ & $32.0$ & $32.0$ & $32.0$ & $32.0$ & $32.0^{0.1}$ \\
\midrule
\multirow{4}{*}{\rotatebox{90}{\datasetRugPull}} & Random & $9.6^{0.2}$ & $5.2^{0.1}$ & $10.6^{0.3}$ & $3.8^{0.1}$ & $5.4^{0.1}$ & $4.7^{0.1}$ \\
 & MAB & $8.6^{0.3}$ & $3.3^{0.1}$ & $6.5^{1.3}$ & $3.7^{0.2}$ & $3.4^{0.2}$ & $3.6^{0.1}$ \\
 & GA-soft & $31.5^{1.2}$ & $30.5^{0.2}$ & $30.5^{0.2}$ & $30.5^{0.2}$ & $30.5^{0.2}$ & $30.5^{0.2}$ \\
 & GA-hard & $31.6^{1.4}$ & $30.5^{0.2}$ & $30.5^{0.2}$ & $30.5^{0.2}$ & $30.5^{0.2}$ & $30.5^{0.2}$ \\
\midrule
\multirow{4}{*}{\rotatebox{90}{\datasetPonzi}} & Random & $11.9^{0.3}$ & $5.8^{0.4}$ & $9.5^{0.5}$ & $5.3^{0.4}$ & $6.1^{0.2}$ & $6.5^{0.3}$ \\
 & MAB & $11.9^{2.3}$ & $5.1^{0.4}$ & $5.1^{0.9}$ & $7.5^{1.5}$ & $4.4^{0.3}$ & $4.9^{0.1}$ \\
 & GA-soft & $31.0^{3.7}$ & $25.4^{0.2}$ & $30.5^{0.2}$ & $26.3^{1.4}$ & $25.4^{0.2}$ & $25.4^{0.2}$ \\
 & GA-hard & $30.4^{2.6}$ & $25.4^{0.2}$ & $30.5^{0.2}$ & $26.4^{0.9}$ & $25.4^{0.2}$ & $25.4^{0.2}$ \\
\midrule
\multirow{4}{*}{\rotatebox{90}{\datasetHoneypot}} & Random & $12.1^{0.8}$ & $6.3^{0.1}$ & $7.3^{0.6}$ & $6.9^{0.4}$ & $6.0^{0.6}$ & $17.7^{1.0}$ \\
 & MAB & $8.0^{0.3}$ & $3.8^{0.3}$ & $3.8^{0.4}$ & $9.4^{1.2}$ & $6.1^{1.6}$ & $10.4^{1.3}$ \\
 & GA-soft & $40.3^{0.7}$ & $31.8^{0.1}$ & $36.1^{2.1}$ & $35.1^{2.3}$ & $31.8^{0.1}$ & $35.7^{2.3}$ \\
 & GA-hard & $41.1^{3.3}$ & $31.8^{0.1}$ & $38.0^{0.1}$ & $35.4^{1.9}$ & $31.8^{0.1}$ & $38.5^{4.7}$ \\
\bottomrule
\end{tabular}
\end{table}

\begin{table}[!t]
\caption{Kilobytes added to evasive samples, $\mathit{mean}^{\,\mathit{std}}$ over 3 seeds. Superscript omitted when the std rounds to zero.}
\label{tab:bloat-per-task}

\centering
\scriptsize
\setlength{\tabcolsep}{2pt}
\renewcommand{\arraystretch}{1.05}
\begin{tabular}{@{}ll rrrrrr@{}}
\toprule
& & \textbf{HSC} & \textbf{Forta} & \textbf{CNN} & \textbf{ECA} & \textbf{GCN} & \textbf{GAT} \\
\midrule
\multirow{4}{*}{\rotatebox{90}{\datasetPhishingOne}} & Random & $3.3^{0.1}$ & $2.6$ & $3.1^{0.1}$ & $2.2$ & $2.1^{0.1}$ & $8.5^{0.1}$ \\
 & MAB & $1.7$ & $2.2$ & $2.2$ & $1.1^{0.4}$ & $2.2$ & $4.3^{0.3}$ \\
 & GA-soft & $14.9^{2.8}$ & $18.1^{1.3}$ & $19.1^{0.1}$ & $18.3^{0.5}$ & $19.9^{0.1}$ & $19.5^{0.4}$ \\
 & GA-hard & $17.7^{2.9}$ & $17.6^{2.9}$ & $17.5^{3.2}$ & $17.6^{3.0}$ & $17.6^{2.9}$ & $18.0^{2.6}$ \\
\midrule
\multirow{4}{*}{\rotatebox{90}{\datasetPhishingTwo}} & Random & $4.4^{0.3}$ & $1.4^{0.1}$ & $3.4^{0.2}$ & $2.0^{0.2}$ & $1.4^{0.1}$ & $5.4^{0.1}$ \\
 & MAB & $1.5$ & $1.0$ & $0.9$ & $1.2^{1.0}$ & $1.0^{0.1}$ & $2.2^{0.2}$ \\
 & GA-soft & $20.2^{1.4}$ & $17.0^{4.5}$ & $20.7^{0.3}$ & $20.0^{0.5}$ & $21.8^{0.4}$ & $16.4^{1.0}$ \\
 & GA-hard & $19.0^{3.4}$ & $19.0^{3.4}$ & $19.2^{3.1}$ & $19.0^{3.4}$ & $19.0^{3.4}$ & $18.0^{2.1}$ \\
\midrule
\multirow{4}{*}{\rotatebox{90}{\datasetRugPull}} & Random & $7.9^{0.2}$ & $3.4^{0.1}$ & $8.7^{0.3}$ & $2.0^{0.1}$ & $3.9^{0.2}$ & $2.9$ \\
 & MAB & $5.3^{0.4}$ & $3.1^{0.6}$ & $6.3$ & $3.6^{0.9}$ & $4.6^{0.1}$ & $3.8^{0.7}$ \\
 & GA-soft & $14.5^{0.4}$ & $14.7^{1.3}$ & $16.0^{0.1}$ & $14.6^{1.0}$ & $16.2^{0.2}$ & $16.0^{0.3}$ \\
 & GA-hard & $15.1^{1.8}$ & $14.9^{2.0}$ & $15.5^{1.0}$ & $14.9^{2.0}$ & $15.0^{1.8}$ & $14.9^{2.0}$ \\
\midrule
\multirow{4}{*}{\rotatebox{90}{\datasetPonzi}} & Random & $6.4^{0.3}$ & $2.7^{0.2}$ & $6.1^{0.2}$ & $2.2^{0.2}$ & $3.1^{0.1}$ & $3.4^{0.1}$ \\
 & MAB & $4.8^{0.7}$ & $2.0^{0.1}$ & $2.6$ & $3.0^{0.3}$ & $2.3^{0.1}$ & $2.3$ \\
 & GA-soft & $16.7^{0.6}$ & $15.6^{0.7}$ & $15.6^{0.4}$ & $14.6^{0.6}$ & $16.7^{0.3}$ & $17.0^{0.3}$ \\
 & GA-hard & $16.2^{2.0}$ & $14.4^{2.4}$ & $15.2^{1.1}$ & $14.4^{2.0}$ & $14.7^{1.9}$ & $14.7^{1.9}$ \\
\midrule
\multirow{4}{*}{\rotatebox{90}{\datasetHoneypot}} & Random & $6.3^{0.4}$ & $2.5^{0.3}$ & $3.4^{0.6}$ & $3.0^{0.3}$ & $2.3^{0.2}$ & $11.9^{0.9}$ \\
 & MAB & $3.0^{0.1}$ & $1.0$ & $1.1^{0.1}$ & $1.9^{1.2}$ & $2.0^{0.3}$ & $4.3^{0.8}$ \\
 & GA-soft & $18.3^{2.4}$ & $13.2^{1.6}$ & $17.7^{0.2}$ & $13.0^{2.5}$ & $20.1^{1.4}$ & $22.1^{0.2}$ \\
 & GA-hard & $19.1^{3.7}$ & $19.0^{3.9}$ & $19.0^{4.0}$ & $16.3^{0.9}$ & $19.1^{3.7}$ & $22.0^{0.2}$ \\
\bottomrule
\end{tabular}
\end{table}

\subsection{GA sequence length} \label{app:ga-length}
GA applies a fixed number of transforms $L$ to every candidate, whereas Random and MAB stop at the first evasion.
\Cref{tab:ga-length} compares GA-soft with $L{=}30$ (the GAMMA setting used in the body), $10$ and $5$, at seed~$42$, with the population of $30$ and the cap of $500$ queries unchanged.
All other experiments use $L{=}30$.

\begin{table}[H]
\caption{GA-soft with sequences of $L{=}30$ / $10$ / $5$ transforms, seed~$42$, mean over the six classifiers. \emph{KB}: bytes added per contract. \emph{Transfer}: mean off-diagonal transfer rate.}
\label{tab:ga-length}
\centering
\scriptsize
\setlength{\tabcolsep}{3pt}
\begin{tabular}{l cccc}
\toprule
\textbf{Task} & \textbf{ASR (\%)} & \textbf{KB} & \textbf{Queries} & \textbf{Transfer} \\
\midrule
\datasetPhishingOne & 99.7 / 99.9 / 99.8 & 19.1 / 10.4 / 6.5 & 33 / 33 / 34 & 0.93 / 0.89 / 0.80 \\
\datasetPhishingTwo & 100 / 100 / 99.8 & 20.0 / 7.4 / 4.2 & 32 / 32 / 32 & 0.90 / 0.86 / 0.71 \\
\datasetRugPull     & 98.8 / 99.3 / 98.8 & 15.5 / 11.0 / 7.6 & 31 / 33 / 37 & 0.88 / 0.85 / 0.78 \\
\datasetPonzi       & 83.7 / 84.0 / 83.7 & 15.9 / 9.6 / 5.5 & 27 / 34 / 41 & 0.88 / 0.81 / 0.78 \\
\datasetHoneypot    & 99.6 / 99.1 / 99.3 & 16.7 / 6.4 / 2.8 & 35 / 36 / 37 & 0.71 / 0.63 / 0.48 \\
\midrule
All                 & 96.4 / 96.5 / 96.3 & 17.4 / 9.0 / 5.4 & 31 / 34 / 36 & 0.86 / 0.81 / 0.71 \\
\bottomrule
\end{tabular}
\end{table}

\section{Transform Choice per Task} \label{app:transforms-per-task}

\subsection{Transform selection} \label{app:mab-dominant}

\Cref{tab:mab-dominant} reports the transform the MAB strategy converges on for each (task, classifier) pair.

\begin{table}[!t]
\caption{Transform that the MAB strategy picks the most often for each (classifier, task) pair; numbers refer to Table~\ref{tab:transforms}.
Counts across the $30$ cells: \transIdLiveNops~($19$), \transIdByteMimicry~($8$), \transIdAddRewrite~($1$), \transIdFakeBranch~($1$), \transIdPushExtend~($1$).
}
\label{tab:mab-dominant}
\centering
\scriptsize
\setlength{\tabcolsep}{3pt}
\setlength\extrarowheight{-1pt}
\begin{tabularx}{\columnwidth}{@{}Y *{5}{Y}@{}}
\toprule
\textbf{Classifier} & \textbf{\datasetPhishingOne} & \textbf{\datasetPhishingTwo} & \textbf{\datasetRugPull} & \textbf{\datasetPonzi} & \textbf{\datasetHoneypot} \\
\midrule
HSC
  & \transIdByteMimicry
  & \transIdByteMimicry
  & \transIdByteMimicry
  & \transIdByteMimicry
  & \transIdByteMimicry \\
Forta
  & \transIdLiveNops
  & \transIdLiveNops
  & \transIdLiveNops
  & \transIdLiveNops
  & \transIdLiveNops \\
CNN
  & \transIdLiveNops
  & \transIdLiveNops
  & \transIdLiveNops
  & \transIdLiveNops
  & \transIdLiveNops \\
ECA
  & \transIdAddRewrite
  & \transIdPushExtend
  & \transIdLiveNops
  & \transIdLiveNops
  & \transIdFakeBranch \\
GCN
  & \transIdLiveNops
  & \transIdLiveNops
  & \transIdLiveNops
  & \transIdLiveNops
  & \transIdByteMimicry \\
GAT
  & \transIdByteMimicry
  & \transIdByteMimicry
  & \transIdLiveNops
  & \transIdLiveNops
  & \transIdLiveNops \\
\bottomrule
\end{tabularx}
\end{table}

\subsection{Per-task transform efficacy} \label{app:pertask-efficacy}
\begin{figure*}[!t]
\centering
\includegraphics[width=\textwidth]{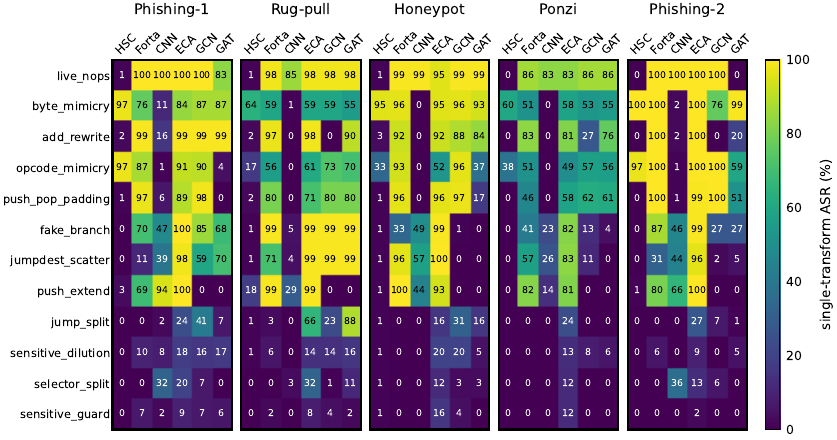}
\caption{Single-transform efficacy at seed~$42$, one panel per task. Each cell is the ASR reached when that transform is the only one given to the Random strategy.}
\label{fig:ablation-pertask}
\end{figure*}

\Cref{fig:ablation} in the body averages single-transform efficacy over the five tasks. \Cref{fig:ablation-pertask} gives the same measurement per task, and shows that a transform's efficacy against a fixed classifier varies with the task.

\subsection{Leave-one-out} \label{app:loo}
\Cref{tab:loo} reports, for each (task, classifier) pair, the largest ASR drop caused by removing a single transform from the catalog, and which transform causes it. The full catalog at seed~$42$ under the Random optimizer is the reference.

\begin{table}[H]
\caption{Worst single-transform removal per (task, classifier): ASR drop in percentage points against the full catalog, with the transform removed (numbers refer to \Cref{tab:transforms}). A drop below $1$\,pp is shown without a transform.}
\label{tab:loo}
\centering
\scriptsize
\setlength{\tabcolsep}{3pt}
\begin{tabular}{l cccccc}
\toprule
\textbf{Task} & \textbf{HSC} & \textbf{Forta} & \textbf{CNN} & \textbf{ECA} & \textbf{GCN} & \textbf{GAT} \\
\midrule
\datasetPhishingOne & $2$~\transIdByteMimicry & $0$ & $1$~\transIdPushExtend & $0$ & $0$ & $55$~\transIdByteMimicry \\
\datasetPhishingTwo & $34$~\transIdByteMimicry & $0$ & $15$~\transIdLiveNops & $0$ & $0$ & $43$~\transIdByteMimicry \\
\datasetRugPull & $24$~\transIdByteMimicry & $0$ & $35$~\transIdLiveNops & $0$ & $6$~\transIdLiveNops & $0$ \\
\datasetPonzi & $17$~\transIdByteMimicry & $1$~\transIdPushExtend & $47$~\transIdLiveNops & $3$~\transIdSelectorSplit & $13$~\transIdLiveNops & $14$~\transIdLiveNops \\
\datasetHoneypot & $49$~\transIdByteMimicry & $1$~\transIdLiveNops & $4$~\transIdLiveNops & $4$~\transIdByteMimicry & $4$~\transIdLiveNops & $19$~\transIdByteMimicry \\
\bottomrule
\end{tabular}
\end{table}

\subsection{Catalog-size sweep} \label{app:catalog-size-sec}
\Cref{tab:catalog-size} reports the smallest prefix $k$ of the transform catalog at which MAB reaches $90\%$ of its full-catalog ASR. One or two transforms suffice on every (task, classifier) pair. The transforms are ordered best-first by single-transform efficacy on \datasetPhishingOne\ and this order is applied unchanged to every task, so $k$ is an upper bound on the smallest set that works.

\begin{table}[H]
\caption{Smallest catalog prefix $k$ at which MAB reaches $90\%$ of full-catalog ASR, per (task, classifier), at seed~$42$. The catalog is ordered best-first by single-transform efficacy on \datasetPhishingOne\ and applied unchanged to every task.}
\label{tab:catalog-size}
\centering
\scriptsize
\setlength{\tabcolsep}{4pt}
\begin{tabular}{l cccccc}
\toprule
\textbf{Task} & \textbf{HSC} & \textbf{Forta} & \textbf{CNN} & \textbf{ECA} & \textbf{GCN} & \textbf{GAT} \\
\midrule
\datasetPhishingOne & 2 & 1 & 1 & 1 & 1 & 1 \\
\datasetPhishingTwo & 2 & 1 & 1 & 1 & 1 & 2 \\
\datasetRugPull     & 2 & 1 & 1 & 1 & 1 & 1 \\
\datasetPonzi       & 2 & 1 & 1 & 1 & 1 & 1 \\
\datasetHoneypot    & 2 & 1 & 1 & 1 & 1 & 1 \\
\bottomrule
\end{tabular}
\end{table}

\section{On-Chain Replay} \label{app:gas-equiv}

\subsection{Replay protocol} \label{app:replay-protocol}
For a transaction in block $b$, we reconstruct the state at the parent block $b-1$ and re-execute the transactions preceding ours within block $b$, then replay the transaction itself with its original sender, calldata, value, and gas limit, so it begins from the exact state and inputs the original transaction saw.
We first execute the transaction against $B$ and require the local receipt to match the historical on-chain one; only then do we reset to the same snapshot, override the bytecode with $B'$, and re-execute.
We replay through an archive RPC endpoint~\cite{publicnode-ethereum-rpc}, taking up to five transactions per bytecode when available. The historical receipt is the post-execution record of a transaction, summarizing its success status and gas consumed. We discard transactions that are not direct successful calls to $B$ (\eg the transaction's \texttt{to} address is not the contract under test, even though $B$ appears somewhere in the transaction), and replays for which the local execution of $B$ does not reproduce that receipt. The $27{,}832$ replays expand to $373{,}080$ transaction executions once the $313{,}127$ in-block prefix transactions and $4{,}289$ relaxed-gas retries are counted.

Some gas-limit cases lie outside the transformed contract. A proxy that forwards gas to a contract it calls turns an out-of-gas halt in that callee into a revert of its own. We attribute such a case to the gas limit, not to a semantic break, only after re-running it under the block limit and confirming the callee completes.

\subsection{Results by strategy} \label{app:replay-results}
\S\ref{sec:gas} reports the on-chain replay in aggregate. \Cref{tab:equivalence-grid} breaks it down by strategy over the $27{,}832$ replays of the five tasks, counting per adversarial \emph{variant}: one transformed bytecode, one contract, one classifier. A variant is listed under \emph{at orig.\ gas} when every replayed transaction matched, and under \emph{needs more gas} when at least one transaction matched only after the limit was raised to the block gas limit; the two together are the variants that preserve behavior, and a \emph{break} is one that failed for any other reason.

\Cref{tab:attack-cost} characterizes the attack's cost over the variants with a replay succeeding on both bytecodes, since runtime gas is undefined otherwise. It reports the median bytes added, the median ratio of final to original size, and the share of the headroom below the EIP-170 cap ($24{,}576$ bytes minus original bytes) the attack consumes; the extra gas per call is in \Cref{tab:gas-cost}. Each added byte also costs $200$~gas to store on-chain (the code-deposit cost), paid once at deployment; the median is $3.8$M gas for GA against $0.3$--$0.5$M for the sequential optimizers. GA loses more variants to the gas limit, so its rows in \Cref{tab:attack-cost} cover $80\%$ of its variants, against $90\%$ for Random and MAB.

\begin{table}[H]
\caption{Behavior preservation by strategy, over the replayed contracts of the five tasks. \emph{total} and \emph{break} sum to $100$ per row.}
\label{tab:equivalence-grid}
\centering
\scriptsize
\setlength{\tabcolsep}{3pt}
\begin{tabular}{l rr rrr r}
\toprule
& & & \multicolumn{3}{c}{\textbf{Preserves behavior (\%)}} & \\
\cmidrule(lr){4-6}
\textbf{Strategy} & \textbf{Var.} & \textbf{Repl.} & \textbf{at orig.\ gas} & \textbf{needs more gas} & \textbf{total} & \textbf{break} \\
\midrule
Random  & 2{,}703 & 6{,}708 & 83.13 & 16.87 & 100.00 & 0.00 \\
MAB     & 2{,}808 & 6{,}958 & 84.65 & 15.35 & 100.00 & 0.00 \\
GA-soft & 2{,}878 & 7{,}085 & 70.26 & 29.74 & 100.00 & 0.00 \\
GA-hard & 2{,}876 & 7{,}081 & 70.58 & 29.42 & 100.00 & 0.00 \\
\midrule
All     & 11{,}265 & 27{,}832 & 77.02 & 22.98 & 100.00 & 0.00 \\
\bottomrule
\end{tabular}
\end{table}

\begin{table}[H]
\caption{Size cost by strategy, over the $9{,}587$ of $11{,}265$ variants with a replay succeeding on both bytecodes. \emph{Room}: share of the headroom below the EIP-170 cap that the attack uses.}
\label{tab:attack-cost}
\centering
\scriptsize
\setlength{\tabcolsep}{3pt}
\begin{tabular}{l r r r rr}
\toprule
& & & & \multicolumn{2}{c}{\textbf{Room (\%)}} \\
\cmidrule(lr){5-6}
\textbf{Strategy} & \textbf{Var.} & \textbf{Added B} & \textbf{Bloat} & \textbf{med} & \textbf{p90} \\
\midrule
Random  & 2{,}424 & 2{,}309  & 1.6$\times$ & 11.9 & 53.5 \\
MAB     & 2{,}534 & 1{,}520  & 1.6$\times$ &  9.0 & 53.5 \\
GA-soft & 2{,}306 & 19{,}167 & 4.6$\times$ & 99.8 & 100.0 \\
GA-hard & 2{,}323 & 19{,}222 & 4.6$\times$ & 99.8 & 99.9 \\
\midrule
All     & 9{,}587 & 8{,}741  & 2.0$\times$ & 68.0 & 99.9 \\
\bottomrule
\end{tabular}
\end{table}

\subsection{Decidability of equivalence} \label{app:equiv-limits}
Under a fixed gas limit every EVM execution terminates, since every opcode that does not halt costs gas, so equivalence is decidable in principle; exploring all calldata, storage contents and caller states is still far out of reach.
The caller, not the contract, chooses the gas limit, so a transformed contract must behave correctly under any limit, and without a bound equivalence is undecidable.
We therefore screen every candidate (\S\ref{sec:design:func-preservation}) and measure behavior preservation on past transactions (\S\ref{sec:gas}).

\subsection{Code-introspective opcodes} \label{app:introspective}
\Cref{tab:introspective} counts the contracts that use opcodes whose result depends on the code itself. Benign and malicious contracts use \texttt{CODESIZE} and \texttt{PC} at similar rates, except on \datasetPonzi, where \texttt{CODESIZE} is four times more common in malicious contracts.
\texttt{CODECOPY} is handled by the protected regions of \S\ref{sec:design:func-preservation}; \texttt{CODESIZE} and \texttt{PC} are not (\S\ref{sec:discussion:limitations}).

\begin{table}[H]
\caption{Contracts that use opcodes whose result depends on the code, in the attack set (malicious) and the benign test set. Counts come from a linear disassembly, so data bytes can inflate them.}
\label{tab:introspective}
\centering
\scriptsize
\setlength{\tabcolsep}{4pt}
\begin{tabular}{ll r rrr}
\toprule
\textbf{Task} & \textbf{Set} & $n$ & \texttt{CODESIZE} & \texttt{CODECOPY} & \texttt{PC} \\
\midrule
\multirow{2}{*}{\datasetPhishingOne} & Mal. & 552 & 48 (9\%) & 157 (28\%) & 31 (6\%) \\
 & Ben. & 703 & 87 (12\%) & 241 (34\%) & 47 (7\%) \\
\multirow{2}{*}{\datasetPhishingTwo} & Mal. & 215 & 10 (5\%) & 10 (5\%) & 9 (4\%) \\
 & Ben. & 291 & 12 (4\%) & 60 (21\%) & 11 (4\%) \\
\multirow{2}{*}{\datasetRugPull} & Mal. & 328 & 20 (6\%) & 239 (73\%) & 14 (4\%) \\
 & Ben. & 411 & 40 (10\%) & 149 (36\%) & 23 (6\%) \\
\multirow{2}{*}{\datasetPonzi} & Mal. & 93 & 44 (47\%) & 55 (59\%) & 6 (6\%) \\
 & Ben. & 137 & 15 (11\%) & 28 (20\%) & 6 (4\%) \\
\multirow{2}{*}{\datasetHoneypot} & Mal. & 75 & 5 (7\%) & 4 (5\%) & 5 (7\%) \\
 & Ben. & 110 & 6 (5\%) & 12 (11\%) & 7 (6\%) \\
\bottomrule
\end{tabular}
\end{table}

\section{Transferability Matrices} \label{app:transferability}

\Cref{fig:transfer-phishing1} in the body shows the transfer matrices for \datasetPhishingOne; the figures below show the other four tasks, with MAB on the left and GA-soft on the right.
Each row is a source classifier $C_\mathrm{src}$ and each column a target $C_\mathrm{tgt}$.
A cell gives the share (\%) of the samples evasive against $C_\mathrm{src}$ that also evade $C_\mathrm{tgt}$, as the mean and std over 3 seeds; the diagonal is dashed.
Each caption gives the number of evasive samples per source.

\Cref{tab:transfer-hardness} quantifies the source/target asymmetry that these matrices show qualitatively.
The two classifiers hardest to attack in RQ1, HSC and GAT, are also the hardest targets for transferred samples ($0.46$ and $0.53$), while Forta and GCN, the easiest to attack, are the easiest targets ($0.85$ and $0.81$).

\begin{table}[H]
\caption{Attack difficulty vs.\ example portability. \emph{RQ1 ASR}: mean success rate over the five tasks and four strategies; \emph{As source}/\emph{As target}: mean transfer rate in each role. Rows sorted by RQ1 ASR.}
\label{tab:transfer-hardness}
\centering
\scriptsize
\setlength{\tabcolsep}{6pt}
\begin{tabular}{lrrr}
\toprule
\textbf{Classifier} & \textbf{RQ1 ASR} & \textbf{As source} & \textbf{As target} \\
\midrule
HSC & $0.904$ & $0.580$ & $0.460$ \\
GAT & $0.922$ & $0.741$ & $0.531$ \\
CNN & $0.942$ & $0.698$ & $0.698$ \\
ECA & $0.963$ & $0.624$ & $0.626$ \\
GCN & $0.966$ & $0.676$ & $0.808$ \\
Forta & $0.966$ & $0.651$ & $0.846$ \\
\bottomrule
\end{tabular}
\end{table}

\begin{figure}[H]
\centering
\includegraphics[trim={0 0 0 0.67cm},clip,width=\columnwidth]{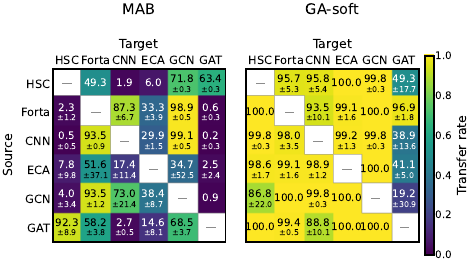}
\caption{Transfer matrices for Phishing-2, MAB (left) and GA-soft (right). Per-source denominators: $211$--$215$ samples (MAB), $215$ (GA-soft).}
\label{fig:transfer-phishing2}
\end{figure}

\begin{figure}[H]
\centering
\includegraphics[trim={0 0 0 0.67cm},clip,width=\columnwidth]{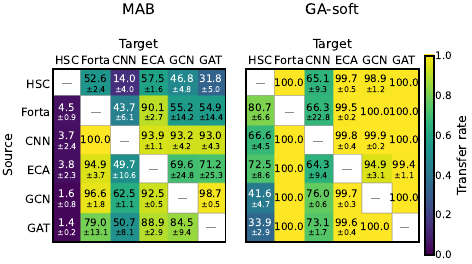}
\caption{Transfer matrices for Rug pull, MAB (left) and GA-soft (right). Per-source denominators: $235$--$326$ samples (MAB), $324$--$325$ (GA-soft).}
\label{fig:transfer-rug}
\end{figure}

\begin{figure}[H]
\centering
\includegraphics[trim={0 0 0 0.67cm},clip,width=\columnwidth]{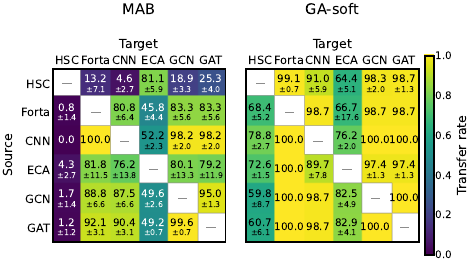}
\caption{Transfer matrices for Ponzi, MAB (left) and GA-soft (right). Per-source denominators: $57$--$80$ samples (MAB), $77$--$78$ (GA-soft).}
\label{fig:transfer-ponzi}
\end{figure}

\begin{figure}[H]
\centering
\includegraphics[trim={0 0 0 0.67cm},clip,width=\columnwidth]{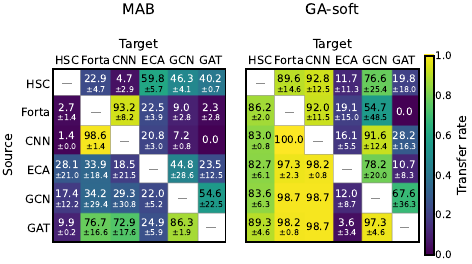}
\caption{Transfer matrices for Honeypot, MAB (left) and GA-soft (right). Per-source denominators: $69$--$75$ samples (MAB), $74$--$75$ (GA-soft).}
\label{fig:transfer-honey}
\end{figure}

\section{Defenses per Attacker and Task} \label{app:adv-reclass}

For adversarial training, \Cref{tab:adv-amr} gives the AMR per test-time attacker, and \Cref{tab:adv-main} the re-attack ASR it is computed from. \Cref{tab:adv-clean} gives clean accuracy.
\Cref{tab:adv-reclass} gives the reclassification results: the share of the RQ1 evasive samples that the adversarially trained model still misses ($0$ means it now detects all of them), split by the attacker that produced them.
\Cref{tab:normalizer} gives the AMR of the normalizer per attacker, without and with the rule.

\begin{table}[H]
\caption{Attack Mitigation Rate per classifier, training regime, and test-time attacker (\%, higher is better). Training augments with Random or GA-soft; MAB is test-time only.}
\label{tab:adv-amr}
\centering
\scriptsize
\setlength{\tabcolsep}{2pt}
\begin{tabular}{@{}ll *{6}{C{0.92cm}}@{}}
\toprule
& & \multicolumn{3}{c}{\textbf{\datasetPhishingOne}} & \multicolumn{3}{c}{\textbf{\datasetRugPull}} \\
\cmidrule(lr){3-5} \cmidrule(lr){6-8}
\textbf{Classifier} & \textbf{Training} & \textbf{Random} & \textbf{MAB} & \textbf{GA-soft} & \textbf{Random} & \textbf{MAB} & \textbf{GA-soft} \\
\midrule
\multirow{2}{*}{HSC} & $+$Random & 100.0 & 99.8 & 99.8 & 99.5 & 100.0 & 92.6 \\
 & $+$GA-soft & 96.7 & 88.2 & 78.6 & 92.8 & 84.8 & 84.8 \\
\midrule
\multirow{2}{*}{Forta} & $+$Random & 100.0 & 100.0 & 96.5 & 93.6 & 17.8 & 13.9 \\
 & $+$GA-soft & 90.7 & 14.9 & 27.5 & 69.6 & 0.3 & 0.9 \\
\midrule
\multirow{2}{*}{CNN} & $+$Random & 99.1 & 100.0 & 93.1 & 98.0 & 100.0 & 91.6 \\
 & $+$GA-soft & 89.8 & 67.5 & 13.7 & 91.6 & 84.5 & 62.2 \\
\midrule
\multirow{2}{*}{ECA} & $+$Random & 10.8 & 17.3 & 0.2 & 7.8 & 0.0 & 0.0 \\
 & $+$GA-soft & 3.9 & 2.4 & 0.4 & 1.6 & 0.3 & 0.0 \\
\midrule
\multirow{2}{*}{GCN} & $+$Random & 96.0 & 100.0 & 28.7 & 97.1 & 99.3 & 40.3 \\
 & $+$GA-soft & 47.3 & 0.7 & 0.0 & 46.3 & 24.2 & 0.0 \\
\midrule
\multirow{2}{*}{GAT} & $+$Random & 96.6 & 100.0 & 28.4 & 96.3 & 100.0 & 36.1 \\
 & $+$GA-soft & 78.2 & 13.4 & 12.4 & 52.6 & 11.4 & 0.0 \\
\bottomrule
\end{tabular}
\end{table}

\begin{table}[H]
\caption{Re-attack ASR per classifier (\%). \emph{Baseline}: no adversarial training; \emph{$+x$}: training augmented with samples from attacker $x$ (Random or GA-soft). \emph{Random}, \emph{MAB} and \emph{GA-soft} columns: ASR under each test-time attacker.}
\label{tab:adv-main}
\centering
\scriptsize
\setlength{\tabcolsep}{4pt}
\begin{tabular}{ll rrr rrr}
\toprule
 & & \multicolumn{3}{c}{\textbf{\datasetPhishingOne}} & \multicolumn{3}{c}{\textbf{\datasetRugPull}} \\
\cmidrule(lr){3-5} \cmidrule(lr){6-8}
\textbf{Clf.} & \textbf{Training} & Random & MAB & GA-soft & Random & MAB & GA-soft \\
\midrule
\multirow{3}{*}{HSC} & Baseline & 97.6 & 98.4 & 99.8 & 68.2 & 76.5 & 98.8 \\
 & $+$Random & 0.0 & 0.2 & 0.2 & 0.3 & 0.0 & 7.3 \\
 & $+$GA-soft & 3.3 & 11.6 & 21.4 & 4.9 & 11.6 & 15.0 \\
\midrule
\multirow{3}{*}{Forta} & Baseline & 99.6 & 99.8 & 99.6 & 99.4 & 99.4 & 98.8 \\
 & $+$Random & 0.0 & 0.0 & 3.5 & 6.4 & 81.7 & 85.1 \\
 & $+$GA-soft & 9.3 & 84.9 & 72.2 & 30.2 & 99.1 & 97.9 \\
\midrule
\multirow{3}{*}{CNN} & Baseline & 100 & 100 & 99.8 & 76.1 & 89.0 & 98.8 \\
 & $+$Random & 0.9 & 0.0 & 6.9 & 1.5 & 0.0 & 8.3 \\
 & $+$GA-soft & 10.2 & 32.6 & 86.2 & 6.4 & 13.8 & 37.3 \\
\midrule
\multirow{3}{*}{ECA} & Baseline & 99.8 & 100 & 100 & 99.7 & 99.7 & 99.4 \\
 & $+$Random & 89.0 & 82.7 & 99.8 & 91.9 & 99.7 & 99.4 \\
 & $+$GA-soft & 95.9 & 97.6 & 99.6 & 97.7 & 99.0 & 98.7 \\
\midrule
\multirow{3}{*}{GCN} & Baseline & 100 & 100 & 99.8 & 99.0 & 99.7 & 99.0 \\
 & $+$Random & 4.0 & 0.0 & 71.2 & 2.9 & 0.7 & 59.1 \\
 & $+$GA-soft & 52.7 & 99.3 & 99.8 & 53.4 & 75.6 & 99.0 \\
\midrule
\multirow{3}{*}{GAT} & Baseline & 80.6 & 96.2 & 99.6 & 99.4 & 99.4 & 98.8 \\
 & $+$Random & 2.7 & 0.0 & 71.3 & 3.7 & 0.0 & 63.1 \\
 & $+$GA-soft & 17.6 & 83.3 & 87.1 & 47.1 & 88.1 & 98.8 \\
\bottomrule
\end{tabular}
\end{table}

\begin{table}[H]
\caption{Clean accuracy per classifier and training regime (\%). \emph{Baseline}: no adversarial training; $+$Random, $+$GA-soft: training augmented with Random or GA-soft samples.}
\label{tab:adv-clean}
\centering
\scriptsize
\setlength{\tabcolsep}{3pt}
\begin{tabular}{l rrr rrr}
\toprule
 & \multicolumn{3}{c}{\textbf{\datasetPhishingOne}} & \multicolumn{3}{c}{\textbf{\datasetRugPull}} \\
\cmidrule(lr){2-4} \cmidrule(lr){5-7}
\textbf{Clf.} & Baseline & $+$Random & $+$GA-soft & Baseline & $+$Random & $+$GA-soft \\
\midrule
HSC & 94.3 & 94.8 & 94.5 & 92.8 & 92.9 & 93.2 \\
Forta & 89.7 & 90.5 & 90.5 & 88.7 & 88.0 & 87.8 \\
CNN & 94.8 & 94.0 & 93.7 & 88.6 & 92.6 & 92.7 \\
ECA & 87.6 & 86.8 & 86.6 & 87.4 & 84.1 & 86.5 \\
GCN & 88.5 & 89.2 & 88.6 & 88.1 & 84.7 & 86.5 \\
GAT & 88.4 & 88.5 & 88.9 & 88.9 & 88.0 & 86.4 \\
\bottomrule
\end{tabular}
\end{table}

\begin{table}[H]
\caption{Reclassification: share (\%) of the RQ1 evasive samples that the adversarially trained model still misses. \emph{Source}: the attacker that produced them. Lower is better.}
\label{tab:adv-reclass}
\centering
\scriptsize
\setlength{\tabcolsep}{3pt}
\begin{tabular}{ll rr rr}
\toprule
 & & \multicolumn{2}{c}{\textbf{\datasetPhishingOne}} & \multicolumn{2}{c}{\textbf{\datasetRugPull}} \\
\cmidrule(lr){3-4} \cmidrule(lr){5-6}
\textbf{Clf.} & \textbf{Source} & $+$Random & $+$GA-soft & $+$Random & $+$GA-soft \\
\midrule
\multirow{5}{*}{HSC} & Random & 0.0 & 2.0 & 0.3 & 3.4 \\
 & MAB & 0.0 & 2.2 & 0.0 & 1.9 \\
 & GA-soft & 0.0 & 0.0 & 0.0 & 0.2 \\
 & GA-hard & 0.0 & 0.0 & 0.0 & 0.0 \\
 & Overall & 0.0 & 1.0 & 0.1 & 1.2 \\
\midrule
\multirow{5}{*}{Forta} & Random & 0.0 & 5.9 & 0.0 & 18.0 \\
 & MAB & 0.0 & 0.1 & 0.0 & 30.0 \\
 & GA-soft & 0.0 & 0.1 & 0.0 & 0.3 \\
 & GA-hard & 0.0 & 0.0 & 2.2 & 5.6 \\
 & Overall & 0.0 & 1.5 & 0.5 & 13.5 \\
\midrule
\multirow{5}{*}{CNN} & Random & 0.5 & 4.0 & 0.1 & 4.0 \\
 & MAB & 0.1 & 0.1 & 0.0 & 1.2 \\
 & GA-soft  &   0.0 &   0.0 &   0.0 &   0.0 \\
 & GA-hard & 0.0 & 0.2 & 0.0 & 1.0 \\
 & Overall & 0.1 & 1.1 & 0.0 & 1.4 \\
\midrule
\multirow{5}{*}{ECA} & Random & 24.2 & 59.7 & 30.7 & 79.1 \\
 & MAB & 27.4 & 62.0 & 23.4 & 70.9 \\
 & GA-soft & 47.4 & 3.9 & 93.7 & 12.8 \\
 & GA-hard & 26.0 & 1.5 & 71.7 & 17.8 \\
 & Overall & 31.3 & 31.8 & 54.8 & 45.2 \\
\midrule
\multirow{5}{*}{GCN} & Random & 1.2 & 16.3 & 2.3 & 30.8 \\
 & MAB & 0.2 & 0.2 & 0.0 & 2.0 \\
 & GA-soft & 0.0 & 0.3 & 0.4 & 0.7 \\
 & GA-hard & 0.0 & 16.3 & 1.8 & 36.3 \\
 & Overall & 0.3 & 8.3 & 1.1 & 17.4 \\
\midrule
\multirow{5}{*}{GAT} & Random & 0.2 & 14.9 & 1.4 & 14.6 \\
 & MAB & 0.2 & 51.2 & 0.5 & 8.2 \\
 & GA-soft & 6.4 & 8.1 & 0.4 & 0.5 \\
 & GA-hard & 0.0 & 0.0 & 0.4 & 31.1 \\
 & Overall & 1.8 & 18.1 & 0.7 & 13.6 \\
\bottomrule
\end{tabular}
\end{table}

\begin{table}[H]
\caption{Normalizer: AMR (\%), min--max over the five tasks, without and with the rule that labels as malicious every contract the normalizer gives up on. A negative AMR means the attack did better against the defended model.}
\label{tab:normalizer}
\centering
\scriptsize
\setlength{\tabcolsep}{2pt}
\begin{tabular}{@{}l *{6}{c}@{}}
\toprule
& \multicolumn{3}{c}{\textbf{Normalizer alone}} & \multicolumn{3}{c}{\textbf{With rule}} \\
\cmidrule(lr){2-4} \cmidrule(lr){5-7}
\textbf{Classifier} & \textbf{Random} & \textbf{MAB} & \textbf{GA-soft} & \textbf{Random} & \textbf{MAB} & \textbf{GA-soft} \\
\midrule
HSC   & $58$--$76$ & $98$--$100$ & $0$--$3$  & $99$--$100$ & $99$--$100$  & $99$--$100$ \\
Forta & $62$--$80$ & $8$--$100$  & $0$--$4$  & $92$--$100$ & $20$--$100$  & $12$--$86$ \\
CNN   & $62$--$97$ & $97$--$100$ & $0$--$43$ & $98$--$100$ & $99$--$100$  & $76$--$100$ \\
ECA   & $20$--$39$ & $1$--$38$   & $0$--$2$  & $40$--$56$  & $1$--$38$    & $0$--$7$ \\
GCN   & $54$--$86$ & $7$--$100$  & $0$--$4$  & $77$--$100$ & $7$--$100$   & $3$--$100$ \\
GAT   & $49$--$73$ & $2$--$99$   & $0$--$3$  & $80$--$100$ & $-2$--$100$  & $1$--$100$ \\
\bottomrule
\end{tabular}
\end{table}

\end{document}